# A Unified Multi-Material Structure-to-Property Framework: An Adaptive and Transferable Machine Learning Approach

James Bowbrick Smith[1], Mark J. Whiting[1], Tanmoy Chatterjee[1], Kosala Bandara[2], Martin Weismann[3], Hamid Attar[3], Andy Harris[2], and Iman Mohagheghian[1,*]

[1]University of Surrey, Guildford, Surrey, GU2 7XH, UK
[2]Autodesk Ltd, 6 Agar Street, London WC2R 0QE, UK
[3]Autodesk GmbH, Balanstrasse 71a, 81541 Munich, Germany
[*]Corresponding author

**Abstract**

Topology optimisation of micro-architected materials often requires repeated computational homogenisation, making large-scale design exploration computationally expensive. Although machine-learning surrogates have shown promise for accelerating property prediction, most remain restricted to narrow material domains and require retraining when applied to new material systems. The central question addressed here is whether a single model can generalise structure-to-property prediction across the full breadth of engineering material classes, rather than being retrained for each new material system. Here, we present a unified machine-learning framework for predicting the elastic properties of physically realisable two-phase micro-architectures spanning eight engineering material classes. A database of 87,473 unique micro-architectures was combined with computational homogenisation across a broad materials design space defined by Young's modulus and Poisson's ratio. A Convolutional Neural Network was developed to learn the relationship between topology, constituent material properties, and homogenised elastic response within a single global model. Three generalisation strategies were investigated: localised material-class models, a global grid model covering the full materials space, and an accelerated model incorporating adaptive sampling, progressive learning, and early stopping. The accelerated model achieved a minimum evaluation accuracy of $R^2 = 0.940$ with an average accuracy of $R^2 = 0.988$ while reducing the training data requirements to only 15 GB. Additional studies showed that the accelerated model was able to predict the performance of unseen topologies and materials. These results demonstrate that broad cross-class generalisation, topology-level generalisation, and high computational efficiency, a 99.5% reduction in evaluation time relative to computational homogenisation, are simultaneously attainable, providing a route towards transferable structure-to-property mapping for multiscale topology optimisation and materials design.

## 1 Introduction

Micro-architected materials offer unprecedented opportunities to tailor mechanical performance through geometry, enabling combinations of stiffness, density, energy absorption, and multifunctionality that are inaccessible to conventional monolithic materials. By tailoring topology at the microscale, it is possible to achieve lightweight structures with enhanced stiffness and prescribed or multifunctional mechanical responses (Zhu et al., 2017). Recent advances in additive manufacturing have further accelerated interest in such materials by enabling increasingly complex architectures to be fabricated with high fidelity. While such materials can be engineered for many of these properties simultaneously, the present study focuses on their linear elastic response, which underpins stiffness and compliance driven design and provides a representative, computationally well-defined target for a generalisable mapping framework.

Topology optimisation has become one of the most powerful computational approaches for designing micro-architected materials. In particular, multiscale topology optimisation frameworks allow microscale architectures to be designed concurrently with macroscale structures, enabling material and structural performance to be optimised simultaneously. Recent advances include two-scale formulations, concurrent multi-material optimisation, gradient lattice design, and interface-compatible lattice architectures (Zhang et al., 2018; Xu and Cheng, 2018; Zhao et al., 2018; Hu et al., 2021; Gu et al., 2023; Bertolino and Montemurro, 2022; Chen et al., 2024; Li et al., 2025), collectively demonstrating that multiscale approaches can outperform conventional single-scale optimisation and approach theoretical stiffness bounds (Wu et al., 2021). Despite these advantages, their practical application remains limited by the computational expense associated with repeated evaluations of homogenised material properties.

Within multiscale optimisation workflows, computational homogenisation is widely used to determine the effective mechanical response of micro-architectures. However, homogenisation must be performed repeatedly for large numbers of candidate topologies at each iteration. Furthermore, the strong coupling between microscale and macroscale analyses requires continuous information exchange between scales throughout the optimisation process. Consequently, homogenisation often becomes the dominant computational bottleneck, limiting the scalability of multiscale design frameworks and restricting their use in large or industrially relevant optimisation problems.

Machine learning (ML) has emerged as a promising alternative for approximating the relationship between microstructural topology and effective mechanical response. By replacing expensive numerical homogenisation calculations with surrogate models, ML has the potential to significantly accelerate multiscale topology optimisation while retaining predictive accuracy. A wide range of techniques have been explored, including classical methods such as Random Forests, Gradient Boosting, and Support Vector Regression, as well as Artificial Neural Networks (ANNs), Graph Neural Networks (GNNs), and Convolutional Neural Networks (CNNs).

Several studies have demonstrated the effectiveness of ML-based surrogate models for predicting homogenised material behaviour. Hassanin et al. (2020) accurately predicted the ultimate strength, elastic modulus, and specific strength of diamond micro-architectures using ANNs, achieving 5–15% error, outperforming the statistical design-of-experiment methods traditionally used. Yu et al. (2022) and Meyer et al. (2022) showed that neural-network and graph-based approaches can efficiently approximate finite-element and homogenisation responses. More recently, Grega et al. (2024) leveraged an energy-conserving equivariant graph neural network to predict homogenised stiffness tensors and perform inverse design of micro-architectures with targeted properties. Collectively, these studies demonstrate the considerable potential of ML for accelerating the design of micro-architected materials. Classical ML methods, including random forests and gradient boosting, have also been assessed for composite materials, with random forests found to be the strongest performer (Al-Hadidi et al., 2026).

Among the available approaches, CNNs are particularly attractive because they operate directly on image-based representations of microstructures and automatically extract relevant geometric features without extensive feature engineering. This capability has enabled CNNs to predict permeability (Aldakheel et al., 2023b), elastic wave dispersion (Jiang et al., 2022), and effective behaviour in heterogeneous materials (Aldakheel et al., 2023a) with high accuracy. A recent comparative study by Nguyen et al. (2024), evaluating six ML techniques for microstructure-to-property prediction, found that while statistical learners such as Gaussian process regression sometimes achieved marginally lower errors, CNNs offered a favourable balance between predictive performance, scalability, and representation flexibility, requiring far less domain-specific feature engineering. Consequently, CNNs are increasingly viewed as one of the most promising frameworks for structure-to-property mapping in micro-architected materials.

Despite these advances, a critical limitation remains. As highlighted by Peng et al. (2025) in a recent review, most existing surrogate models are developed for narrowly defined topology families, specific material systems, or restricted regions of the design space. As a result, their predictive capability deteriorates when applied outside their training distribution, necessitating retraining or redevelopment for new material classes. Transfer learning can reduce this retraining burden (Gholizade et al., 2025) but does not resolve the underlying problem: no single model spans the breadth of engineering material classes and topology space simultaneously. This lack of generalisability represents a significant obstacle to practical deployment within topology optimisation frameworks, where a broad range of materials and architectures must be explored concurrently. Two complementary directions have emerged in response. First, embedding physical bounds—including, but not limited to, the Hashin–Shtrikman or Voigt–Reuss limits—directly into the surrogate has been shown to keep predictions physically admissible and to improve accuracy beyond the training range (Nakka et al., 2023; Keshav and Fritzen, 2026; Hao et al., 2024). Second, recent work has begun to quantify generalisability, showing that transferability between microstructure classes is related to the statistical distance between their feature distributions and can be improved through feature-conserving representations. (Liu et al., 2026). Together, these studies frame the central challenge addressed here: constructing a single, feature-based model that remains accurate across the full breadth of engineering material classes.

One of the most comprehensive attempts to address this challenge was reported by Eidel (2023), who developed a three-dimensional CNN capable of predicting homogenised elastic properties from voxelised microstructures whilst simultaneously accounting for variations in constituent material properties. The study demonstrated that deep CNNs can successfully learn coupled topology–material–property relationships and achieve orders-of-magnitude speed-up compared with finite-element homogenisation. However, the model was trained within a relatively restricted material domain (Young's modulus $E \in [1, 1000]$ GPa; Poisson's ratio $\nu \in [0, 0.4]$) and required further subdivision of this space into five separate conditions on $E$, $\nu$, and volume fraction to achieve satisfactory accuracy. Moreover, the study focused exclusively on two-phase microstructures where both phases have comparatively similar constituent properties and did not address solid–void configurations, which are the most relevant for lightweighting applications.

Therefore, an important open question remains: can a single machine learning framework accurately predict the elastic response of physically realisable, solid-void micro-architectures across a broad range of engineering material classes while remaining computationally efficient? Addressing this challenge would represent an important step towards truly transferable structure-to-property mapping frameworks capable of supporting large-scale multiscale topology optimisation.

In this work, we develop a unified multi-material structure-to-property framework combining topology information with constituent material properties to predict homogenised elastic behaviour across eight engineering material classes, 87,473 physically realisable solid–void micro-architectures, and eleven Poisson's ratio values. Young's modulus is incorporated using an existing multiplicative scaling relationship of the homogenised stiffness terms (Supplementary Material Section S1). Therefore, the framework's demonstrated transferability challenge lies in generalising across topology and Poisson's ratio, whilst taking advantage of the established relationship across Young's modulus. Three complementary strategies are investigated and systematically compared: localised models trained per material class, a global grid model trained on a uniform grid across the full material design space, and an accelerated model incorporating adaptive sampling, progressive learning, and early stopping, which achieves comparable accuracy using 72% less training data and 43% less training time. Finally, the topology generalisation of the accelerated model is assessed by withholding fixed subsets containing 10% and 30% of the topology identities from every material point and every stage of model development. By evaluating these strategies against each other, against unseen topologies, and against computational homogenisation, we demonstrate how accurate and computationally efficient structure-to-property mapping can be achieved across diverse material classes using a single transferable framework.

# 2 Dataset Generation and CNN Model Architecture

## 2.1 Topology Dataset Generation

A dataset consisting of 87,473 unique micro-architectures, from Jiang et al. (2022), was used to test the framework methodology. This dataset was considered to have a sufficient number and variety of topologies to enable a generalised ML framework and assess its performance effectively. The unit cells in the database are represented as two-phase topologies defined on a $50 \times 50$ binary grid. One phase of the unit cell is set to void, corresponding to the absence of material, and the other is a solid phase, which may be assigned to any isotropic elastic material. The mechanical behaviour of the solid phase is fully characterised by two parameters: Young's modulus ($E$) and Poisson's ratio ($\nu$). All topologies in the dataset exhibit double symmetry, arising directly from their generation procedure, as described in Jiang et al. (2022). Inverting the binary values in the original dataset enables 0 to represent void and ensures that assigning all pixels with a value of 1 as solid yields fully connected microstructures. Further details of the topology dataset are given in the supplementary material Section S2.

## 2.2 Elastic Property Dataset Generation

Computational homogenisation is used to generate the elastic properties of the microstructures. These properties are commonly represented by a stiffness matrix ($\mathbf{C}^H$). This is a constitutive matrix describing the relation between stress and strain. In the most general case $\mathbf{C}^H$ can have up to 21 independent terms describing the deformation in three axes and the linkages between those axes. For a purely two-dimensional anisotropic problem this reduces to six independent terms. The chosen topologies possess four-fold rotational symmetry, with their symmetry axes aligned with the coordinate axes. Consequently, only three of the six terms are required.

This 2D two-material simplification of $\mathbf{C}^H$ is shown in Equation (1), where $C_{11} = C_{22}$ and $C_{12} = C_{21}$. Equation (2) shows how $\mathbf{C}^H$ can be used to link stress and strain.

$$\mathbf{C}^H = \begin{bmatrix} C_{11} & C_{12} & 0 \\ C_{21} & C_{22} & 0 \\ 0 & 0 & C_{33} \end{bmatrix} \tag{1}$$

$$\begin{bmatrix} \sigma_{11} \\ \sigma_{22} \\ \sigma_{12} \end{bmatrix} = \mathbf{C}^H \begin{bmatrix} \varepsilon_{11} \\ \varepsilon_{22} \\ 2\varepsilon_{12} \end{bmatrix} \tag{2}$$

A material is chosen by selecting the appropriate values of $E$ and $\nu$. The terms $C_{11}$, $C_{12}$, and $C_{33}$ can then be evaluated. In this work, a MATLAB script, after Andreassen and Andreasen (2014), was used to perform the calculations required to compute $\mathbf{C}^H$. The supplementary material section S1 details the equations used to derive the computational homogenisation approach used in the code. The code can simulate a solid phase and a void phase by setting material one as the base material and material two to be very soft (i.e. $1 \times 10^{-9}$ GPa). This means the code can compute even when material one is not fully connected. A consequence of treating the void with a very low modulus relative to the solid phase is that, for a fixed $\nu$ and doubly symmetric topologies, the homogenised stiffness terms $C_{11}$, $C_{12}$, and $C_{33}$ scale linearly with the solid-phase modulus $E$ (Supplementary Material Section S1, Figure S1). This property is used to accelerate dataset generation: for each of the 87,473 topologies and each of the $\nu$ values, computational homogenisation is performed only once, at a reference modulus of $E = 1$ GPa; the $C_{11}$, $C_{12}$, and $C_{33}$ values at any other $E$ are then obtained by multiplying this reference solution by the target $E$.

Although this scaling means that $E$ could, in principle, be applied analytically for the present dataset, we deliberately retain $E$ as an explicit model input rather than embed this relationship into any predictive model. It is important to distinguish between exploiting a known property of the present homogenisation problem to generate labels efficiently and imposing that property as a permanent constraint on any learned mapping. Such a permanent constraint would restrict the model's extension to microstructures for which the present reduced constitutive form or scaling assumptions may not hold. This multiplicative scaling is nevertheless exploited deliberately: it makes ground-truth generation across the full Young's-modulus range inexpensive, which is what allows the generalisation strategies compared in this work to be explored and evaluated affordably. The complementary regime, in which ground-truth generation is itself costly, is left to future work. The homogenisation code used here is a widely adopted and extensively validated implementation, representing standard practice in the field, and the $50 \times 50$ discretisation is inherited from the source topology dataset (Jiang et al., 2022) rather than selected in this study.

## 2.3 Analysis of Generated Datasets

The Ashby chart in Figure 1 shows a property space covering a wide range of material classes (Ashby, 2011). The chart shows the range of $E$ and $\nu$ that would be practical to choose. All the materials considered here are treated as isotropic, homogeneous and linear elastic materials. To avoid extremal values and ensure computational homogenisation can be performed, elastomeric materials with a $\nu$ value greater than 0.49 are excluded. Once a base material is chosen, the terms $C_{11}$, $C_{12}$, and $C_{33}$ from the stiffness matrix can then be calculated using numerical homogenisation. A comparison of these $C$ values across the dataset for a given $E$ and $\nu$ is shown in the supplementary material Section S3.

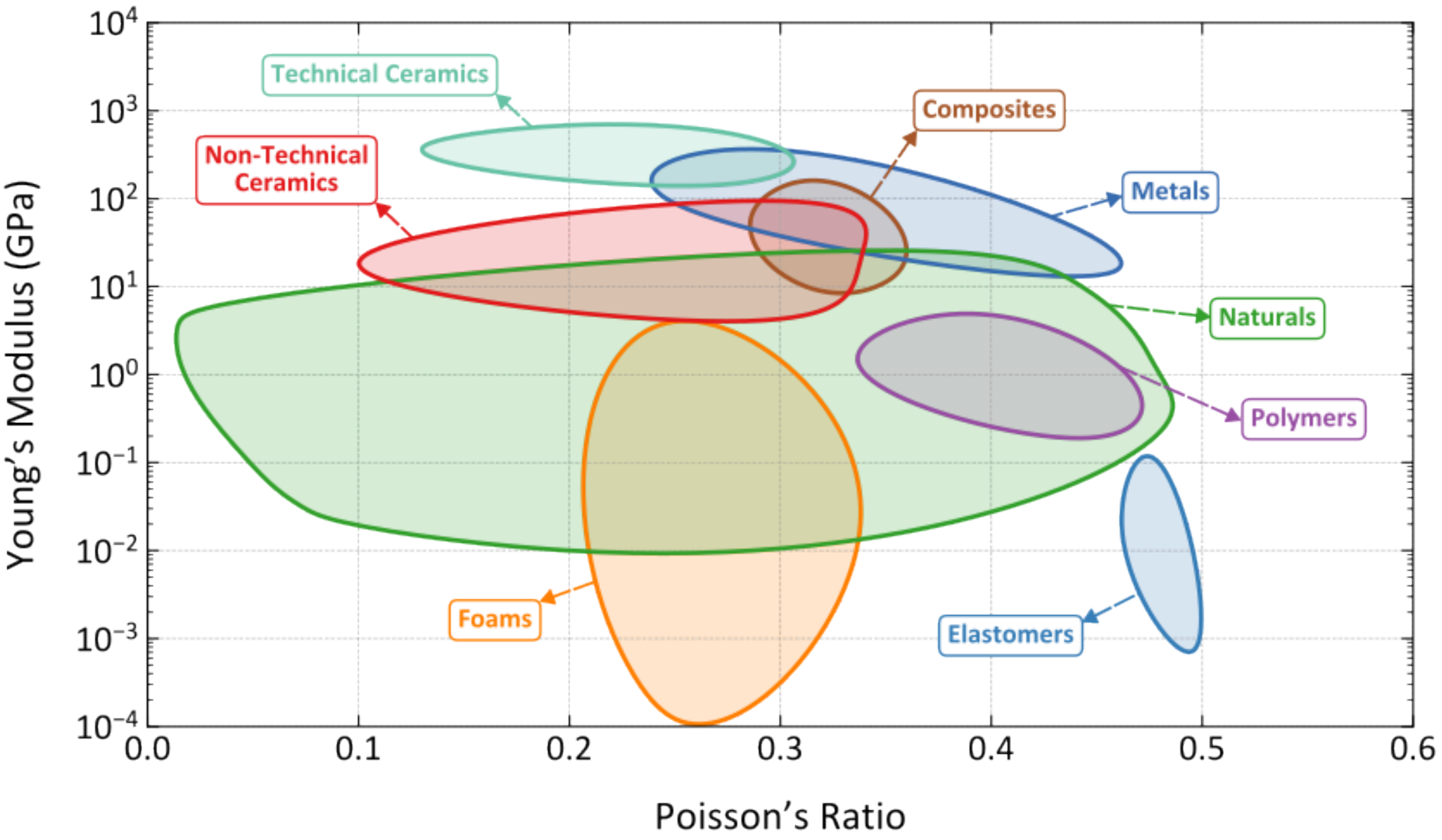

**Figure 1:** An Ashby chart of the material design space.

Although the materials design space is visualised in 2D, each point in the materials space, when applied across the entire topology database, yields 87,473 property data points (i.e. elastic responses). This constitutes the materials design to elastic response map. This concept is illustrated in Figure 2.

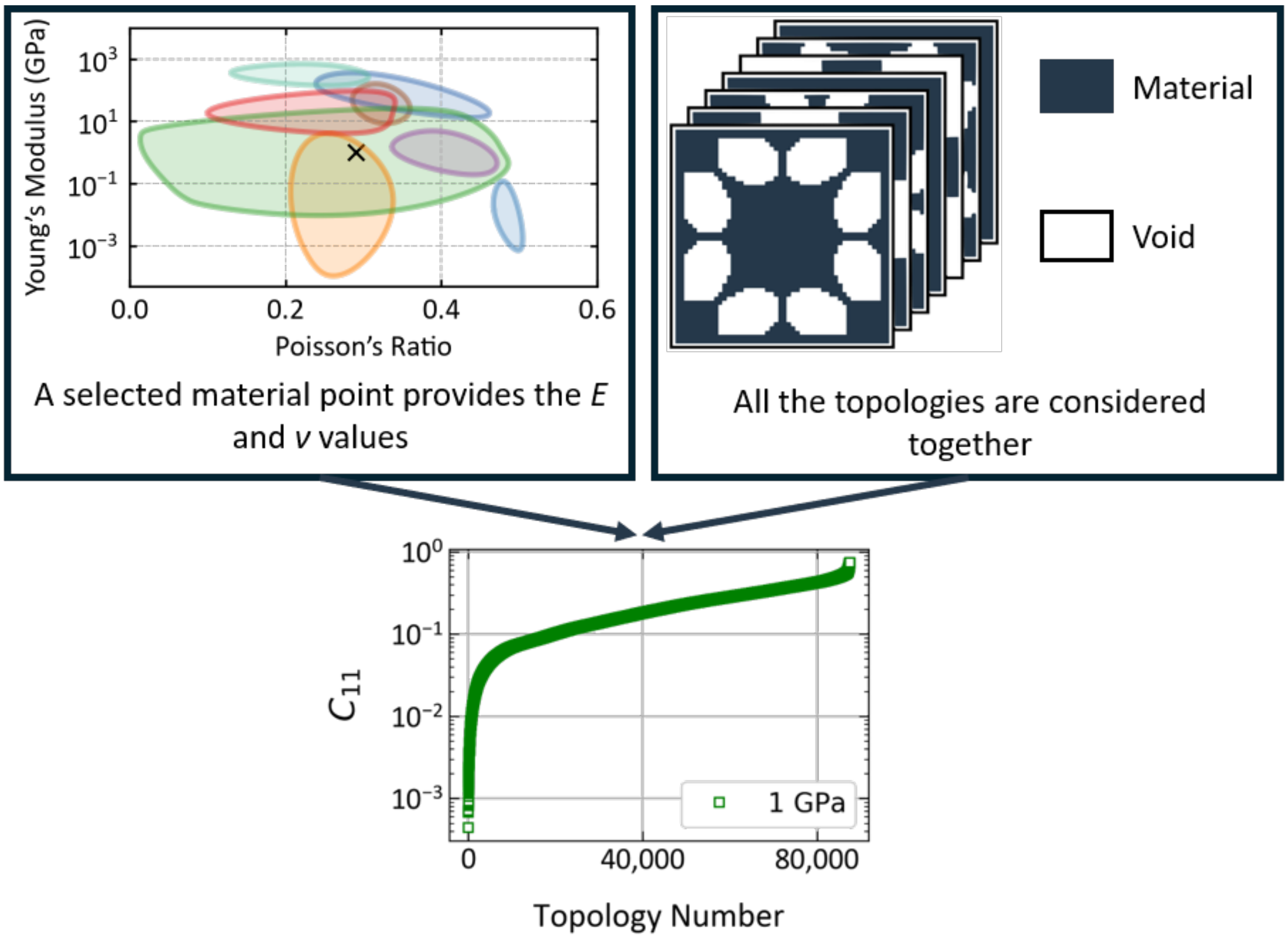

**Figure 2:** A diagram showing how the entire topology database is contained for a single data point ($E = 1$ GPa, $\nu = 0.29$) on the materials design space to create the CNN label data for performance space.

For a given $E$ and $\nu$, the corresponding values of $C_{11}$, $C_{12}$, and $C_{33}$ all exhibit right skew as shown in Figure 3, with $C_{33}$ having the highest skew. This skew is amplified when considering multiple $E$ and $\nu$ combinations together as shown in Figure 4, where the low $C_{11}$ values have the highest frequency in the histogram. Changing $\nu$ for a fixed $E$ does not cause a significant increase in skew but changing $E$ for a fixed $\nu$ does (Figure 4). This skew could potentially present a problem where a mapping scheme is unable to distinguish between overlapping skew regions. The mapping would therefore bias those materials with a higher $E$ base material, as they are the most distinct. Therefore, the way that the topology and materials are represented needs to be considered to avoid such an issue.

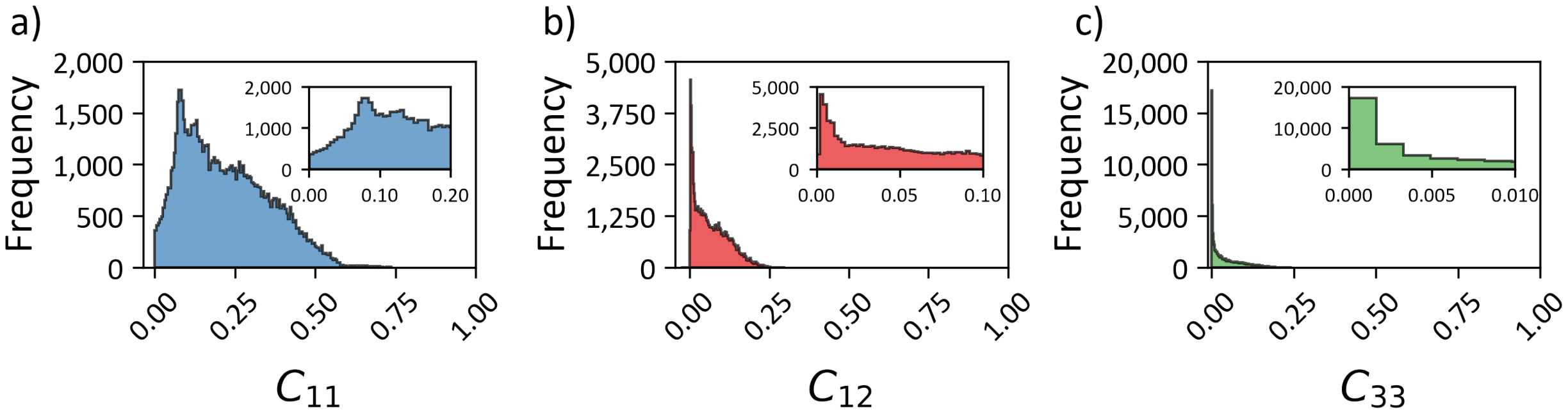

**Figure 3:** Histograms of the $\mathbf{C}$ matrix data for a fixed $E$ of 1 GPa and $\nu$ of 0.29. a) $C_{11}$, b) $C_{12}$, c) $C_{33}$. Each plot has an insert enlarging the extreme skew area of the data.

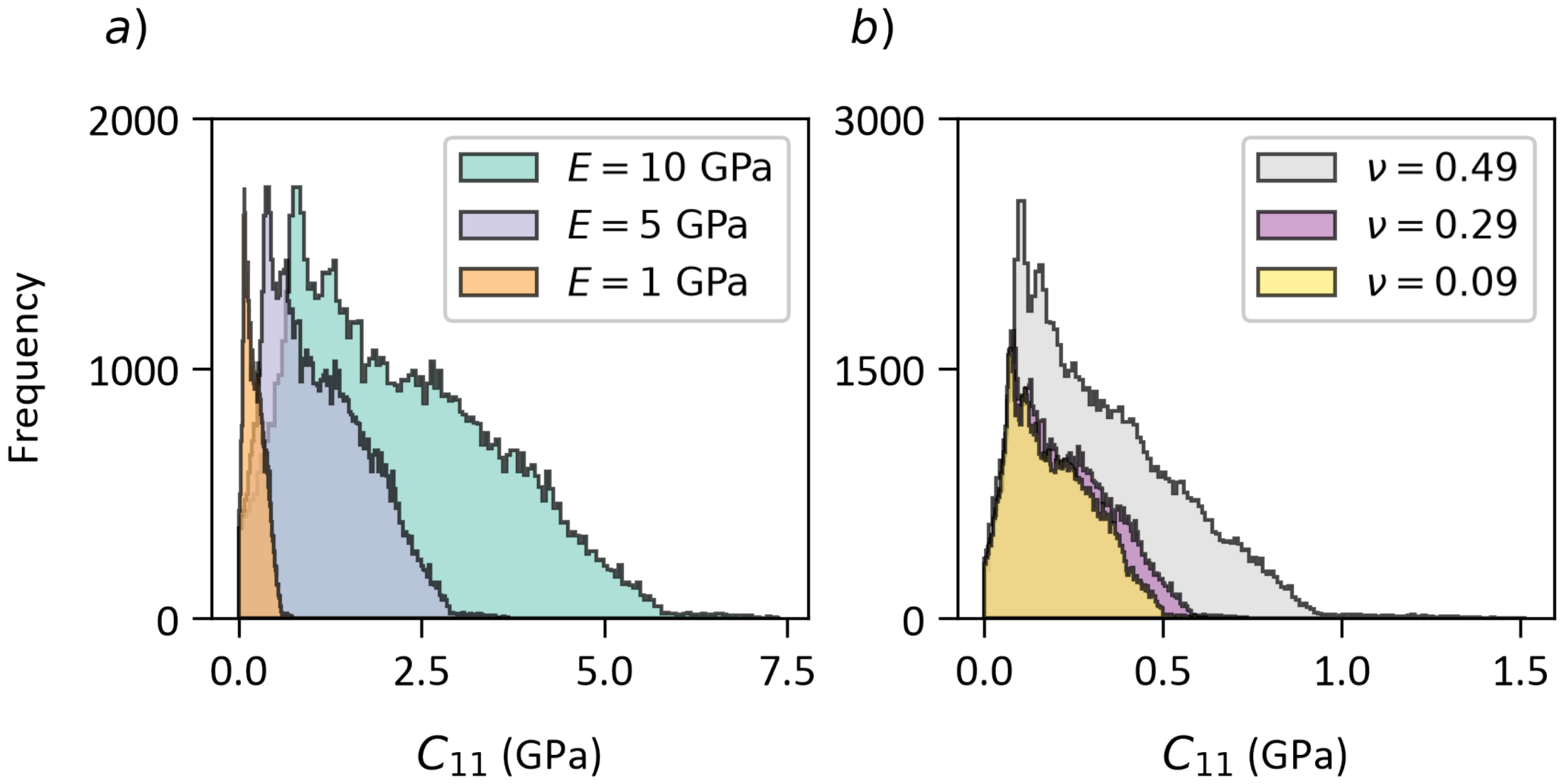

**Figure 4:** A histogram of $C_{11}$ for multiple solid phase material choices plotted together. a) varying $E$ for a fixed $\nu$ of 0.29, b) varying $\nu$ for fixed $E = 1$ GPa.

## 2.4 Data conditioning

If only one material property needed to be included in the input, for example, $E$, it would be easy to overlay this material property onto the binary image. Instead of the CNN reading zeroes and ones, it would read $E_0$ and $E_1$ for the respective materials. The use of material properties ($E$, $\nu$) poses a challenge for an image comprising binary pixels; however, it is possible to create images with two channels. The $E$ values are overlaid onto the first channel. Additionally, $\nu_0$ and $\nu_1$ are overlaid onto the second channel. This 2-channel image forms the input to the CNN. This strategy of encoding the constituent material properties directly into the input image follows the approach of Nakka et al. (2023), extended here from fibre–matrix composites to solid–void micro-architectures spanning eight engineering material classes. Further details of the 2-channel data conditioning are contained in the supplementary material Section S4.1.

Another potential challenge that needs to be addressed is the wide range of $E$ values to be included in the model. According to the Ashby chart in Figure 1, Poisson's ratio values are condensed while the $E$ data is expansive covering many orders of magnitude. To reduce the range of $E$, its input values are logarithmically scaled. It should be noted that when plotting log base 10 in the range of $10^{-4}$ to $10^3$ the function returns 0 for the value of $10^0$. Unlike in computational homogenisation (when a very small number was used to represent a void), when using a CNN, it is beneficial to reserve the value of 0 for void. In this case, applying a linear shift of $+4$ can solve this issue. Although $\log(E{=}10^{-4})$ would then map to zero, all materials shown in Figure 1 have $E > 10^{-4}$. Consequently, no material is assigned zero and the value remains reserved for void.

As the inputs are being logarithmically scaled, it is sensible to logarithmically scale the outputs too. This is especially true because of the skew of the $\mathbf{C}^H$ data. When logarithmically scaled, the data becomes more dispersed as shown in Figure 5. Once scaled, the CNN should be able to distinguish between the different materials more effectively. As this is a simple logarithmic transformation, the reverse can be performed to rescale the CNN predictions into the original domain. All evaluations of any predictions including calculating any metrics are computed in the original physical space rather than the logarithmic space. Furthermore, it should be noted that some structures exhibit auxetic behaviour (i.e. they have a negative $C_{12}$ value). To prevent issues with returning negative values when logarithmically scaled, all the $C_{12}$ values are shifted to the positive domain. This shift is reversed after the CNN training. Further details of the logarithmic scaling data conditioning are contained in the supplementary material Section S4.2.

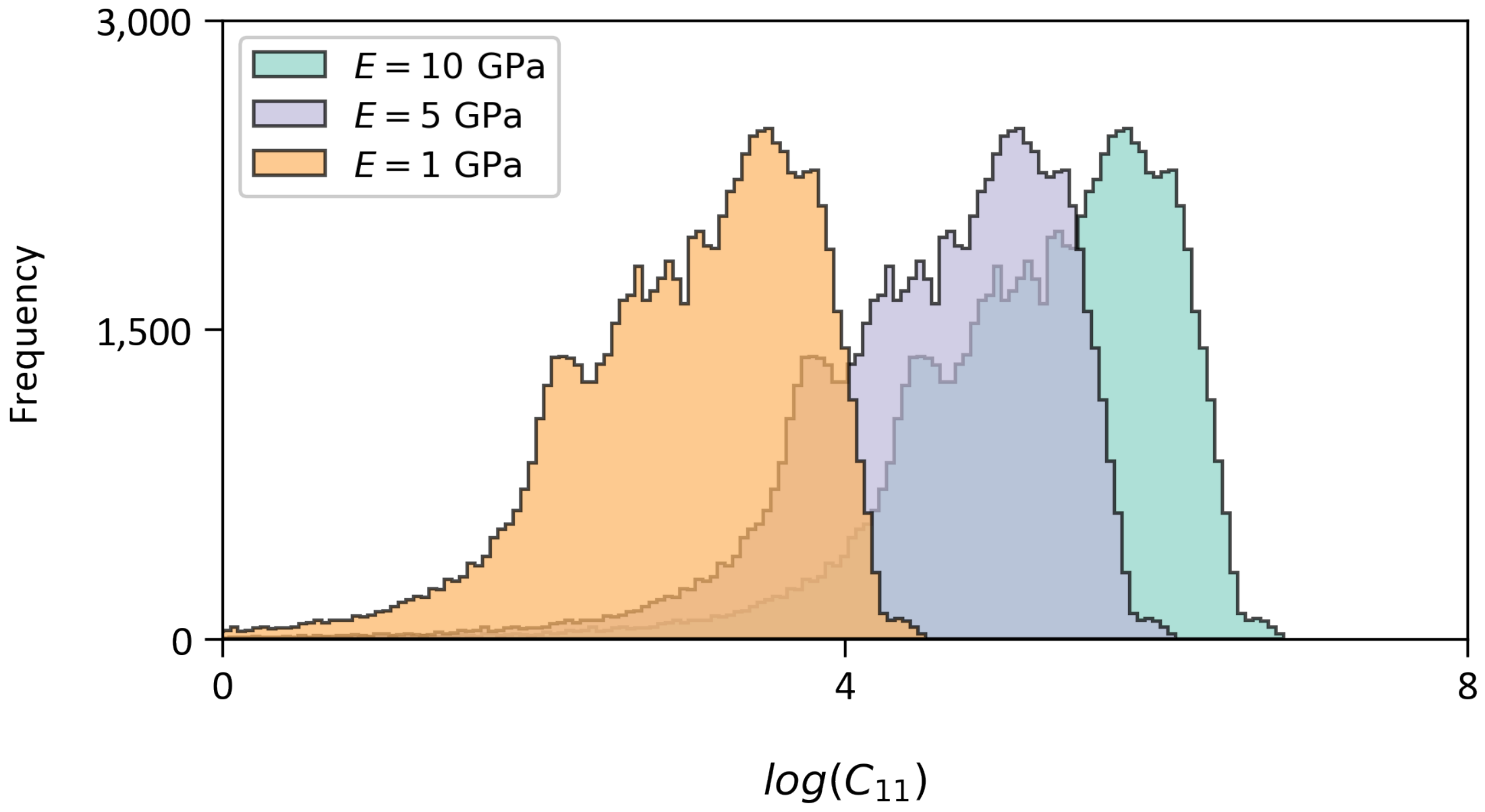

**Figure 5:** Histogram of the $C_{11}$ output data with a logarithmic transformation applied for various $E$ values.

## 2.5 CNN Architecture

The main components of a CNN involve convolutional and linear layers. Convolution layers can extract features from the image data and then these features are fed into linear layers, which can map to the output. There are thirteen layers used in the model which maps a two-channel input (the $E$ and $\nu$ overlaid images) to a three-value output ($C_{11}$, $C_{12}$ and $C_{33}$). Figure 6 gives a more detailed overview of the CNN architecture and the supplementary material Section S5 gives further details of the architecture.

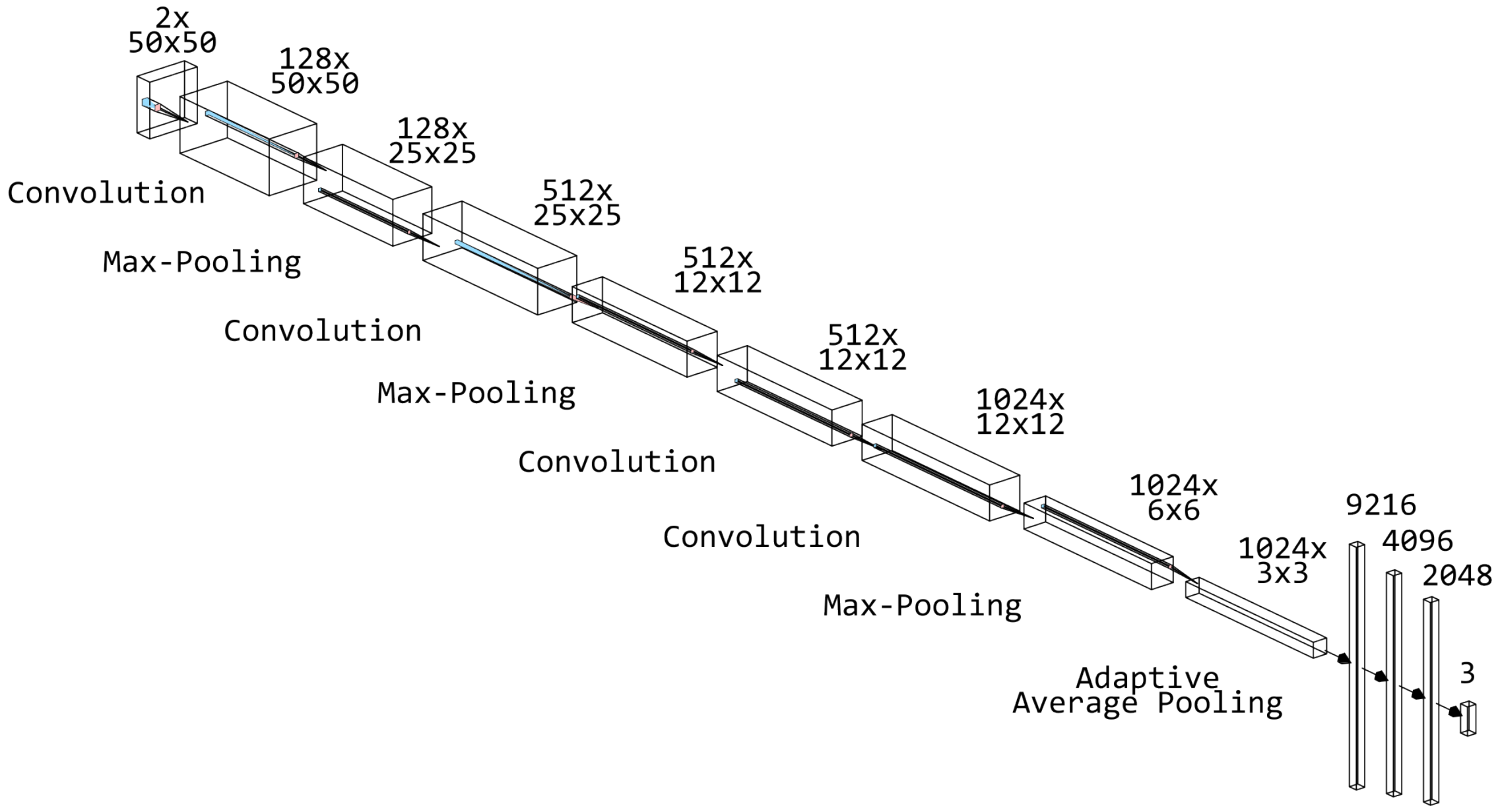

**Figure 6:** A schematic diagram of the CNN architecture.

For the loss function, Normalised Squared Error (NormSE) was used. This is considered to be a more appropriate choice compared to a commonly used Mean Squared Error (MSE) loss function. The latter can be biased toward the larger values considering a wide range of $E$ values is being used.

NormSE standardises the loss magnitudes according to the true labels. The composite loss function comprises a single loss value obtained from the summation of all three output components $C_{11}$, $C_{12}$ and $C_{33}$. NormSE is defined in Equation (3) where $y$ is the true label from homogenisation, $\widehat{y}$ is the predicted output from the CNN, and $n$ is the number of data points being considered. Using NormSE combined with the logarithmic transformations previously discussed, the loss magnitudes across all material classes are now comparable.

$$\text{NormSE} = \frac{\sum_{i=1}^{n} (y_i - \widehat{y}_i)^2}{\sum_{i=1}^{n} y_i^2} \tag{3}$$

For the purposes of hyperparameter tuning, and to give a simple demonstration, the network was trained on a single material. Details of this are given in the supplementary material Section S6. Consideration was given as to how this simple demonstration could be applied to other materials. Details of this are given in the supplementary material Section S7.

# 3 Mapping Generalisation Strategies

## 3.1 Localised Material Class Generalised Models

The idea here is to create an individual surrogate model for each of the eight material classes shown in Figure 1. By training on several data points that represent a specific material class, the strong interpolation capability of CNNs can be leveraged to predict the properties anywhere within that class of material. For computational efficiency minimising the number of training points that provide acceptable prediction accuracy is an important consideration. Hence, the model development was done iteratively. At the outset extremal points of the bubbles were chosen to represent their boundaries. The points chosen are the top (highest $E$ value), left (lowest $\nu$ value), base (lowest $E$ value) and the right (highest $\nu$ value). In some cases, there are overlapping points, e.g. in the Elastomer and Metal bubbles, the right and base data point are the same due to the shape of those materials’ property space. Using the extremal data points, the centroid of the bubble can also be located. The extremal points and the centroid can be considered as a minimalist representation of the materials bubble. Details of this are provided in the supplementary material Section S8.

Here, a “brute force” approach is used. It should be noted that each training point in the material space contains 87,473 topologies. Every single topology for all the training points is fed into the CNN model using an 80:20 train, test split. To evaluate the accuracy of the localised model, several evaluation points were chosen. These were designed to be as far from the training points in materials space as possible for an unbiased assessment of the model performance. This is also detailed in the supplementary material Section S8. They also contain all 87,473 topologies, and all these topologies are used for evaluation, none of which has been used in training. The model can be considered to have a high accuracy if the $R^2$ score corresponding to each of the interpolation test points is high (i.e. $R^2 > 0.9$).

The Ashby chart in Figure 1 shows that the material bubbles have very distinctive sizes, some covering a large area in the material space. While four or five training points might be sufficient to create a localised general mapping of the smaller bubbles, the larger bubbles require additional training points. Technical ceramics and composites are two examples of bubbles that would be considered relatively small. The Natural Materials bubble covers nearly the whole $\nu$ range and is the largest bubble. However, evaluation in $E$ is expected to be the dominant issue as this axis has a greater range. It is also worth noting that the Foams and Elastomers cover the very smallest $E$ values. This is where errors are likely to have the greatest effect.

All models were trained with their four or five initial training points. If, following evaluation, the model exhibited poor accuracy ($R^2 < 0.9$) then more training points were added iteratively until the tolerance was met ($R^2 > 0.9$). Additional points were chosen by finding the midpoint of $E$ between consecutive training data points in the logarithmic domain. The $\nu$ value corresponding to these new $E$ points could then be found by projecting on the edge of the bubble. It should be noted that in the proposed approach all the added training data points sit on the boundary of each material class. The centroid is the only training data point not on the boundary. Figure 7 provides an illustration of how the initial training, evaluation and additional training points were added to the Polymer bubble. This process was followed for all eight materials bubbles until either the evaluation points scored greater than 0.9 or adding more data points was computationally prohibitive. The supplementary material Section S8 gives an example of how adding points to the Polymers bubble iteratively increased the evaluation score.

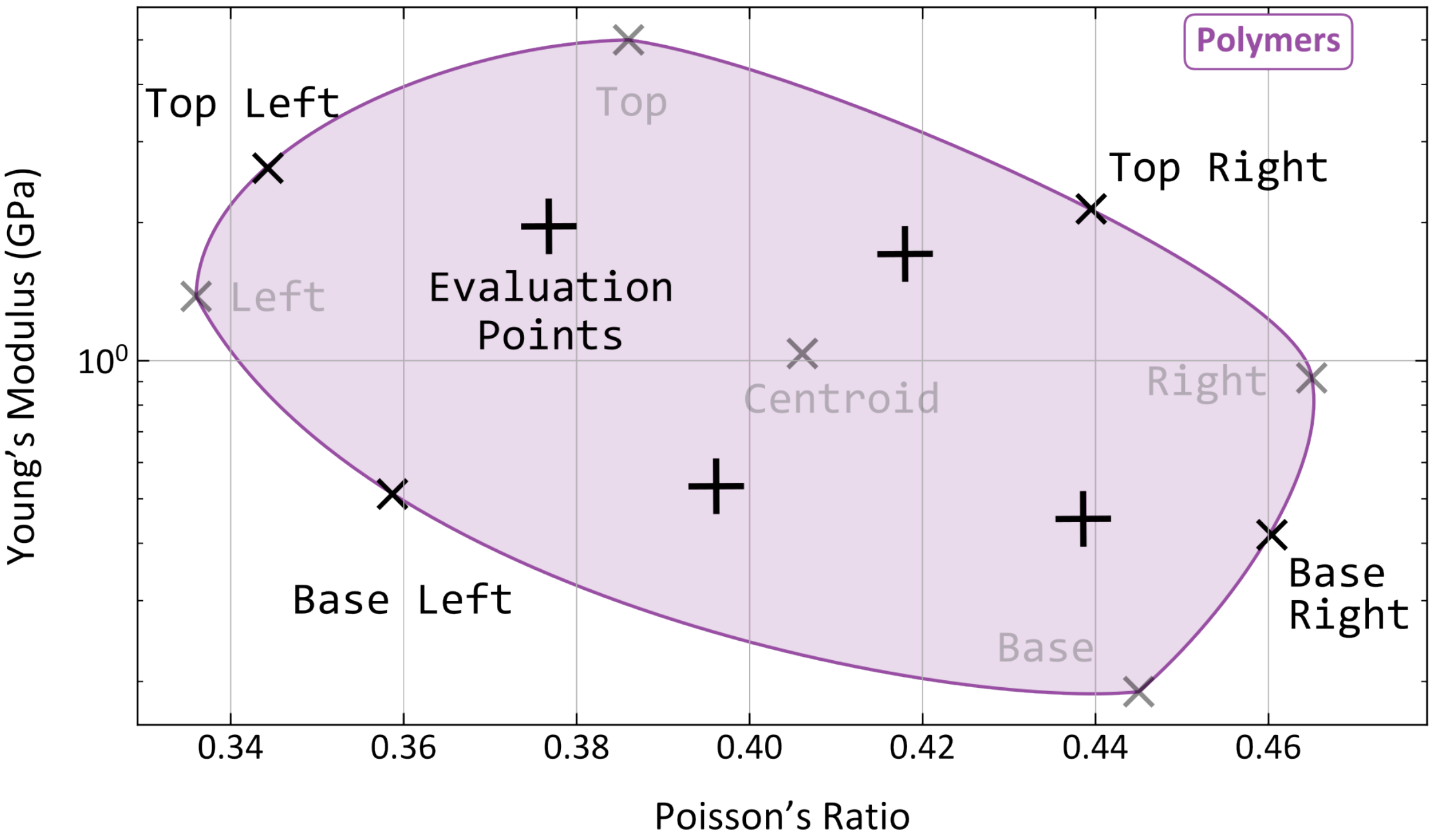

**Figure 7:** A diagram showing an example of selecting local model training points using the Polymers bubble. Original training points are noted by grey $\times$ and additional training points are noted by black $\times$. The diagram also uses black $\boldsymbol{+}$ symbols to denote evaluation points.

## 3.2 Global Generalised Grid Model

The idea of a global generalised grid model is to expand the training data points in the material space to uniformly cover the totality of design space encompassing all the material classes. The design space can be split into a grid of 65 training points. Thirteen $E$ values from $10^{-3}$ to $10^3$ GPa and five $\nu$ values of 0.09, 0.19, 0.29, 0.39, 0.49. The $E$ values are distributed such that each successive value is representing either a half-decade, or full decade increment e.g., 1000, 500, 100, 50, 10 etc. It is emphasised again that each point in the material space contains 87,473 topologies and a similar "brute force" approach is used here splitting all the data to 80:20 train-test ratio. To enable computation of such a comprehensive grid on the available workstation, the data points were stored using reduced numerical precision by converting them from 64-bit floating-point to 16-bit floating-point representation. The differences between the local and global grid models, including the effects of this precision reduction, were assessed through the comparison presented in Section 5.1. The comprehensive grid coverage is shown in Figure 8 representing 53 GB of training data. A grid consisting of interpolation and extrapolation values is used to evaluate the model, also shown in Figure 8. It should be noted that the $E$-axis of the materials design-to-property map (Figure 8) is generated analytically from a single homogenisation solve per $\nu$ for all the topologies rather than from independent solves at each of the 13 $E$ grid values. The same analytical scaling applies to the evaluation grid: the evaluation points are distinct from the training points, yet their ground-truth stiffness values along the $E$-axis are also obtained by rescaling a single reference solve per $\nu$, so the reduction in generation cost extends to the evaluation data used to quantify accuracy, not only the training data. A limited study was used to test that this grid would be suitable for evaluation.

Details of this study are given in the supplementary material Section S9. As before an $R^2$ value of 0.9 is set as the tolerance criterion, considering it as a good score for each evaluation point. This is itself informative: it establishes the sampling density required for reliable generalisation across the modulus range. Training on the full-decade $E$ values alone produced poor interpolation (mean $R^2$ of all points $\approx 0.70$, with negative values at some intermediate points), whereas adding the half-decade values raised the mean $R^2$ to approximately 0.99 (Supplementary Material Section S9). The half-decade grid spacing adopted here therefore reflects an empirically determined requirement for reliable evaluation, rather than an arbitrary choice.

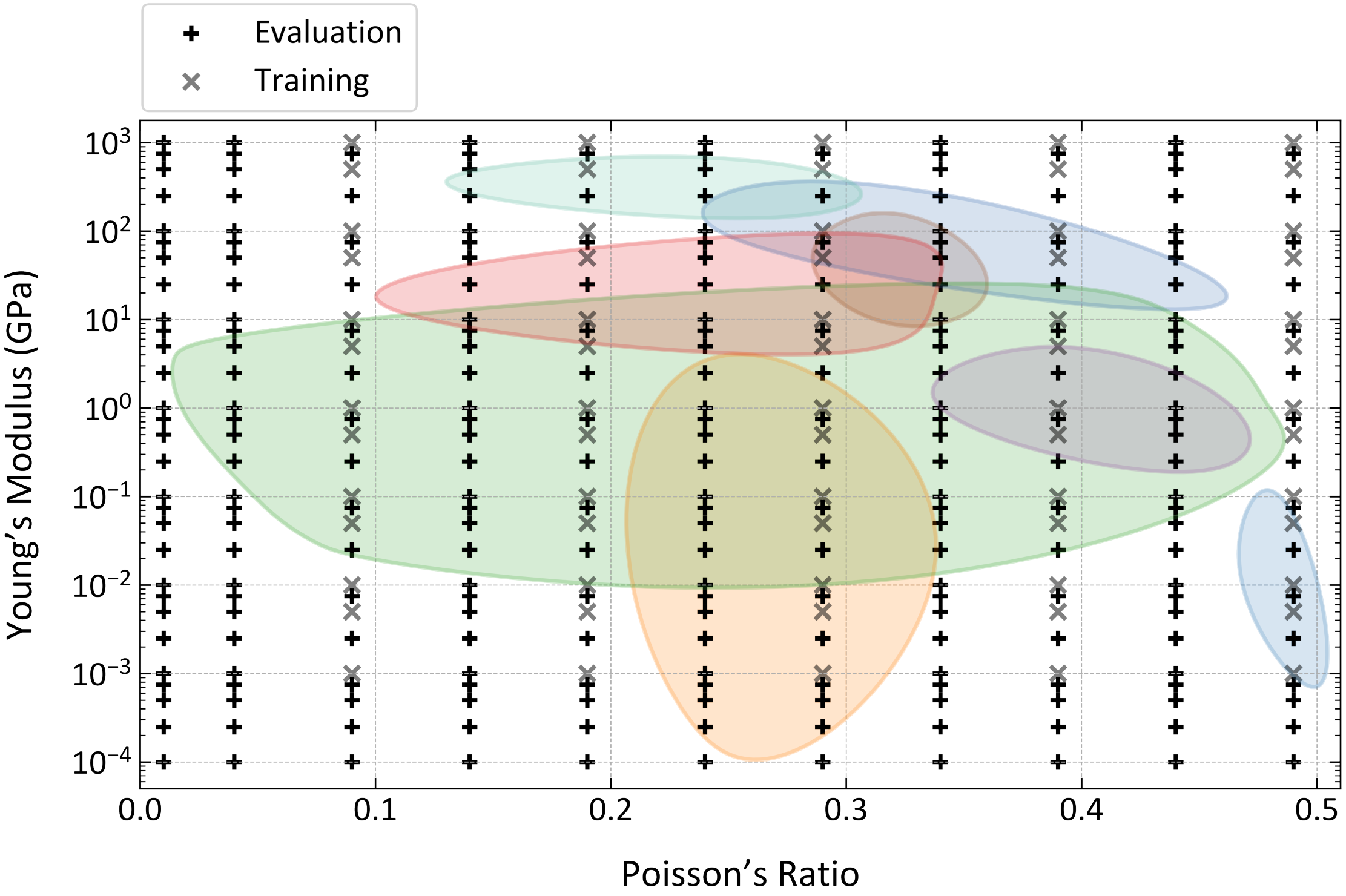

**Figure 8:** The Ashby chart with the grid-wise sampled training points shown in grey. The grid-wise evaluation points are shown in black. In this case the evaluation includes interpolation points as well as extrapolation points. This tests the extremes of the materials design space in addition to testing the extrapolation capabilities of the model.

## 3.3 Accelerated Global Generalised Model

In contrast to the “brute force” approach in the earlier model, the aim of this third approach is to accelerate the training process by utilising three key techniques, adaptive sampling, early stopping and progressive learning. Furthermore, to increase efficiency, the grid points were also limited to the space containing real material thus avoiding unattainable material spaces. Doing this manually results in 101 materials points available for use in training an accelerated model. This is shown in Figure 9.

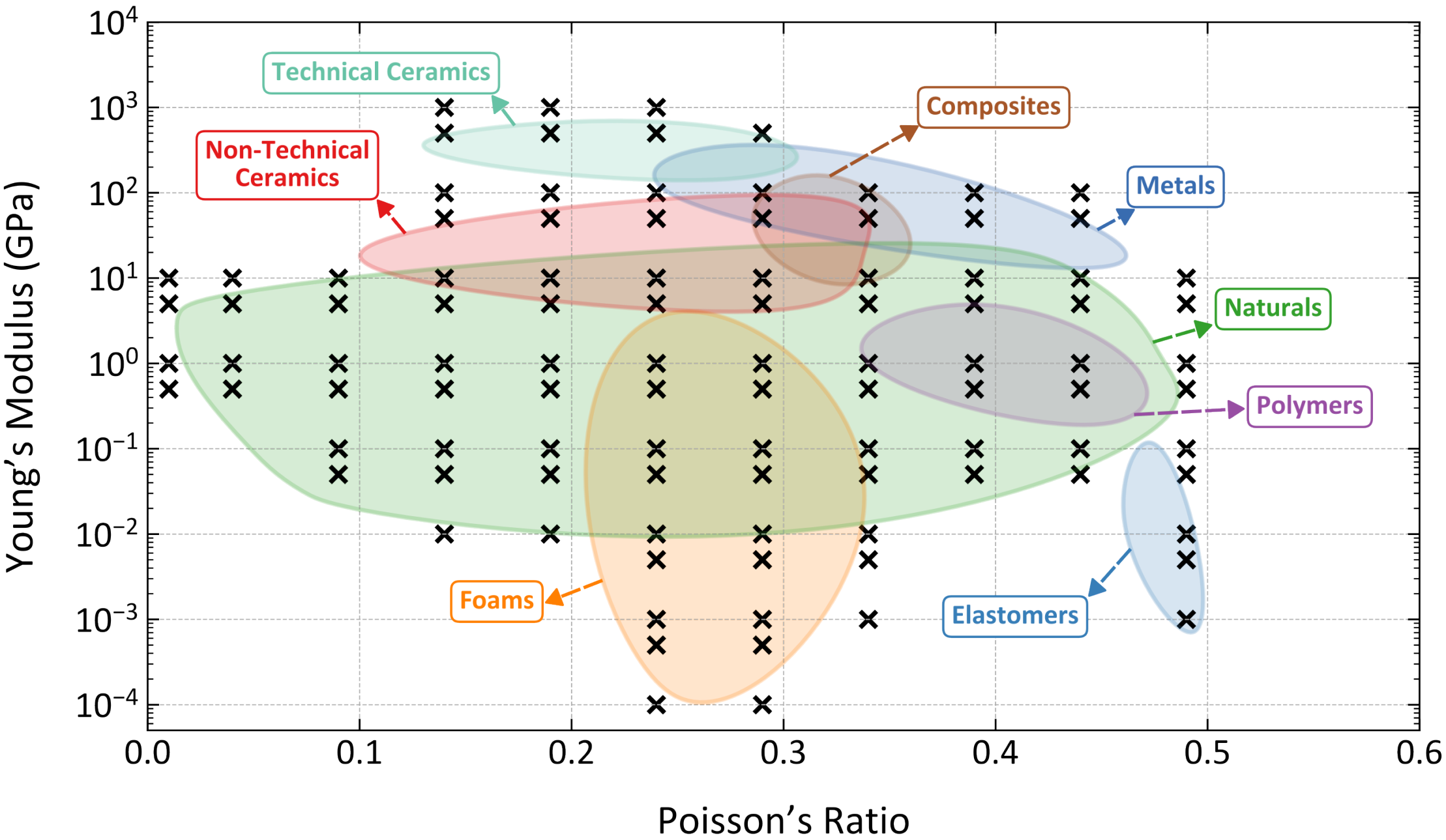

**Figure 9:** The materials design space with the training points now fitted to the materials domain.

In the previous approaches, each material data point contains over eighty thousand topologies and the model is expected to interpolate between materials. Subdividing the training data is expected to help with efficiency in accelerated training. Here, density ($\rho$) was used as an additional feature to split the subdivisions. The 87,473 topologies are first sorted by density, then split into ten groups each having either 8,748 or 8,747 topologies as shown in Figure 10 (a). This now gives 1,010 materials data training points as shown in Figure 10 (b). As shown in the figure, due to the underlying structure of the dataset, each density group contains a comparable number of topologies; however, the range of densities represented within each group varies. In particular, density groups 1 and 10 span the widest density ranges. Across the full dataset (the 87,473 topologies evaluated at every material point), 10,299 data points have a negative $C_{12}$ (i.e. auxetic responses), thereby precluding direct logarithmic transformation. Although shifting the logarithmic scale (similar to the approach adopted in the previous section) can be implemented to tackle the issue, to maintain a streamlined and computationally efficient workflow it was decided to exclude these cases. It should be noted that these cases cover approximately 0.12% of the database and it is expected to have minimal impact on the overall fidelity and generalisability of the model.

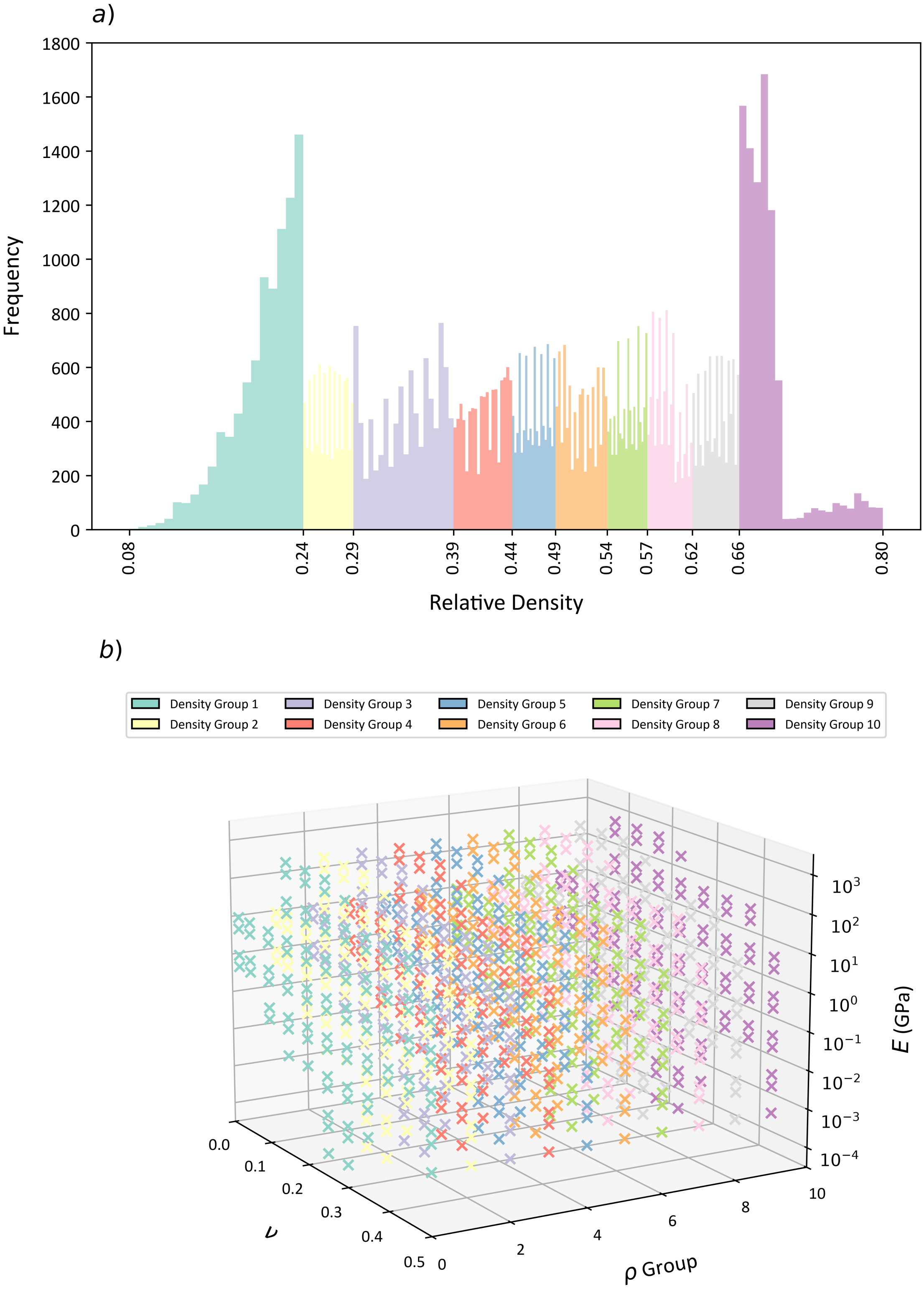

**Figure 10:** a) The density histogram of topologies when they have been divided into a roughly equal number of topologies in each group. b) the 1,010 training points plotted along the three main categories, $E$, $\nu$, and $\rho$.

The learning process was be conducted in an iterative manner, meaning not all the available data points were utilised in the initial iteration; instead, adaptive sampling was employed. A small dataset is used as the starting point, and the training dataset slowly increases in size over several iterations.

The process starts by randomly selecting a subset of the database to use for initial training. A model is trained and then evaluated corresponding to the remaining data points. The regions within the input domain corresponding to the worst performance of the model (those with the lowest $R^2$) are identified and then included in the training dataset for the next iteration. A simplified diagram of this process is shown in Figure 11.

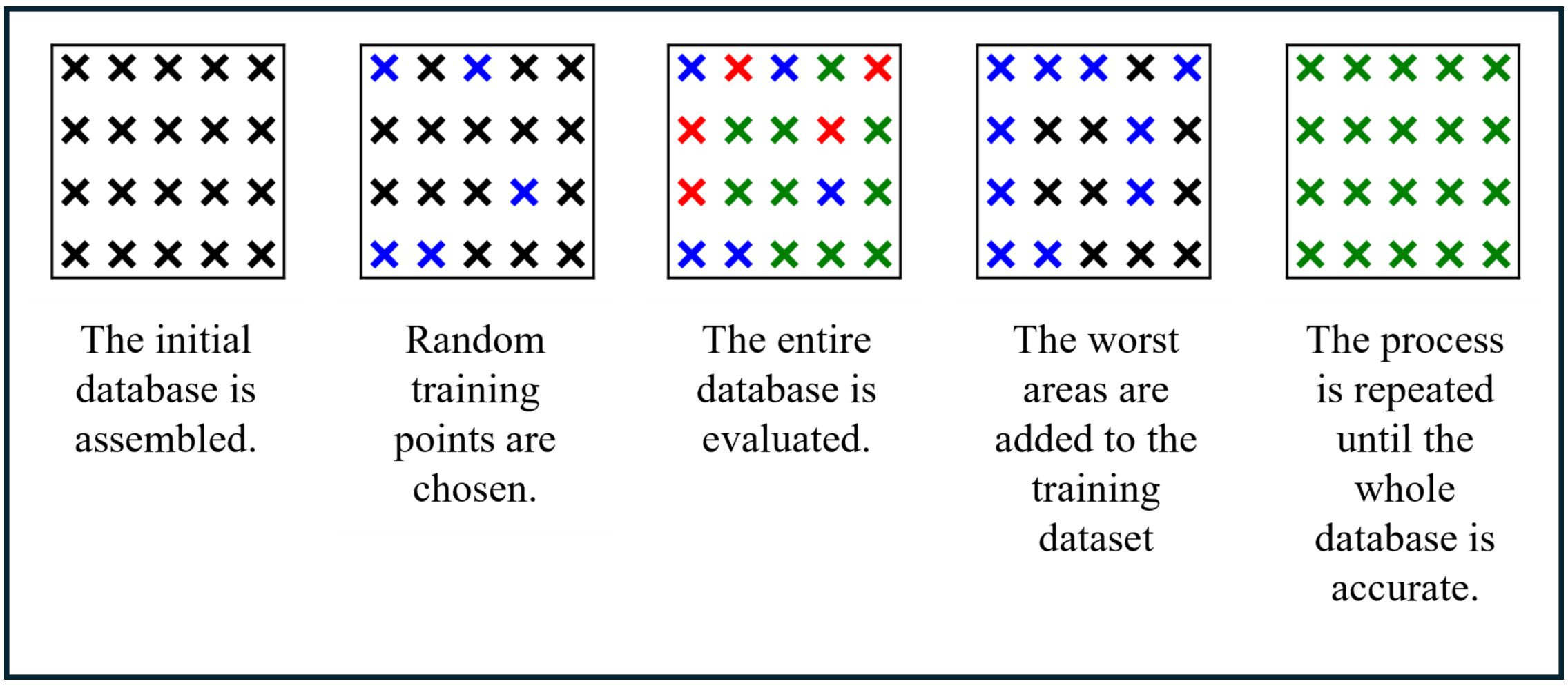

**Figure 11:** A diagram explaining the adaptive sampling process. The black points represent unused data points in training. The blue points represent data points used for training. The red points represent poor performing interpolation points and the green the good performing interpolation points.

Early stopping is a technique commonly used in neural networks to stop training when performance parameters have achieved a desired level of accuracy. Previously, the models have been allowed to run for a fixed number of epochs and the best model recorded. Early stopping monitors the loss in real time and terminates the training process if no significant improvement is observed over a predefined number of epochs relative to the best-performing model.

Finally, progressive learning is considered here as a variation of transfer learning. They share similarities because information already learnt by a trained neural network is reused for another task (Fayek et al., 2020). Progressive learning uses warm starting with prior iterative knowledge to aid learning, continually fine tuning a single model over time as more data is added to the training dataset. When the model is trained on iteration 1, it learns a substantial amount of information about the dataset. To avoid losing all this knowledge, the trained model from iteration 1 is reused as the starting point for the model on iteration 2. The final model of iteration 2 is reused as the starting point for iteration 3 and so on for as many iterations as required. At each iteration the model is progressively trained rather than restarting the learning. The rationale for using such a warm-start strategy is that the computational time is not spent retraining the model with random weights and biases from the start at every iteration to acquire knowledge already attained. Instead, the model weights and biases are only updated to incorporate any new data added at each subsequent iteration. Thus, by incorporating both new and prior training data in the learning process, it is implicitly ensured that the model does not forget what it has learnt previously, mitigating catastrophic forgetting, a common pitfall of knowledge transfer. The concept of progressive learning is shown diagrammatically in Figure 12.

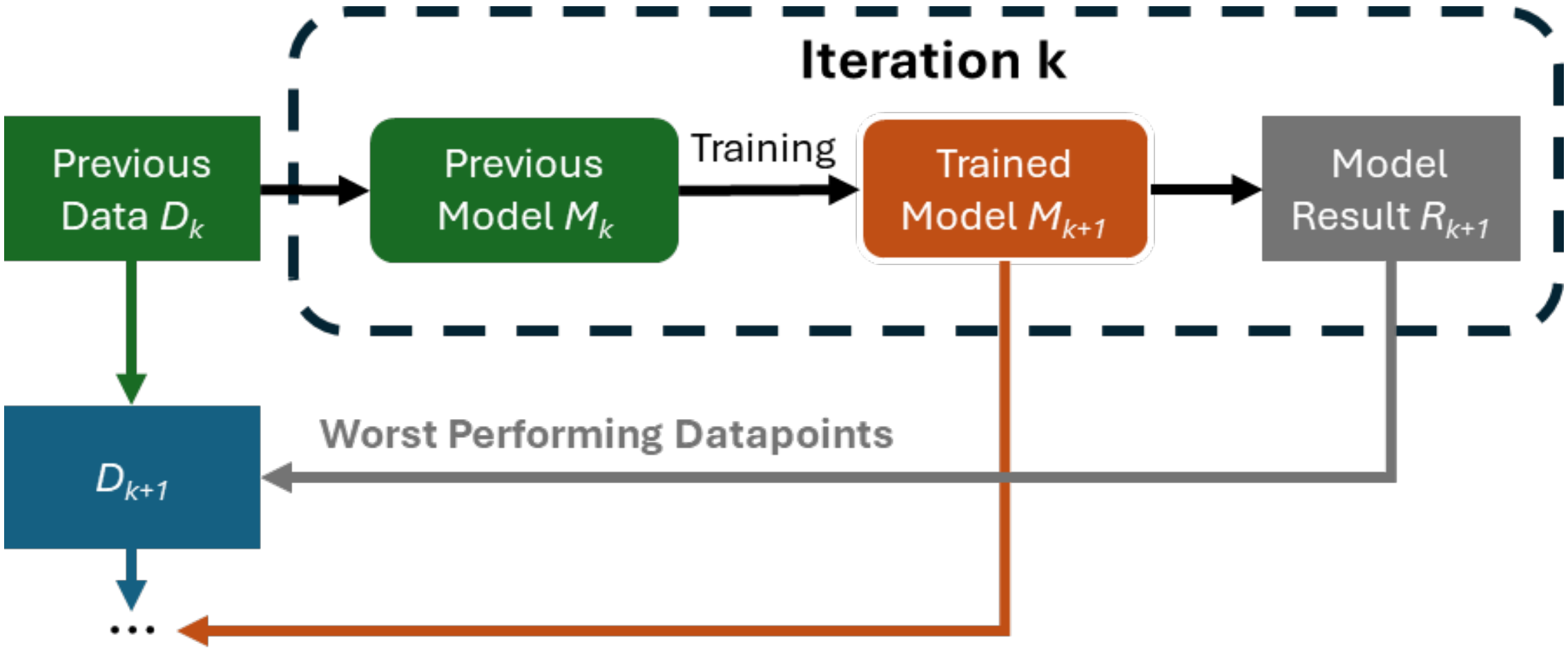

**Figure 12:** A diagram showing the process of a single progressive learning and adaptive sampling iteration. The process can start with an initial dataset $D_0$ and an initial random model $M_0$. It can then continue for as many iterations as required to achieve good regression results.

Using all three acceleration techniques in combination is likely to lead to lower performance and greater instability in the earlier iterations as less training is being done per iteration. Therefore, multiple iterations are required to achieve the desired level of accuracy. Each iteration can be evaluated for accuracy using the previously described $R^2$ metric. The minimum, average and maximum accuracy value for all the data points in each iteration can be compared to the defined minimum ($R^2$ of 0.9) to study how the model performs over multiple iterations.

## 3.4 Protocol for Assessing Topology Generalisation

The three strategies described above assess generalisation across the material design space defined by $E$ and $\nu$. However, because the same topology is evaluated at multiple material points, an 80:20 train–test split does not necessarily provide a topology-independent assessment. A topology excluded from training at one material point may have been included elsewhere with different constituent material properties. Consequently, the previous evaluations demonstrate material-space prediction but do not directly establish whether the CNN can predict the properties of previously unseen topologies.

To assess topology generalisation explicitly, the accelerated model was retrained after completely withholding a fixed subset of topology identities from every $E$, $\nu$ combination and from every iteration of adaptive sampling. Two levels of topology withholding were considered. First, a 70:20:10 train, test, evaluate split was used, for which 10% of the topologies formed an independent topology-evaluation set. Second, a 56:14:30 split was considered, for which 30% of the topologies were withheld and the remaining 70% were divided using an 80:20 train, test split. The second experiment therefore provides a more demanding assessment of topology generalisation while also examining the effect of reducing the volume of training data.

For both experiments, the withheld topologies were selected using density-stratified random sampling. Within each density group, either 10% or 30% of the topology identities were randomly assigned to the evaluation set. This ensured that the withheld set remained representative of the density distribution of the complete topology dataset. The selected topology identities were then excluded globally, such that none of their associated responses at any material point were available during model training, adaptive sampling or internal testing. The resulting models were evaluated separately on the topologies included in model development (seen topologies) and on the independently withheld topologies (unseen topologies). Their performance was subsequently compared with that of the accelerated model trained using the complete topology dataset.

# 4 Results

## 4.1 Localised General Models

As previously discussed, extremal points of the material-class bubbles were chosen to represent their boundaries. The number of extremal points was increased systematically until good performance for each model was obtained, as discussed in Section 3.1. The models were evaluated for interpolation points within the domain, specifically chosen to be far from the training data points for a fair assessment. The accuracy of the data points was evaluated using an $R^2$ regression score. The final (and best) iteration of each local model can be seen in Figure 13. Key data about all the models and their iterations is summarised in Table 1. The total amount of data required for all the local models is approximately 239 GB (approximately equivalent to 60 GB if converted to 16-bit floating-point representation).

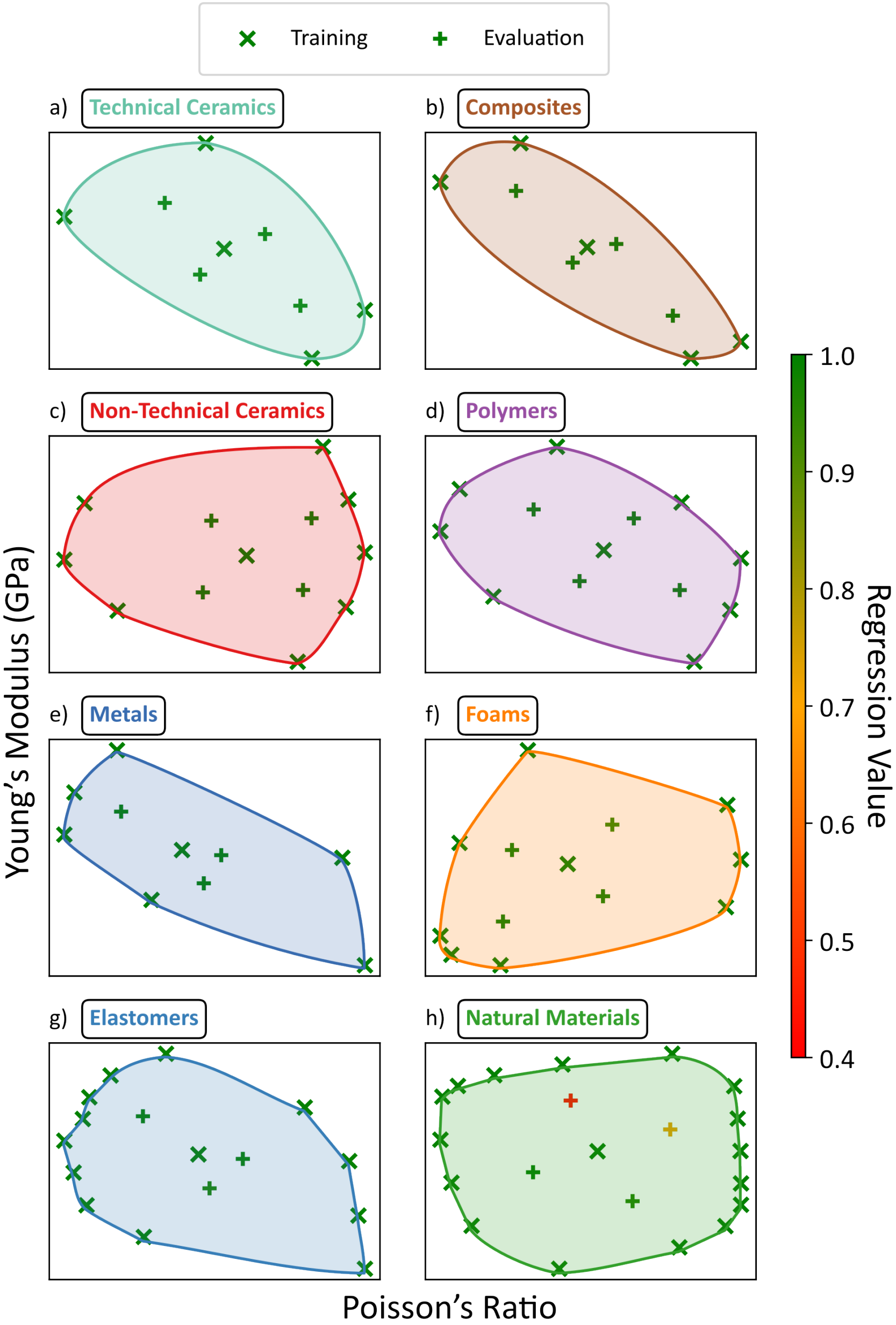

**Figure 13:** a) – h) The bubble plots of the eight local models with the training points and evaluation test data shown. The error metric used is the $R^2$ regression value.

**Table 1:** A summary of key data about each of the iterations of the eight local models.

| Material Class | Local Model Iteration | Approximate Amount Training Data (GB) | Minimum $R^2$ Accuracy of Evaluation Data Points | Average $R^2$ Accuracy of Evaluation Data Points | Maximum $R^2$ Accuracy of Evaluation Data Points |
| --- | --- | --- | --- | --- | --- |
| Technical Ceramics | 1 | 16 | 0.997 | 0.998 | 0.998 |
| Composites | 1 | 16 | 0.997 | 0.998 | 0.998 |
| Non-Technical Ceramics | 1 | 16 | 0.867 | 0.927 | 0.983 |
| | 2 | 29 | 0.995 | 0.997 | 0.998 |
| Polymers | 1 | 16 | 0.472 | 0.668 | 0.855 |
| | 2 | 29 | 0.998 | 0.999 | 0.999 |
| Metals | 1 | 13 | 0.837 | 0.900 | 0.998 |
| | 2 | 23 | 0.998 | 0.998 | 0.999 |
| Foams | 1 | 16 | -0.106 | 0.454 | 0.982 |
| | 2 | 29 | 0.944 | 0.979 | 0.998 |
| Elastomers | 1 | 13 | 0.653 | 0.874 | 0.996 |
| | 2 | 23 | 0.803 | 0.927 | 0.994 |
| | 3 | 42 | 0.974 | 0.988 | 0.996 |
| Natural Materials | 1 | 16 | -3.17 | -1.00 | 0.535 |
| | 2 | 29 | -8.56 | -2.46 | 0.915 |
| | 3 | 55 | 0.438 | 0.781 | 0.996 |

Technical ceramics and composites have two of the smallest bubbles. They, therefore, only required five training points and returned an $R^2$ accuracy of 0.997 for the worst evaluation point. Training times are directly linked to the amount of training data required, therefore these are computationally the cheapest models to train. Metals (requiring seven training points), as well as Polymers, and non-technical ceramics (requiring nine training points) all scored very highly. Their lowest evaluation accuracy scores were greater than 0.99. The foams’ bubble is the second largest bubble and scored 0.944 using nine training points. Although still a high value, the foam’s accuracy is lower than the other models. Although the elastomer bubble is not the largest, to accurately interpolate this region, thirteen training points were needed, scoring a minimum of 0.974. The natural materials bubble is by far the largest. Even using seventeen training points, it has a minimum score of only 0.438. This is significantly lower than the other models whilst already becoming a prohibitively substantial model. The bubble spans almost the entire $\nu$ range and over four orders of magnitude in the $E$ range. Note that the earlier iterations of the natural materials model, and the first iteration of the foams model, produced negative $R^2$ scores (worse than predicting the mean), underlining that the local approach breaks down for the largest bubbles until they are heavily sampled. Although the local sampling technique is suitable for small local areas of the materials space, it is worth considering the entire design space as one single generalised model.

## 4.2 Global Generalised Grid Model

Here, the results of a single generalised model trained covering the whole design space will be assessed. The results data is shown in Figure 14. This includes both interpolation and extrapolation evaluation points. The lowest accuracy score seen is 0.921. The average score is 0.987 and the lower quartile is 0.983. Overall, 95% of the evaluation points score 0.95 or higher. This shows a global grid model can perform as a high accuracy generalised model for mapping micro-architectures and materials to homogenised elastic properties.

The grid model offers several advantages, including a reduced requirement for training data compared to using multiple local models, broader coverage of the design space, and elimination of the need to maintain multiple models. Additionally, it enables extrapolation into extremal regions of the dataset. However, because the model still relies on a “brute force” training approach, it remains inefficient in terms of model size and training time.

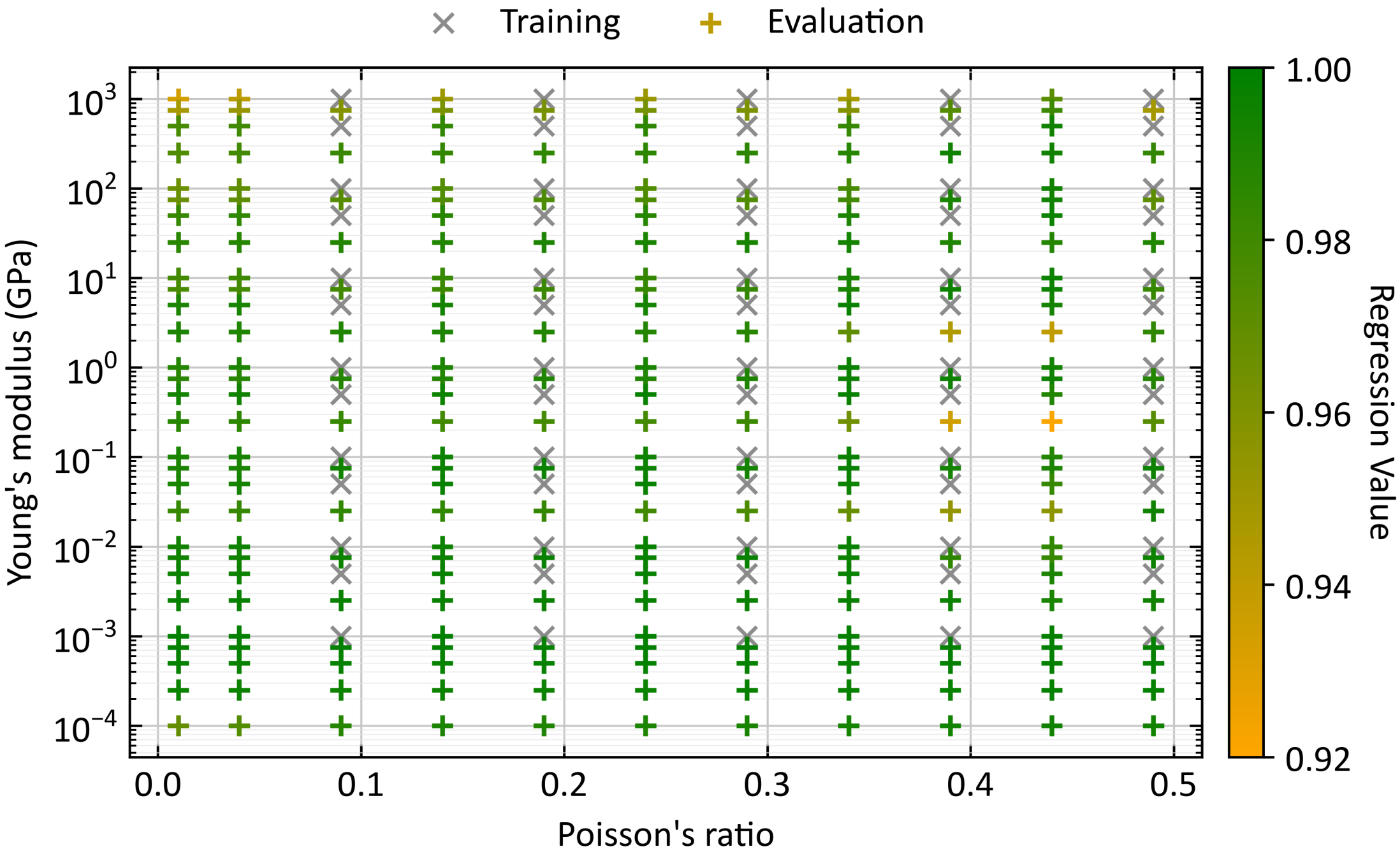

**Figure 14:** The training and evaluation data plotted with the $R^2$ regression scores shown in colour.

## 4.3 Accelerated Generalised Model

The accelerated model presented here makes use of three key techniques: adaptive sampling, early stopping and progressive learning. These three techniques were added to the model sequentially. Further details about the techniques and about how they were added are contained in the supplementary material Section S10.

To consider how the model performs during each iteration Figure 15 a) shows the progression of $R^2$ scores through training iterations. In total, 15 iterations were required to achieve the minimal accuracy value, $R^2 > 0.9$. However, the highest minimum accuracy results were found after 24 iterations. This iteration achieved the highest minimum, maximum and average $R^2$. The accelerated model can achieve a higher minimum $R^2$ than the global generalised grid model. The minimum score was 0.940, the average score was 0.988 with 99% of the data points scoring 0.962 or higher. Only 15 GB of training data is required for this model with a cumulative time of 54 hours to reach iteration 24. These results establish the ability of the accelerated model to interpolate across the material design space to unseen material points.

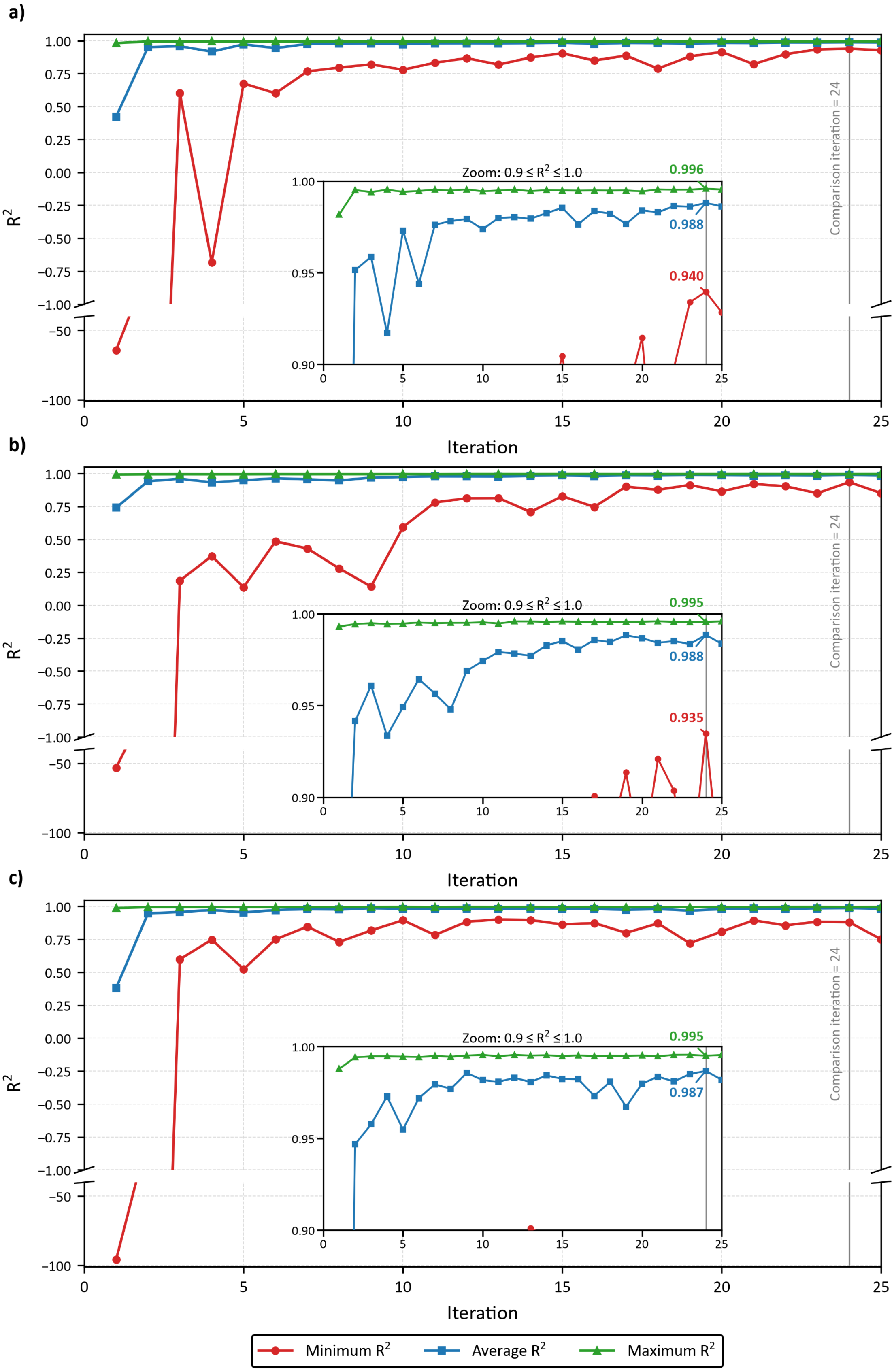

**Figure 15:** Evolution of model performance over the iterations. Minimum, mean, and maximum $R^2$ values at each iteration are displayed using a broken vertical axis. The inset magnifies the $R^2$ range. The vertical grey line identifies iteration 24, selected as the comparison iteration. a) the full accelerated model, b) the accelerated model with 10% of topologies withheld, c) the full accelerated model with 30% of topologies withheld.

## 4.4 Generalisation to Unseen Topologies

To assess the performance of the model against unseen topologies, the accelerated model was retrained using the method described in Section 3.4 by withholding a portion of topologies from being seen by the model. Performance was evaluated separately for the seen and unseen topology subsets to determine whether withholding topologies introduced an additional loss of predictive accuracy.

### 4.4.1 10% Topologies Withheld

Combining all three acceleration techniques and reducing the amount of data available for training is likely to lead to lower performance and greater instability in the earlier iterations as seen before in the accelerated model. Figure 15 b), shows the progression of $R^2$ scores during training. Although only 17 iterations were required to first achieve the minimal accuracy value, $R^2 > 0.9$, the training remained unstable and even after 25 iterations the minimum could not be consistently achieved.

For comparison with the accelerated model trained using the complete topology dataset, iteration 24 was selected as the common iteration across both withheld models. When 10% of topologies were withheld, this iteration produced the highest minimum and average $R^2$ scores, while its maximum score was only 0.001 below the highest value observed across all iterations. For the 90% seen data the accelerated model achieved a minimum score of 0.935, an average score of 0.988 with 99% of the data points scoring 0.956 or higher. Only 13 GB of training data is required for this model with a cumulative time of 50 hours. For the 10% unseen data the accelerated model achieved a minimum score of 0.932, an average score of 0.988 with 99% of the data points scoring 0.954 or higher.

The close agreement between the two datasets shows that the model can generalise well to a number of unseen topologies. Table 2 lists the ten lowest-scoring material points for each subset. Nine material points are common to both lists, and their scores are closely matched. This suggests that the lowest-performing regions are governed primarily by combinations of material properties and relative density, rather than by whether the evaluated topologies were present during training. Seven of the ten lowest scoring seen data points have an $E$ value of 0.5 GPa indicating that this region of the material space remains comparatively difficult to resolve for the 10% of data that was withheld. Given that training points are still being added at iteration 25, this suggests further training would continue to bring increased accuracy and stability. This further training would be computationally more feasible given the reduced amount of data being used for training.

**Table 2:** The ten worst performing materials points for the 10% dataset for both the seen and unseen topologies.

| Seen Topologies | | | | Unseen Topologies | | | |
|---|---|---|---|---|---|---|---|
| $E$ | $\nu$ | $\rho$ group | $R^2$ | $E$ | $\nu$ | $\rho$ group | $R^2$ |
| 0.5 | 0.01 | 1 | 0.935 | 0.5 | 0.01 | 1 | 0.932 |
| 0.0005 | 0.29 | 1 | 0.938 | 0.0005 | 0.29 | 1 | 0.938 |
| 0.5 | 0.01 | 2 | 0.941 | 0.5 | 0.01 | 2 | 0.940 |
| 0.5 | 0.04 | 1 | 0.943 | 0.5 | 0.04 | 1 | 0.940 |
| 0.5 | 0.49 | 1 | 0.948 | 0.5 | 0.49 | 1 | 0.947 |
| 0.5 | 0.01 | 3 | 0.952 | 0.5 | 0.01 | 3 | 0.952 |
| 0.5 | 0.04 | 2 | 0.954 | 50 | 0.14 | 1 | 0.954 |
| 50 | 0.14 | 1 | 0.954 | 1 | 0.49 | 5 | 0.954 |
| 1 | 0.49 | 5 | 0.955 | 0.5 | 0.04 | 2 | 0.954 |
| 0.5 | 0.49 | 2 | 0.956 | 1 | 0.49 | 6 | 0.954 |

### 4.4.2 30% Topologies Withheld

Withholding 30% of the topologies further reduced the volume of data available for training and was therefore expected to increase the variability observed during the earlier iterations. Figure 15 c, shows the progression of $R^2$ scores through training iterations. Although only 13 iterations were required to first achieve the minimal accuracy value, $R^2 > 0.9$ the training remained unstable and even after 25 iterations the minimum could not be consistently achieved. Again, to allow for comparison between the models, the 24th iteration was selected for comparison. It was not the best performing model according to the minimum $R^2$ value but showed the highest average $R^2$ with the maximum being 0.001 less than the best score. For the 70% seen data the accelerated model achieved a minimum score of 0.880, an average score of 0.987 with 99% of the data points scoring 0.947 or higher. Only 9 GB of training data is required for this model with a cumulative time of 40 hours. For the 30% unseen data the accelerated model achieved a minimum score of 0.881, an average score of 0.986 with 99% of the data points scoring 0.945 or higher.

Although the minimum scores fell below the set criterion, the distributions for the seen and unseen subsets remained closely matched. This indicates that the reduction in worst-case performance resulted primarily from the smaller training dataset, rather than from an inability to predict unseen topologies. Table 3, showing the ten worst performing material points, supports this interpretation. All ten of the lowest-scoring material points are common to the seen and unseen datasets, with only small differences in their accuracy scores. Eight of these ten points occur at an $E$ of 5 GPa, again indicating a localised region of material space in which the model remains less stable for the training setup used here. Further iterations may improve this region, and the reduced data volume and training time would make additional iterations computationally inexpensive. Nevertheless, the lower minimum scores demonstrate a clear trade-off between training efficiency and accuracy when 30% of the topology data is withheld.

**Table 3:** The ten worst performing materials points for the 30% dataset for both the seen and unseen topologies.

| Seen Topologies | | | | Unseen Topologies | | | |
|---|---|---|---|---|---|---|---|
| $E$ | $\nu$ | $\rho$ group | $R^2$ | $E$ | $\nu$ | $\rho$ group | $R^2$ |
| 5 | 0.01 | 1 | 0.880 | 5 | 0.01 | 1 | 0.881 |
| 5 | 0.01 | 2 | 0.891 | 5 | 0.01 | 2 | 0.891 |
| 5 | 0.01 | 3 | 0.901 | 5 | 0.01 | 3 | 0.900 |
| 5 | 0.01 | 4 | 0.913 | 5 | 0.01 | 4 | 0.914 |
| 0.1 | 0.49 | 1 | 0.928 | 0.1 | 0.49 | 1 | 0.927 |
| 5 | 0.01 | 5 | 0.932 | 5 | 0.01 | 5 | 0.931 |
| 0.05 | 0.49 | 1 | 0.934 | 0.05 | 0.49 | 1 | 0.935 |
| 5 | 0.04 | 1 | 0.939 | 5 | 0.04 | 1 | 0.939 |
| 5 | 0.04 | 2 | 0.942 | 5 | 0.04 | 2 | 0.943 |
| 5 | 0.04 | 3 | 0.947 | 5 | 0.04 | 3 | 0.945 |

Figure 16 shows the regression distribution for iteration 24, with (a) showing the original results, then (b) and (c) showing the 90% seen and 10% unseen respectively before then (d) and (e) showing the 70% seen and 30% unseen respectively. This highlights how the 30% withheld produces two points below the minimum with the original result producing the most accuracy. It also highlights how the worst performing areas are common across seen and unseen data, suggesting that the model generalises well and that volume of the data is the key component in achieving high accuracy scores.

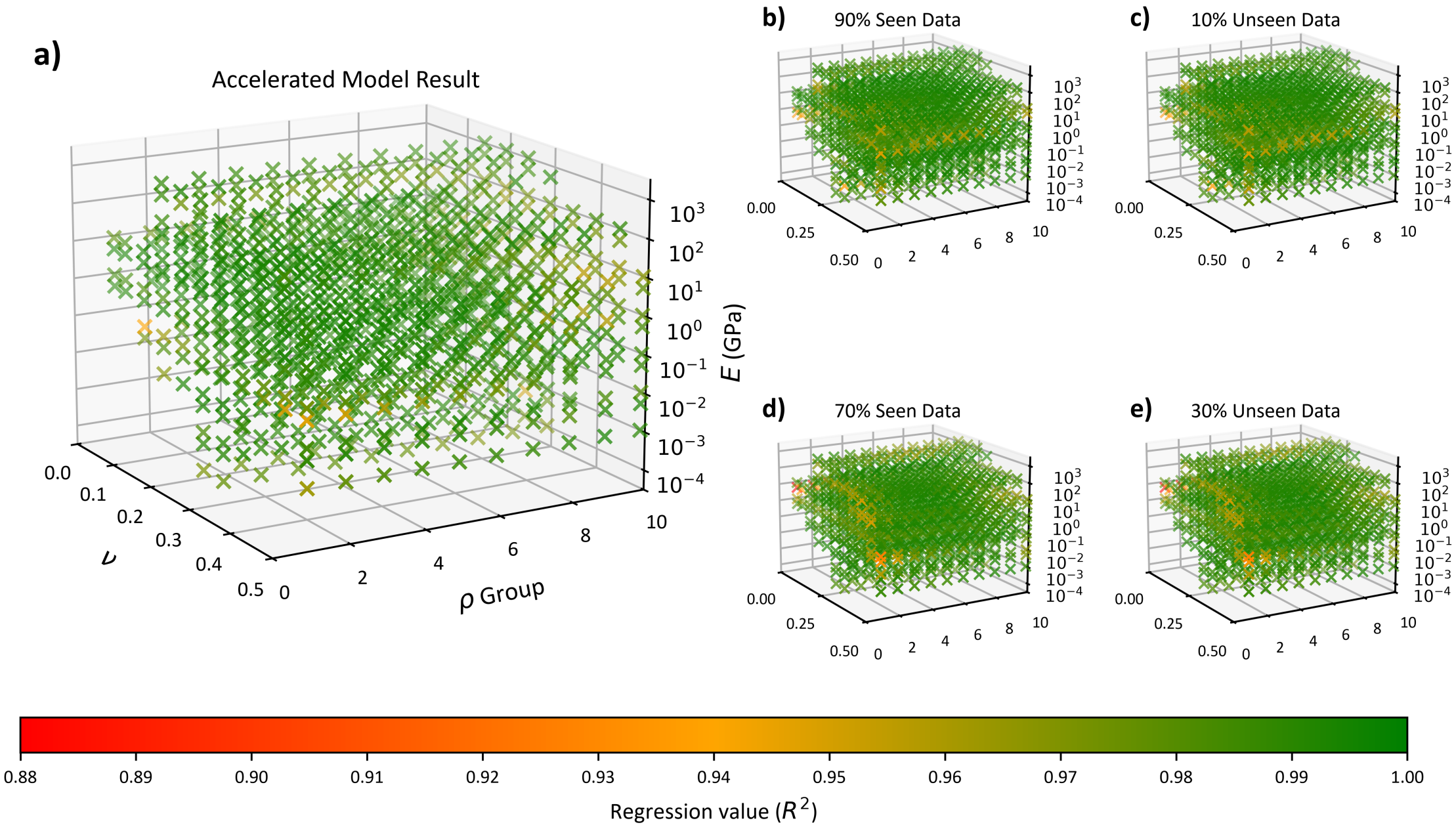

**Figure 16:** The complete regression performance for iteration 24. a) Primary result obtained using the accelerated model. b, c) Results for the 10% withheld data split, showing b) seen and c) unseen-data performance. d, e) Corresponding results when 30% of the data were withheld, showing d) seen and e) unseen-data performance.

# 5 Discussion

## 5.1 Comparing Global Grid and Local Models

As one of the most accurate models the local metal model was selected to evaluate the ability of the global grid model to predict responses within a region represented by a specialised local model. The grid model was used to evaluate three groups of material-property combinations. The seven boundary and centroid points used to train the local model, three evaluation points located within the metal material envelope, and two previously unevaluated points representing aluminium and steel. The relevant region of the design space is shown in Figure 17, and the material properties and prediction results are summarised in Table 4.

As expected, the local model achieved very high $R^2$ scores when evaluating its training points, with values ranging from 0.998 to 0.999. It also performed strongly at the interior evaluation points and at the unseen aluminium and steel points, which were not used in its training. The global grid model achieved slightly lower but consistently high scores across all three groups, ranging from 0.974 to 0.995. Its mean $R^2$ score was 0.985, compared with 0.998 for the local model.

These results indicate that the global grid model can predict responses accurately within the region covered by the local metal model, despite not having been trained using the specific evaluation points listed in Table 4. The modest reduction in performance relative to the specialised local model is expected and suggests that the global grid model provides good interpolation across the material-property design space.

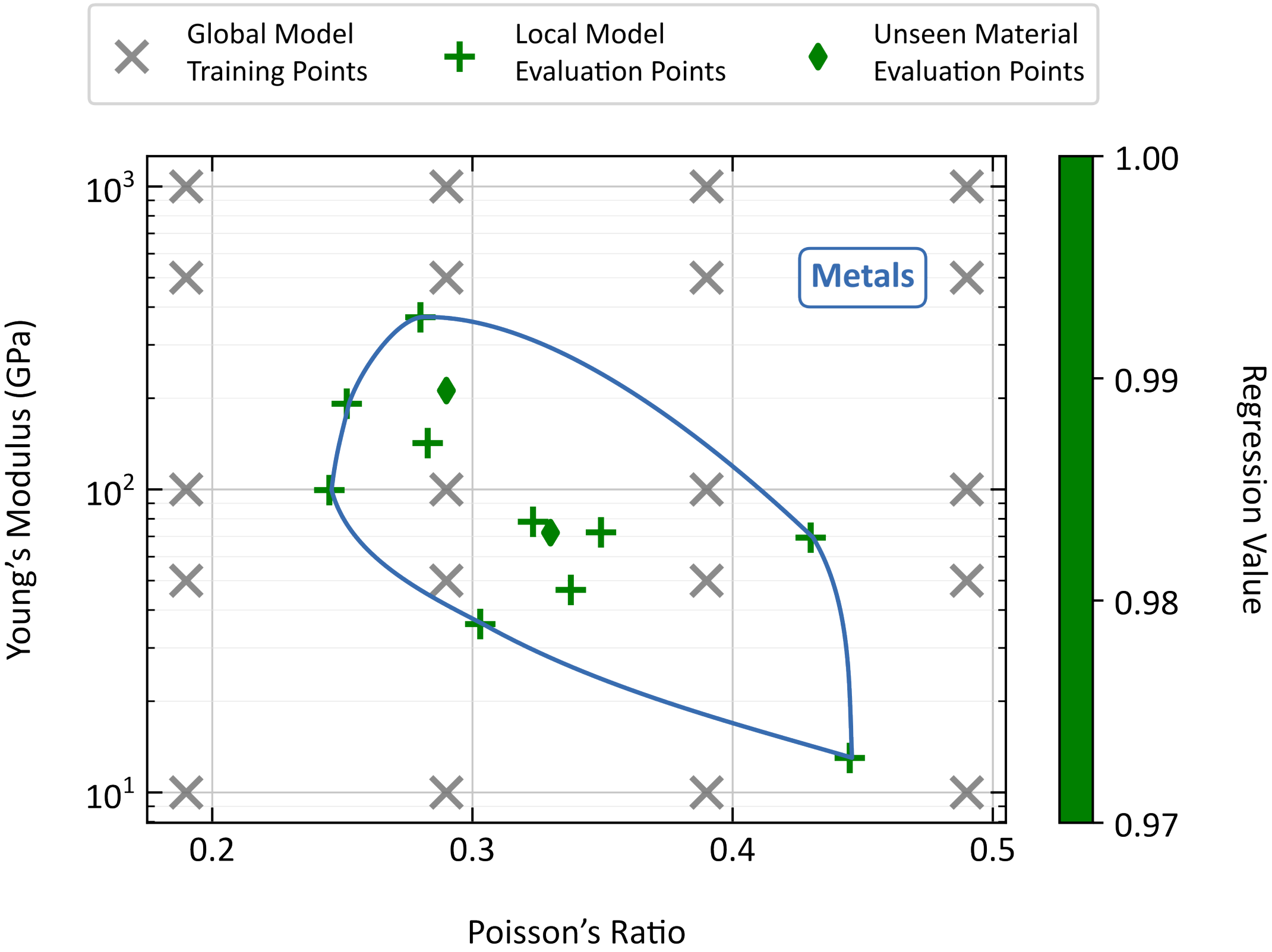

**Figure 17:** The region of the material-property design space used to compare the local metal model with the global grid model. The displayed $R^2$ scores were obtained by using the global grid model to predict the responses at the metal model material points. The background representing the metal-property envelope has been omitted for clarity.

**Table 4:** Comparison of the local metal model and global grid model at the local-model training points, interior evaluation points, and previously unevaluated aluminium and steel points.

| | **Data Point** | $E$ **(GPa)** | $\nu$ | **Local Model** $R^2$ **Accuracy Score** | **Global Grid Model** $R^2$ **Accuracy Score** |
|---|---|---|---|---|---|
| Local Model Training Points | 1 | 13 | 0.445 | 0.999 | 0.995 |
| | 2 | 370 | 0.280 | 0.998 | 0.992 |
| | 3 | 100 | 0.245 | 0.999 | 0.974 |
| | 4 | 78 | 0.323 | 0.999 | 0.976 |
| | 5 | 36 | 0.303 | 0.999 | 0.995 |
| | 6 | 69 | 0.430 | 0.998 | 0.995 |
| | 7 | 192 | 0.252 | 0.998 | 0.979 |
| Local Model Interpolation Points | 1 | 47 | 0.338 | 0.998 | 0.993 |
| | 2 | 72 | 0.349 | 0.999 | 0.984 |
| | 3 | 142 | 0.283 | 0.998 | 0.975 |
| Unseen Material Points | Aluminium | 72 | 0.33 | 0.999 | 0.976 |
| | Steel | 212 | 0.29 | 0.997 | 0.983 |
| | | | **Average:** | 0.998 | 0.985 |

## 5.2 Comparing Global Grid and Accelerated Generalised Models

Although the models are different by design, their comparison remains useful to highlight the distinct advantages of the accelerated model over the global grid model. The accelerated model uses less data and is therefore computationally more efficient. To compare the accuracy and efficiency, the statistics of the two models are compared in Table 5. Despite using 43% less training time and 72% less training data, the accelerated model performs as well as the global grid model and outperforms it particularly in the minimum accuracy.

**Table 5:** Distribution of the $R^2$ evaluation values across the complete dataset and computational requirements for the global grid and accelerated models.

| **Metric** | | **Global Grid Model** | **Accelerated Model** |
| --- | --- | --- | --- |
| Number of iterations | | N/A | 24 |
| Average $R^2$ | | 0.987 | 0.988 |
| Minimum $R^2$ | | 0.921 | 0.940 |
| $R^2$ Quartiles | 25% | 0.983 | 0.986 |
| | 50% | 0.991 | 0.991 |
| | 75% | 0.996 | 0.993 |
| Maximum $R^2$ | | 0.999 | 0.996 |
| Amount of training data | | 53 GB | 15 GB |
| Training hours | | 95 | 54 |

## 5.3 Comparing Generalisation Across Unseen Topologies

The preceding discussions assess prediction at material points excluded from training but use topologies that may have been encountered elsewhere in the dataset. By contrast, the withheld topology experiments globally exclude selected topologies and therefore provide a direct assessment of generalisation to previously unseen topologies.

Table 6 compares the accuracy and computational requirements of the accelerated model with those of the models trained after withholding 10% and 30% of the topologies. When 10% are withheld, the model returns the same average accuracy with only a slight drop in minimum $R^2$. The data suggests that the model can generalise well to unseen topologies both with 10% and with 30% of data removed. However, when 30% of the data is withheld the accuracy of the model drops i.e. a very minor drop is observed in average accuracy but a large drop in minimum accuracy. These results demonstrate that the CNN can generalise to previously unseen topologies. Withholding 10% of the topologies produced only a minor reduction in accuracy whilst withholding 30% introduced a clear loss of minimum accuracy and greater variability between iterations.

**Table 6:** Distribution of $R^2$ evaluation values and computational requirements for the accelerated model and the topology-withheld models.

| **Metric** | | **Accelerated Model** | **70:20:10 Split Model** | | **56:14:30 Split Model** | |
|---|---|---|---|---|---|---|
| | | | **Seen Topologies** | **Unseen Topologies** | **Seen Topologies** | **Unseen Topologies** |
| Number of iterations | | 24 | 24 | N/A | 24 | N/A |
| Average $R^2$ | | 0.988 | 0.988 | 0.988 | 0.987 | 0.986 |
| Minimum $R^2$ | | 0.940 | 0.935 | 0.932 | 0.880 | 0.881 |
| $R^2$ Quartiles | 25% | 0.986 | 0.987 | 0.985 | 0.984 | 0.984 |
| | 50% | 0.991 | 0.991 | 0.991 | 0.990 | 0.990 |
| | 75% | 0.993 | 0.993 | 0.993 | 0.992 | 0.992 |
| Maximum $R^2$ | | 0.996 | 0.996 | 0.995 | 0.995 | 0.995 |
| Amount of training data | | 15 GB | 13 GB | N/A | 9 GB | N/A |
| Training Hours | | 54 | 50 | N/A | 40 | N/A |

## 5.4 Comparing to Computational Homogenisation

Computational homogenisation is the standard technique used to compare accuracy and prediction speed for the models. To calculate the properties of a single topology at one base material point takes the homogenisation process 0.13 seconds. Running both computational homogenisation and the accelerated model on the same computational setup, the accelerated model took 0.000707 seconds to predict the $C$ values for a single topology. This represents a 99.5% reduction in the inference time of the trained model relative to that of the computational homogenisation. It is the case that evaluating this entire database for a single $\nu$ value through computational homogenisation would cost approximately 3 hours, and significantly more time (54 hours) has been dedicated to training this model. However, it is evident that for future uses, particular when used over multiple iterations of topology optimisation, the accelerated model represents a significant computational resource saving. The accelerated model, when compared to homogenisation, has an average accuracy of 0.988. This means that for the vast majority of cases, the accelerated CNN model can produce a relatively accurate prediction for significantly less computational time.

# 6 Conclusion

This work introduces the first-of-its-kind generalised modelling framework spanning eight major engineering material classes. It comprises a CNN-based machine learning framework capable of mapping micro-architectural topologies to their elastic properties across these eight material classes. By systematically exploring three complementary material generalisation strategies and conducting a topology generalisation evaluation, we demonstrate how to move beyond bespoke, single-class surrogate models towards a unified, data-driven approach capable of predicting across both constituent material and topology spaces. The proposed framework shows that CNNs can robustly capture the structure–property relationships over a broad materials design space, while retaining the flexibility to specialise when local accuracy is critical.

For the first strategy, eight models were trained to cover areas of the design space pertinent to eight common engineering materials classes. For certain classes the localised models produced the highest accuracy score seen in this work. However, to create a suitable localised model it must cover a small enough subset of the materials design space. The second strategy used a grid sampling method to train a single global CNN model capable of handling all material classes. Although the accuracy of this model was high, it required a large amount of data for training. To overcome this computational burden, the third strategy (accelerated model) utilised several refinements incorporated to the training framework. These were i) adaptive sampling, ii) early stopping and iii) progressive learning. Computational efficiencies are achieved in both the training and property evaluation. The results demonstrated that the proposed framework can deliver high accuracies efficiently when compared to computational homogenisation. It can produce a prediction in 99.5% less time than homogenisation with an average accuracy of 0.988.

The accelerated model was also assessed for unseen topologies (i.e. those completely excluded from model development). When 10% of the topologies were withheld, the unseen subset achieved an average $R^2$ closely matching the corresponding seen topology results. Withholding 30% also produced close matching accuracies between seen and unseen topologies, although the minimum accuracy decreased as the available amount of training data was reduced. The similarity between the seen and unseen score distributions indicates that the model can generalise to previously unseen topology instances, while the reduction in worst-case performance highlights the importance of retaining sufficient topology diversity during training.

This research has established a framework that can efficiently train a CNN model to rapidly predict the elastic properties of 2D micro-architectures across a wide range of material classes including topology instances excluded from model development. Future work could see the current framework expanded to include 3D micro-architectures for the same material classes. The reduced amount of data required for an accelerated model will be especially important when more data intensive 3D topologies are considered. Overall, this research provides a rapid and accurate property evaluation tool, which could be integrated with multiscale modelling, topology optimisation, and other advanced materials design methodologies.

# 7 Acknowledgements

The authors gratefully acknowledge the funding support of Autodesk Ltd and UKRI/EPSRC under grant number EP/V520111/1.

# 8 Computational Resources

All computations in this research were performed on a workstation with an AMD Ryzen Threadripper PRO 5975WX CPU (32 cores, 3.6 GHz), 128 GB RAM, and an NVIDIA RTX A6000 GPU with 48 GB VRAM.

# 9 Supplementary Material

Additional information mentioned in the text is available in the accompanying supplementary material, which is appended.

# Supplementary Material for: A Unified Multi-Material Structure-to-Property Framework: An Adaptive and Transferable Machine Learning Approach

James Bowbrick Smith[1], Mark J. Whiting[1], Tanmoy Chatterjee[1], Kosala Bandara[2], Martin Weismann[3], Hamid Attar[3], Andy Harris[2], and Iman Mohagheghian[1,*]

[1]University of Surrey, Guildford, Surrey, GU2 7XH, UK
[2]Autodesk Ltd, 6 Agar Street, London WC2R 0QE, UK
[3]Autodesk GmbH, Balanstrasse 71a, 81541 Munich, Germany
[*]Corresponding author

## S1 Computational Homogenisation For this Database

Elastic properties of micro-architectures are commonly represented by a stiffness matrix ($\mathbf{C}$) or compliance matrix ($\mathbf{S}$). These are constitutive matrices describing the relation between stress and strain. A compliance matrix is the inverse of a stiffness matrix. The $\mathbf{C}$ matrix is the elastic property matrix of interest. When $\mathbf{C}$ is calculated using homogenisation, it is often referred to as $\boldsymbol{C^H}$, the homogenised constitutive matrix. This matrix is used in homogenisation methods to describe the effective material behaviour of a heterogeneous material (e.g., composites or porous media). It provides an equivalent stiffness or compliance matrix that captures the average response of a micro-architecture with multiple phases.

The derivation of $\boldsymbol{C^H}$ is explained here following Andreassen and Andreasen (2014). The macroscopic elasticity tensor $\boldsymbol{{E^H}_{ijkl}}$ of a periodic composite material can be linked to the macroscopic stress ($\sigma_{\mathbf{ij}}$) due to imposed macroscopic strain ($\varepsilon_{\mathbf{kl}}$) according to Equation S1.

$$\sigma_{ij} = \mathbf{E}^{H}_{ijkl} \varepsilon_{kl} \tag{S1}$$

Using the theory of homogenisation $\boldsymbol{{E^H}_{ijkl}}$ can be computed as

$$\mathbf{E}^{H}_{ijkl} = \frac{1}{|V|} \int_V E_{pqrs} \left( \varepsilon^{0(ij)}_{pq} - \varepsilon^{(ij)}_{pq} \right) \left( \varepsilon^{0(kl)}_{rs} - \varepsilon^{(kl)}_{rs} \right) \, dV \tag{S2}$$

where $|V|$ is the volume of the micro-architecture, $E_{pqrs}$ is the locally varying stiffness tensor, $\varepsilon^{0(ij)}_{pq}$ are prescribed macroscopic strain fields, while the locally varying strain fields $\varepsilon^{(ij)}_{pq}$ are defined in Equation S3.

$$\varepsilon^{(ij)}_{pq} = \varepsilon_{pq}\left( \chi^{ij} \right) = \frac{1}{2} \left( \chi^{ij}_{pq} + \chi^{ij}_{qp} \right) \tag{S3}$$

$\chi^{ij}$ is the locally varying displacement which is a subset of the macroscopic displacement $\chi^{kl}$. These macroscopic displacement fields are found by solving the elasticity equations in Equation S4 with a prescribed macroscopic strain. $v$ is a virtual displacement field.

$$\int_V E_{ijpq} \varepsilon_{ij}(v) \varepsilon_{pq}\left( \chi^{kl} \right) \, dV = \int_V E_{ijpq} \varepsilon_{ij}(v) \varepsilon^{0(kl)}_{pq} \, dV, \qquad \forall v \in V \tag{S4}$$

In summary a macroscopic strain is prescribed in Equation S1 ($\varepsilon_{\mathbf{kl}}$). These macroscopic strains produce macroscopic displacements fields ($\chi^{kl}$) that also apply locally ($\chi^{ij}$). Equation S4 is the solution to the elasticity equations which allows the calculations of $\chi^{kl}$ and therefore $\chi^{ij}$. These displacements can be used to calculate locally varying strain fields according to Equation S3. It is these locally varying strain fields (along with the macroscopic strain fields) that are used in Equation S2 to calculate the macroscopic elasticity tensor.

To achieve a practical solution, Equation S4 is discretised over several elements and solved using the finite element method. In this work, the discretisation scheme is 50×50 elements. The stiffness matrix ($\boldsymbol{K}$) (representing the left-hand side of Equation S4) becomes

$$\mathbf{K} = \sum_{e=1}^{N} \int_{V_e} \mathbf{B}_e^T \mathbf{C}_e \mathbf{B}_e \, dV_e \tag{S5}$$

where $\boldsymbol{B}_e$ is the element strain–displacement matrix, $V_e$ is the volume of element $e$, and $\boldsymbol{C}_e$ is the constitutive matrix for the element. When discretised, the right-hand side of Equation S4 represents the loads $\mathbf{f^i}$ which correspond to macroscopic strain**.**

$$\mathbf{f}^i = \sum_{e} \int_{V_e} \mathbf{B}_e^T \mathbf{C}_e \varepsilon^i \, dV_e \tag{S6}$$

This is dependent on $\varepsilon^i$ being the imposed volumetric strains. Three independent strains must be chosen (six for 3D). For simplicity, the unit strains in the coordinate directions are often chosen. This work chooses them for simplicity as well. The discretised displacements $\chi^{\mathbf{i}}$ are then calculated using the finite element method once $\boldsymbol{K}$ and $\mathbf{f^i}$ have been computed.

$$\mathbf{f}^i = \mathbf{K}\chi^i \tag{S7}$$

Finally, the entries in $\boldsymbol{C^H}$ can then be assembled as follows. Here $\chi_e^0$ contains the displacements from the three locally applied unit strains in Equation S8. $\chi_e$ contains the displacements resulting from globally applying the same unit strains.

$$C_{ij}^H = \frac{1}{|V|} \sum_{e=1}^{N} \int_V \left( \chi_e^{0(i)} - \chi_e^{(i)} \right)^T \mathbf{k}_e \left( \chi_e^{0(j)} - \chi_e^{(j)} \right) \, dV_e \tag{S8}$$

Andreassen and Andreasen (2014) published a MATLAB code that performs the calculations required to compute Equation S8. In this code the unit cell can take the shape of a square, rectangle, or parallelogram, and both materials are user defined. The user defines the material for pixel 0 and pixel 1 through a choice of $E$ and $\nu$.

For this work the square unit cell option was chosen. The code accepts a solid phase and a void phase by setting material one as the base material and material two to be incredibly soft (relative to material one). This ensures the numerical calculations remain valid which would not be the case if $E$ was set to zero for one of the phases. It also retains the possibility of later studying two material phase micro-architectures.

A further advantage of using two-phase symmetrical micro-architectures with one void phase is that the elastic properties of interest scale with the $E$ of the base material. This can be seen in Figure S1. For a fixed $\nu$, $C_{11}$, $C_{12}$, and $C_{33}$ will be relative to the value of $E$. From this, it is possible to create a database containing all 87,473 topologies from the original dataset for a range of $\nu$, at a value of $E$ set to 1 GPa. All other properties can be found by multiplying the relevant entry in the database by the value of $E$ that corresponds to the relevant base material. This can rapidly accelerate the data generation required to cover the entire materials design space.

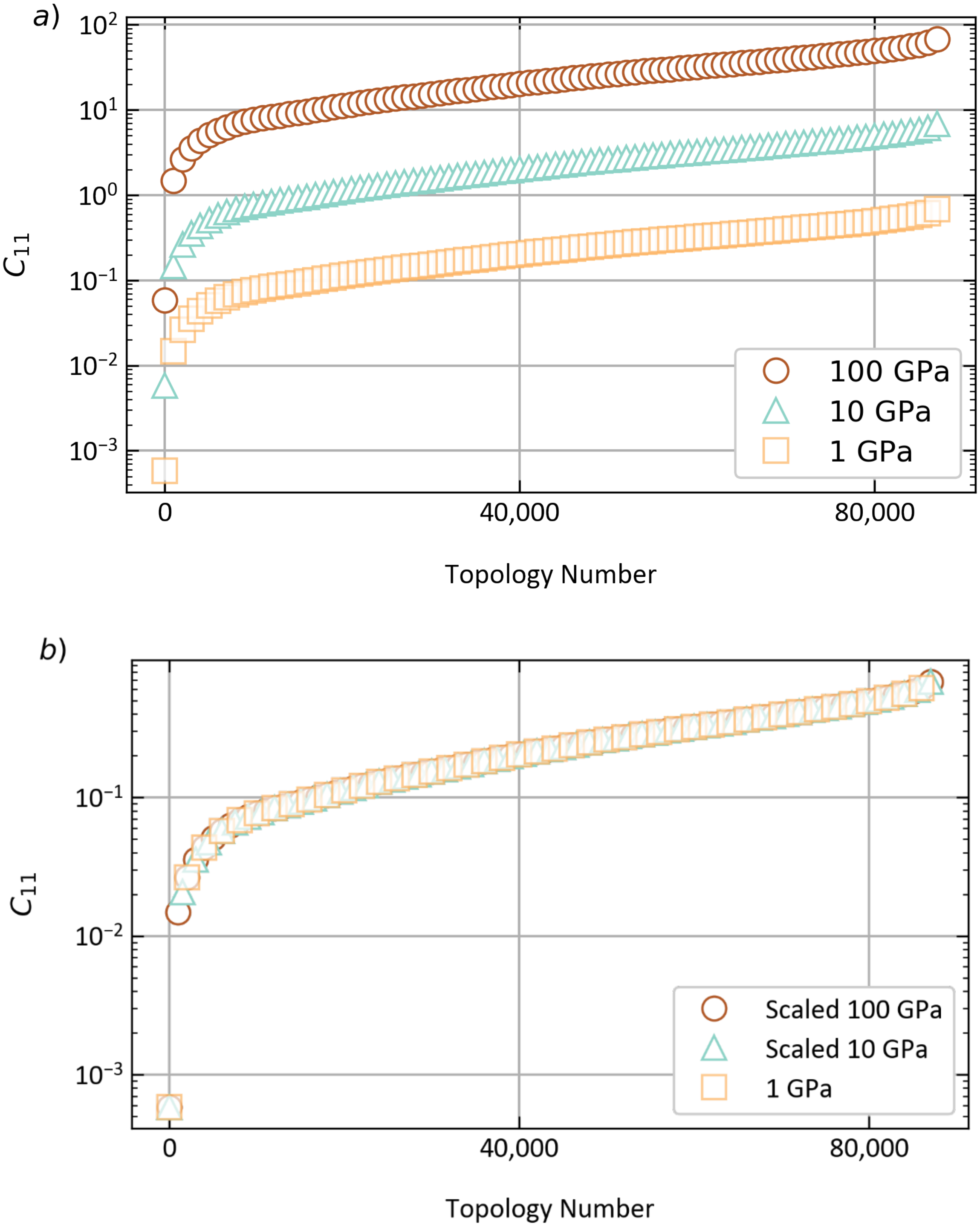

**Figure S1:** a) A chart showing how the $C_{11}$ data scales linearly with base material. The same applies to the $C_{12}$ and $C_{33}$ data. Here the data has been downsampled by 1/1000th to make it more readable. b) A chart showing how the data collapses onto a single plot when they are scaled to 1 GPa. Here the down sampling has been varied to show the three individual trends.

## S2 Further Details of the Topology Database

The unit cells in the database are represented as two-phase topologies defined on a $50 \times 50$ binary grid. To concentrate this study on the development of the CNN model and to facilitate the application of data scaling techniques during dataset generation, the topologies were intentionally kept simple. One phase of the unit cell is set to void, corresponding to the absence of material, and the other is a solid phase, which may be assigned to any isotropic elastic material. The mechanical behaviour of the solid phase is fully characterised by two parameters: Young's modulus ($E$) and Poisson's ratio ($\nu$). Moreover, all topologies in the dataset exhibit double symmetry, which arises directly from their generation procedure described in the literature.

Figure S2 shows additively manufactured multi-material examples of topologies contained within the source database.

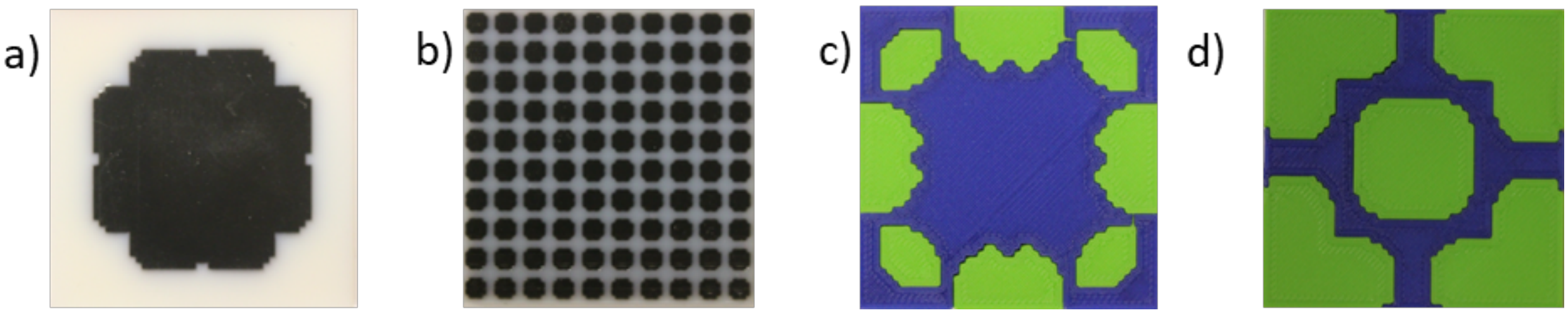

**Figure S2:** Additively manufactured examples of topologies taken from the topology database. a) A single unit cell made of multi-material phases. Black is soft rubber material whereas the white is a stiff polymer. b) A $10 \times 10$ tessellation of the unit cell from a). c) A diagonally dominant structure made of the same material but with different colours for the two phases. d) An axially dominant structure again with two colour coded phases.

Selecting all 0 value binary pixels as the solid phase (1 as void) results in fully connected microstructures. Setting all 1 value binary pixels as the solid phase (0 as void) results in disconnected microstructures. This is shown in Figure S3. The connectivity of the micro-architectures was verified using a Directed Rooted Acyclic Graph Algorithm for Block-Based Connected Components Labelling described by Bolelli et al. (2020). This algorithm is the default algorithm implemented when using the connectedComponents function in the OpenCV Python library.

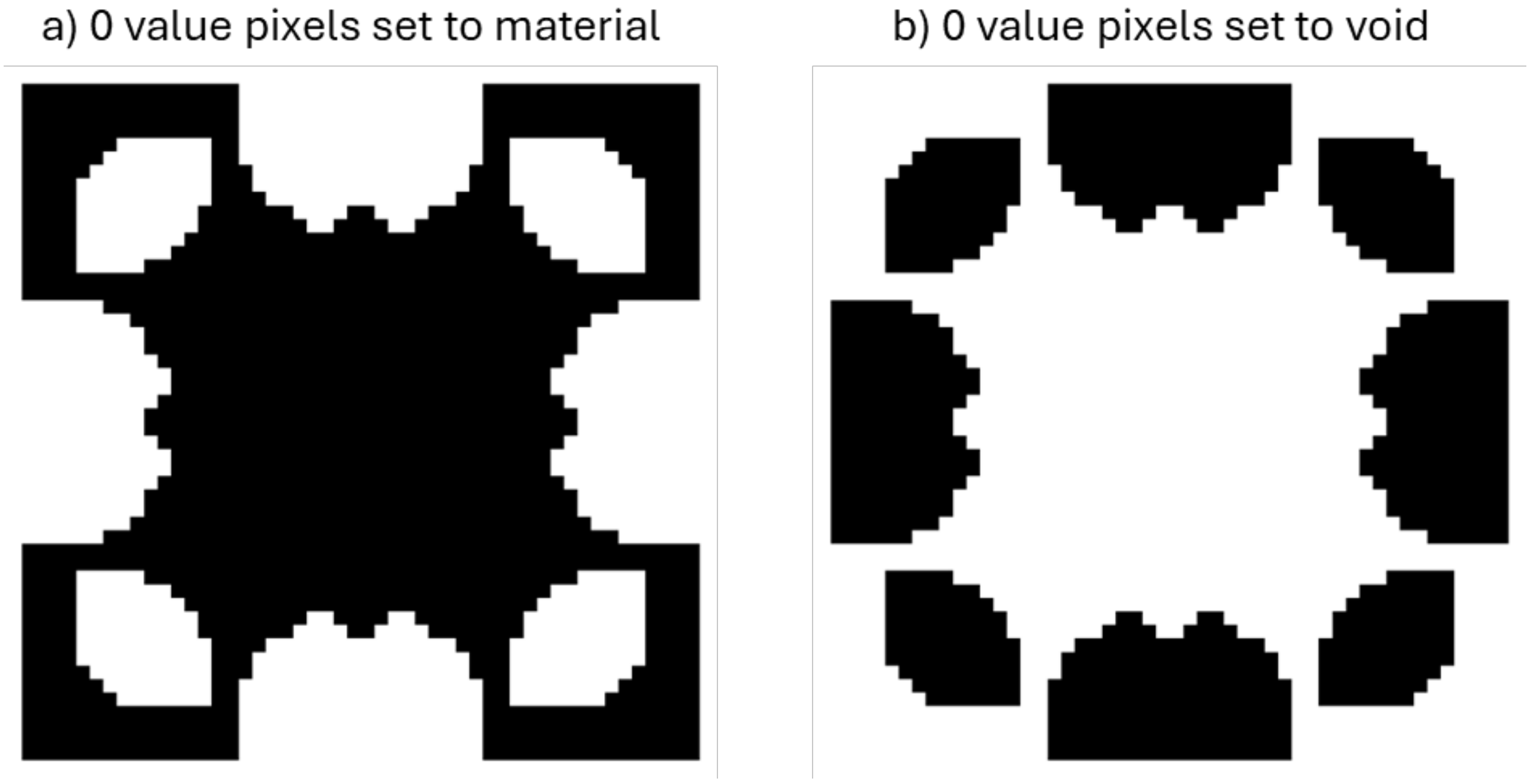

**Figure S3:** a) An example connected micro-architecture when all 0 value pixels are set as material phase. b) an example disconnected micro-architecture when all 0 value pixels are set as the void phase. The disconnected micro-architecture shows floating regions completely enclosed by voids which are not mechanically valid.

There needs to be consideration as to how best to represent a void material. Retaining the use of the 0 pixel for void makes logical sense. When using a process for generating mechanical data, the pixels must have a material linked to them. The material phases are represented by $E$. As an $E$ value of zero is impossible, a pixel value of 0 denoting a void is more logical. To ensure this logic is represented by the topology database, all the binary values were inverted from the original. Once inverted, 0 value binary pixels represents voids, and 1 value binary pixels represent the material phase ensuring that all micro-architectures retain their connectivity.

When evaluating elastic properties of single-phase micro-architectures, two factors are important: i) the density of a cell and ii) the base material it is made from. For this research density refers to the number of solid pixels as a percentage of total pixels in two dimensions. By looking at Figure S4, it can be seen that the topologies are not evenly spread across the density range. The amount of data with density below 10% is limited by connectivity (where there are too few solid pixels to ensure connectivity), and data with density above 70% is limited by symmetry (where there are too few voids to ensure 4-fold symmetry). When the density of a micro-architecture goes above 80% there are comparatively few void elements. As such, these high-density micro-architectures can be considered very close, in terms of elastic properties, to the monolithic solid (100% dense) and are not included in the dataset.

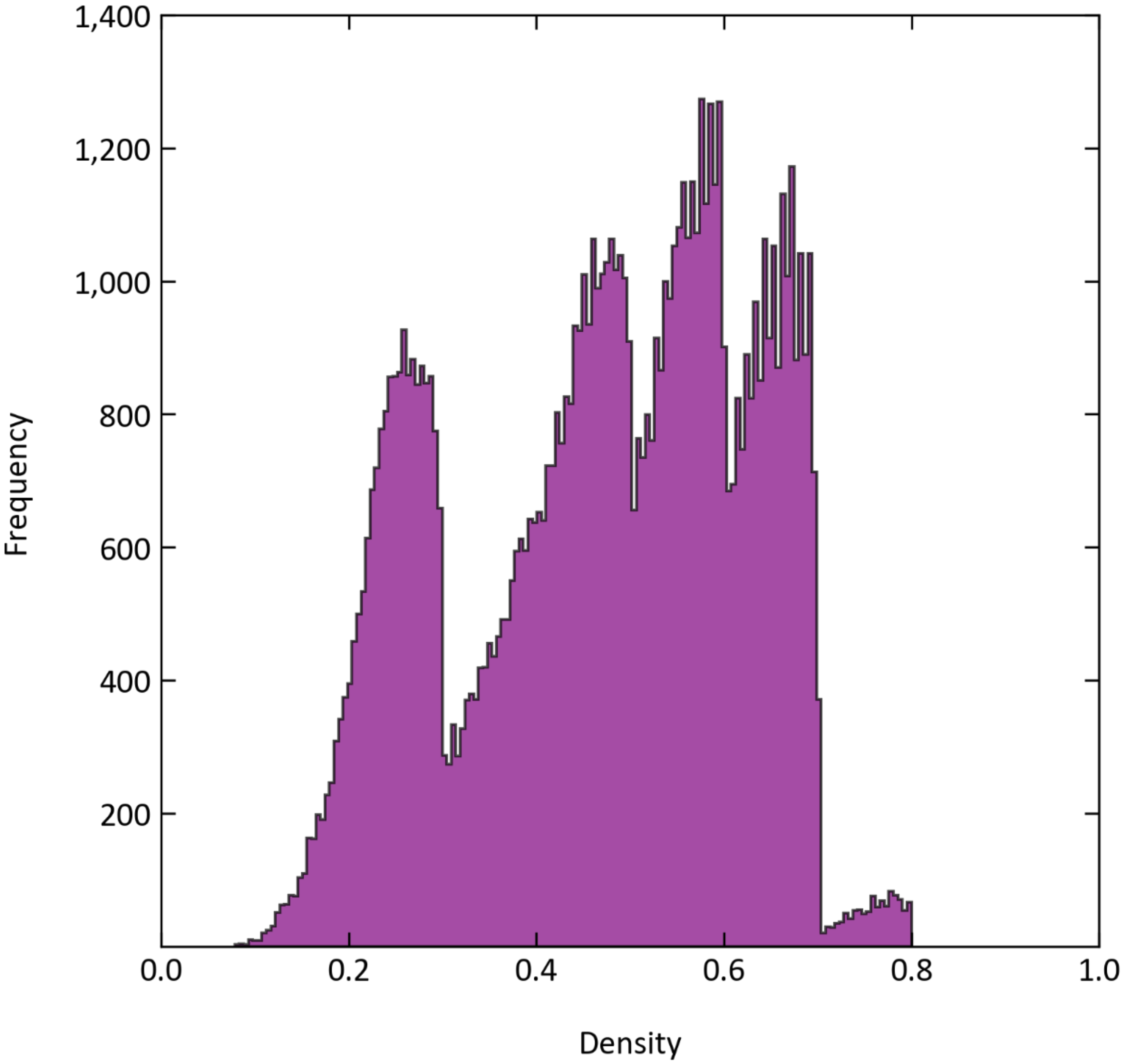

**Figure S4:** A histogram of the density of the micro-architecture dataset.

Whilst the dataset contains micro-architecture topologies with a range of densities, one of those topologies is fully solid and therefore 100% dense. This topology represents the full isotropic material chosen from the Ashby chart, rather than a micro-architecture topology. In certain circumstances, this is useful as a reference point in the dataset. However, as no other densities lie between 80% and 100%, and the fully filled topology is included only as a reference, the fully filled topology is excluded from this analysis. As a result, 87,473 topologies are taken forward for calculation.

## S3 Further Analysis of Generated Datasets

It was shown earlier that there were significantly less topologies (i.e. the model inputs) in the higher density region of the dataset. It is therefore useful to compare the $C$ values (i.e. the output of a model) to relative topology density. Figure S5 shows the relationship between the values for a single material. As the trend clearly shows, the higher densities relate to larger $C$ values, particularly for $C_{11}$. This presents an issue where there could be limited data for the upper range of the model outputs.

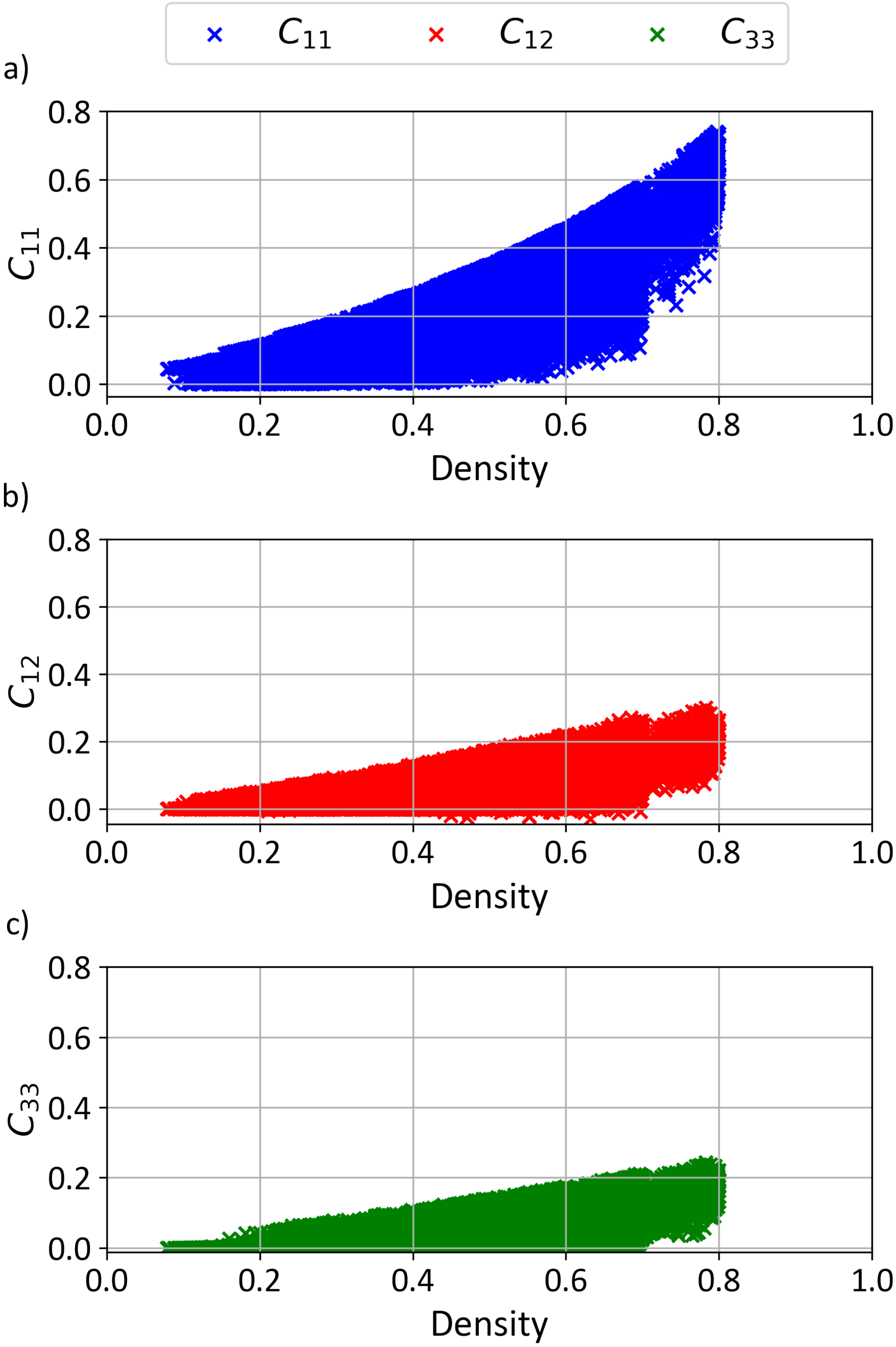

**Figure S5:** A plot showing how the three $C$ values compare to topology density. a) to c) shows $C_{11}$, $C_{12}$ and $C_{33}$ respectively. An $E$ value of 1 GPa and a $\nu$ value of 0.29 are used as the base material.

## S4 Further Details on Data Conditioning

The aim of this research is to accurately map the pictorial image of 2D micro-architectures to the corresponding values in their stiffness matrices. A Convolutional Neural Network (CNN) is used because it is designed to assess image-based data with specialities in learning low dimensionality outputs from high dimensionality inputs. Two things will need to be considered i) the CNN will have to use the same image (of a 2D micro-architecture) but for different materials and ii) the materials chosen will have a large range of values spanning multiple orders of magnitude.

## S4.1 Including Material Data Along Two Channels

Asymptotic Homogenisation (AH) requires both topology and materials data as an input to calculate elastic properties. As the machine learning model aims to be replicating the same process, it should also accept the same inputs. The topology consists of binary $50 \times 50$ pixel grids. The materials data is supplied using Young's modulus ($E$) and Poisson's ratio ($\nu$).

An example of the $E$ overlaid data conditioning is shown in Figure S6. The CNN is now being asked to distinguish between $E_0$ and $E_1$ rather than 0 and 1. The topology can be interpreted by the CNN at the same time as the material property.

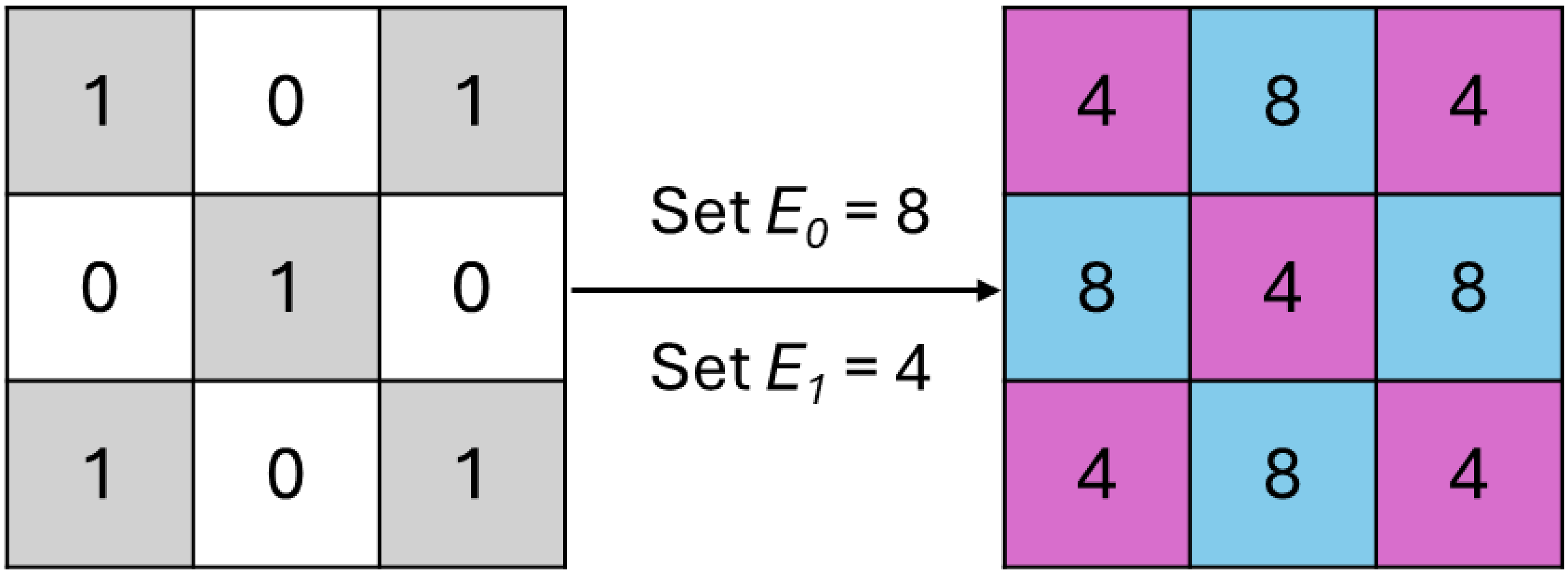

**Figure S6:** An example of overlaying a single material property onto the binary image of the micro-architecture.

In this research, two material properties need to be included ($E$, $\nu$). Whilst it is hard to overlay two material properties into one pixel, it is possible to create images with multiple channels. This is how RGB colour images are created; one image channel is used for each red, blue and green pixel intensity. For this research the binary image is duplicated into a second channel before any materials data is added. Two identical images now exist. As previously described, the $E$ values are overlaid onto the first channel. Additionally, $\nu_0$ and $\nu_1$ are overlaid onto the second channel. These two channels are then combined into a $50 \times 50 \times 2$ channel image. This 2-channel image forms the input to the CNN. This process is shown in Figure S7 using a simplified $3 \times 3$ example topology.

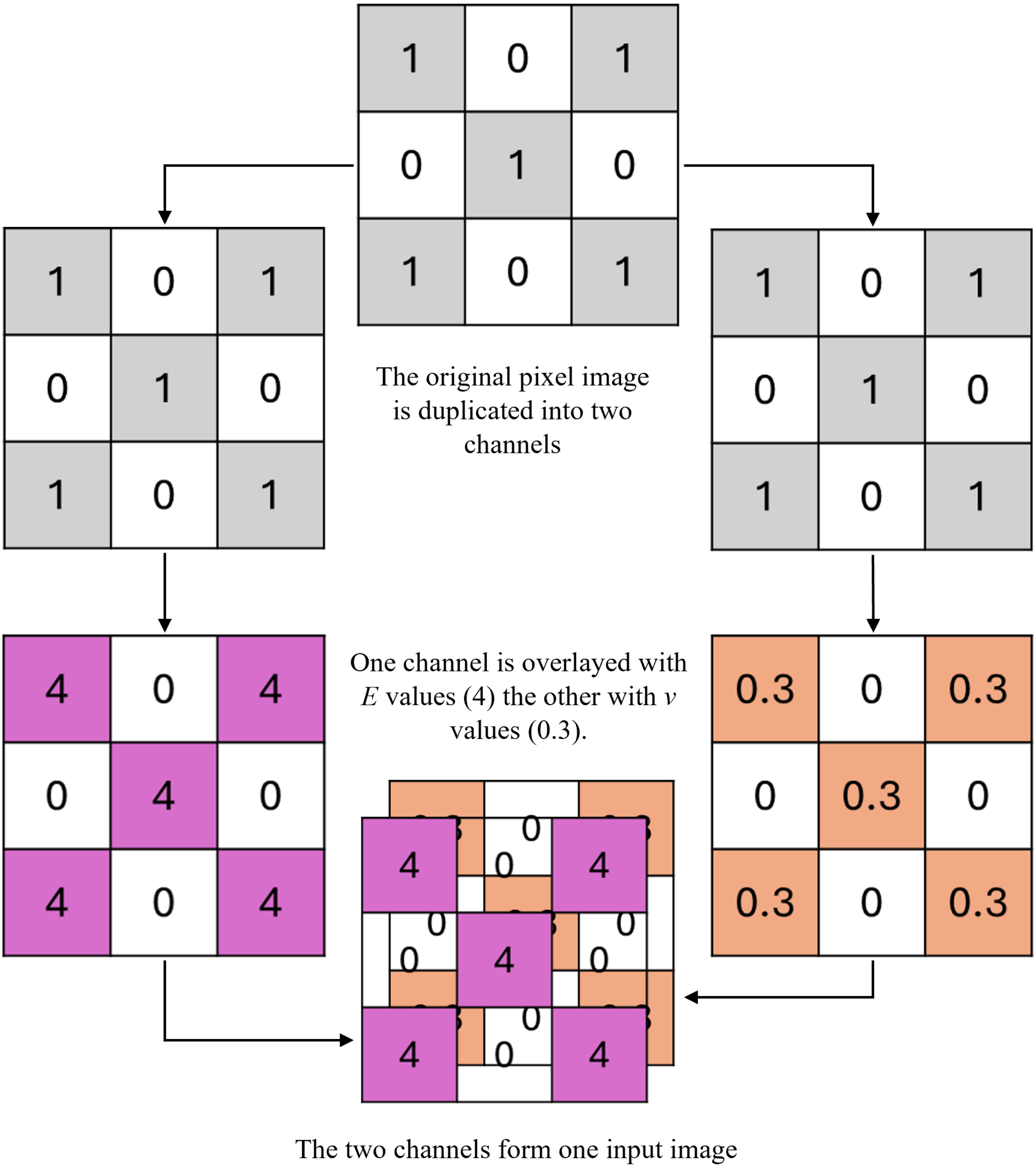

**Figure S7:** The process of duplicating a second binary image, applying $E$ and $\nu$ material data to the two images and combining to form one 2-channel CNN input image.

## S4.2 Logarithmic Scaling of Inputs and Outputs

Two key observations can be inferred from the Ashby chart of the materials design space: i) the Poisson's ratio values are linear and condensed and ii) the $E$ axis is logarithmic and expansive. The difference in the range of properties can potentially impose a challenge. To reduce the range of $E$ its input values are logarithmically scaled. It should be noted, however, that when plotting log base 10 in the range of $10^{-4}$ to $10^3$ the function can return 0. As it was mentioned earlier, it is beneficial to reserve the value of 0 for void. Applying a linear shift of +4 can solve this issue. This is shown in Figure S8.

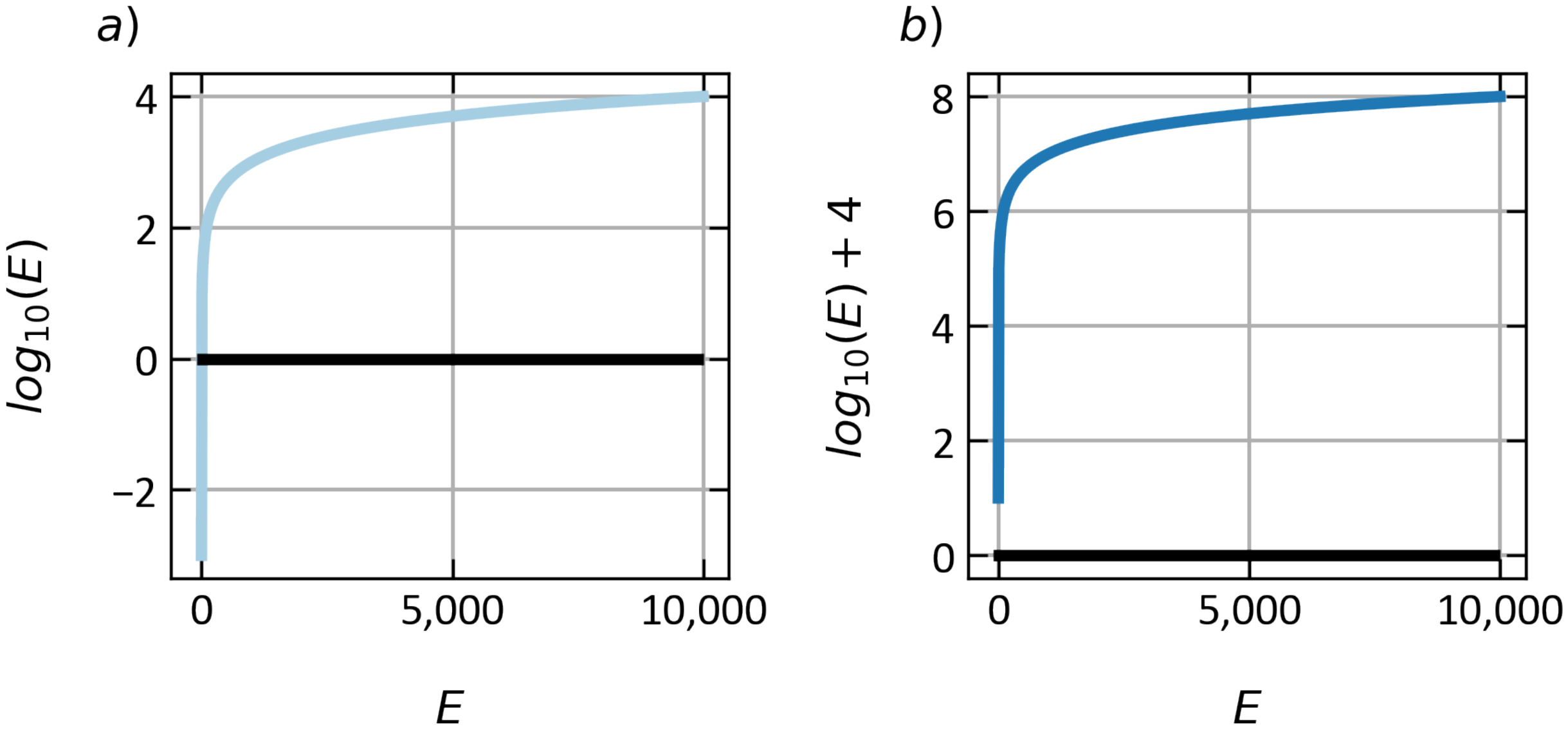

**Figure S8:** Plots of two functions a) log10($E$) and b) log10($E$)+4

## S5 CNN Architecture Details

Further details regarding the CNN used are presented here in Table S1.

**Table S1:** A table detailing each of the 13 layers of the CNN used in this research.

| Layer Name | Details |
| --- | --- |
| Input | Inputs pixellated images of size 2×50×50. These are batched before passing through the CNN. |
| Convolution | Performs convolution operations to extract features from the image. The kernel size is 5×5, the stride is 1 and the padding is 2. It also applies the ReLU (Rectified Linear Unit) activation function. Outputs data with size 128×50×50. |
| Max Pooling | Performs a maximum pooling operation to reduce the dimensionality of the data. It does this by selecting the maximum value from a fixed sized window. The window size is 2×2 and the stride is 2. This helps to down sample the data and retain the most important features. Outputs data with size 128×25×25. |
| Convolution | As before. Now with kernel size 3×3, stride 1 and padding 1. Outputs data with size 512×25×25. |
| Max Pooling | As before, with the same window size and stride. Outputs data with size 512×12×12. |
| Convolution | As before. Now with kernel size 3×3, stride 1 and padding 1. Outputs data with size 512×12×12. Note the dimensions are deliberately not changed here. |
| Convolution | As before. Now with kernel size 3×3, stride 1 and padding 1. Outputs data with size 1024×12×12. |

**Table S1:** A table detailing each of the 13 layers of the CNN used in this research.

| Layer Name | Details |
| --- | --- |
| Max Pooling | As before, with the same window size and stride. Outputs data with size 1024×6×6. |
| Adaptive Average Pooling | This operates similarly to other pooling layers, but the average values of the fixed sized window are selected. For the known inputs and outputs to this layer the kernel size is 2×2 and the stride is 2. Outputs data with size 1024×3×3. |
| Flattening | This flattens the data into one dimension so it can be used in fully connected layers for mapping to the outputs. Outputs data with size 9216. |
| Multi-Layer Perceptron | A fully connected (dense) layer using the ReLU activation function. Outputs data with size 4096. |
| Multi-Layer Perceptron | As before. Outputs data with size 2048. |
| Linear Output | A fully connected linear layer with no activation function. Outputs data with size 3. This matches the three key values from the homogenised constitutive matrix. |

# S6 Example Simplified Problem for a Single Material

## S6.1 Reasons for Exploring a Simplified Problem

For the purposes of hyperparameter tuning, and to give a simple demonstration, the network was trained on a single material. The chosen material has an $E$ value of 1 GPa and a Poisson's ratio of 0.29. All 87,473 micro-architectures are included in the input dataset for this training. The dataset was split three ways. 70% was used for training, 20% for testing and 10% for validation.

## S6.2 Hyperparameter Tuning

Hyperparameter tuning was performed using trial and error across seven main hyperparameters. Additionally, because this model was adapted from Jiang et al. (2022), this gave a starting point to trial from. Table S2 summarises the final hyper parameters chosen.

**Table S2:** A summary of the final hyperparameters used in this CNN research.

| Hyperparameter | Value |
| --- | --- |
| Input Dimensions | 50 pixels × 50 pixels × 2 channels |
| Output Dimensions | 3 values |
| Number of convolutional layers | Four |
| Number of dense layers | Two |
| Activation Function | ReLU |
| Optimisation Algorithm | Stochastic Gradient Descent (SGD) |
| Learning Rate | Initially 0.01 with learning rate scheduling applied. |
| Batch Size | 128 |
| Dropout | Used on the first two dense layers. |

The input and output dimensions are fixed by the problem being solved. The number of layers was found through increasing and decreasing through a trial-and-error process. The ReLU activation function was tested against leaky ReLU, softmax, sigmoid and tanh, with ReLU performing the best. The SGD optimiser was compared to another common optimiser: ADAM (Adaptive Moment Estimation). Whilst the ADAM optimiser produced quicker convergence, it was less stable. The stability provided by SGD was favoured over the efficiency of ADAM for this research.

The batch size refers to the number of training samples processed before the model is updated via the loss function. The larger the batch size, the more stable the training is, but high-powered hardware is required. The hardware used in this research was suitable for selecting a large batch size. Dropout is a technique used on dense layers, where random neural connections are switched off during training. This helps the network learn about the general properties of the dataset without relying on a few select specific connections in the neural network. Dropout improves a model's ability to understand new unseen data. This is a key aspect of this research, so dropout is included in this model.

The key hyperparameter that was adjusted was the learning rate (LR). The learning rate controls how much the model is updated at each training step. A high learning rate allows the model to learn quickly but risks overshooting the optimal solution or causing instability. A low learning rate makes the training more stable and precise but may lead to very slow convergence or getting stuck in local minima. It is, therefore, important to get this balance right.

The initial learning rate was set at 0.01. This value was found using an applied version of a learning rate finder. The finder was first proposed by Smith (2017). A simplified explanation is given by Gugger (2018). The version applied in this research was adapted from a code written by fast.ai (2025). This technique exponentially increases the model learning rate whilst training it on several small batches of the dataset. Loss is then observed against learning rate. Loss is a measure of accuracy, with the lower the loss, the more accurate the model. Initially, the loss is high as the learning rate is too small, leading to slow convergence and low accuracy. As the learning rate reaches a more optimum range, the loss falls showing an optimum learning rate. Continuing to increase the learning rate pushes the model to become unstable and the loss rises rapidly, showing the inaccuracy of the model increasing.

The suggested learning rate is where the learning rate produces the most rapid decrease in loss immediately before the loss explodes to orders of magnitude greater than the lowest loss. This is approximately in the middle of the downward slope just before explosion. The lowest loss is usually associated with a learning rate that is close to explosion and is not advisable. Figure S9 shows the plot of the learning rate finder implemented on the simplified problem.

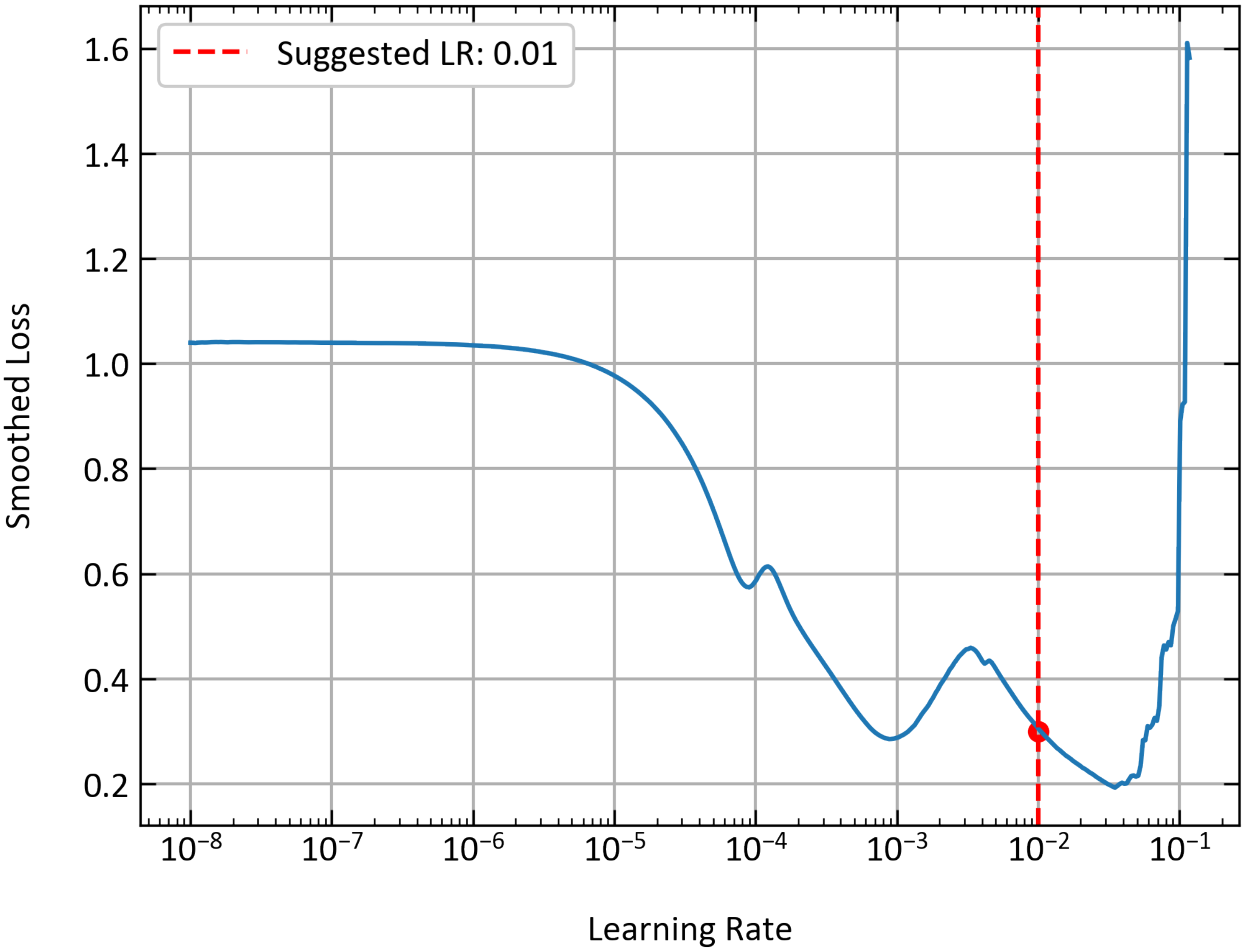

**Figure S9:** The plot from the implementation of the described learning rate finder.

Learning rate will be the key parameter to control as the problem develops. For this, the model includes a time-based learning rate adjuster. For every 100 epochs the learning rate lowers by a factor of 10. This helps ensure learning rate is higher at the start, where quicker learning is beneficial, but lowers during training to fine tune the model (Konar et al., 2020).

In this research, hyperparameter tuning was done using a trial-and-error process. Other versions of hyperparameter tuning that use optimisation are possible, therefore there may be further possible optimisations that this research has not explored. Within this research it was found that deviating from these hyperparameters gave marginal gains or losses. Therefore, in the remainder of this research these hyperparameters are used unless stated otherwise.

## S6.3 Results of the Example Simplified Problem

The loss history for the simple model training is plotted in Figure S10. Whilst the training was allowed to carry on for 230 epochs, the optimal model was found at 207 epochs. The regression results for the validation data at epoch 207 are shown in Figure S11. This $R^2$ regression score is a combined score including all three output components $C_{11}$, $C_{12}$ and $C_{33}$. The figure shows an overall regression score of 0.997. The weakest regression is at the top end of the data range. This is understandable as there is less training data available there. Despite this, there is a strong regression across the data range.

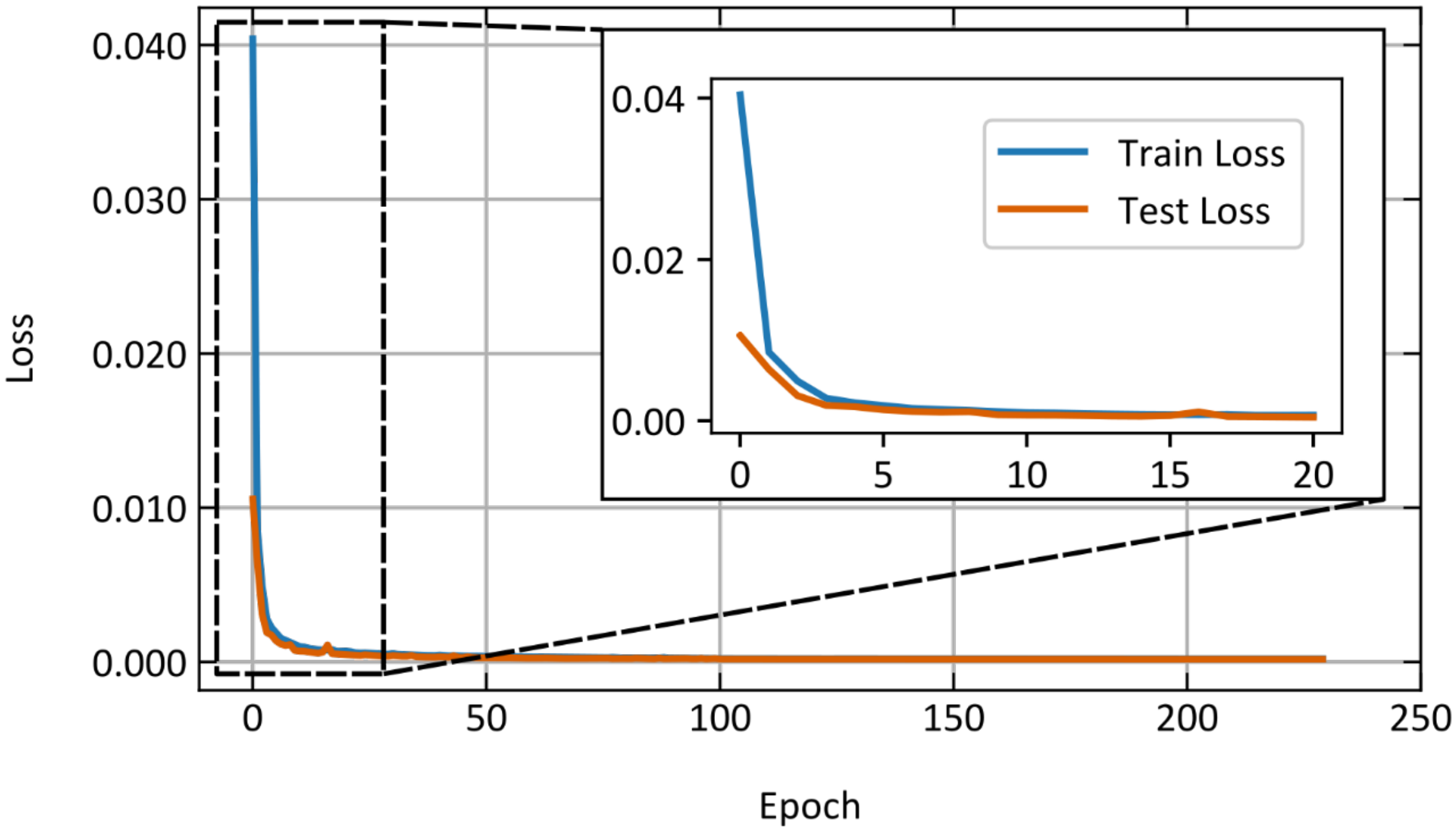

**Figure S10:** The testing and training loss history from the initial model with significant regions highlighted.

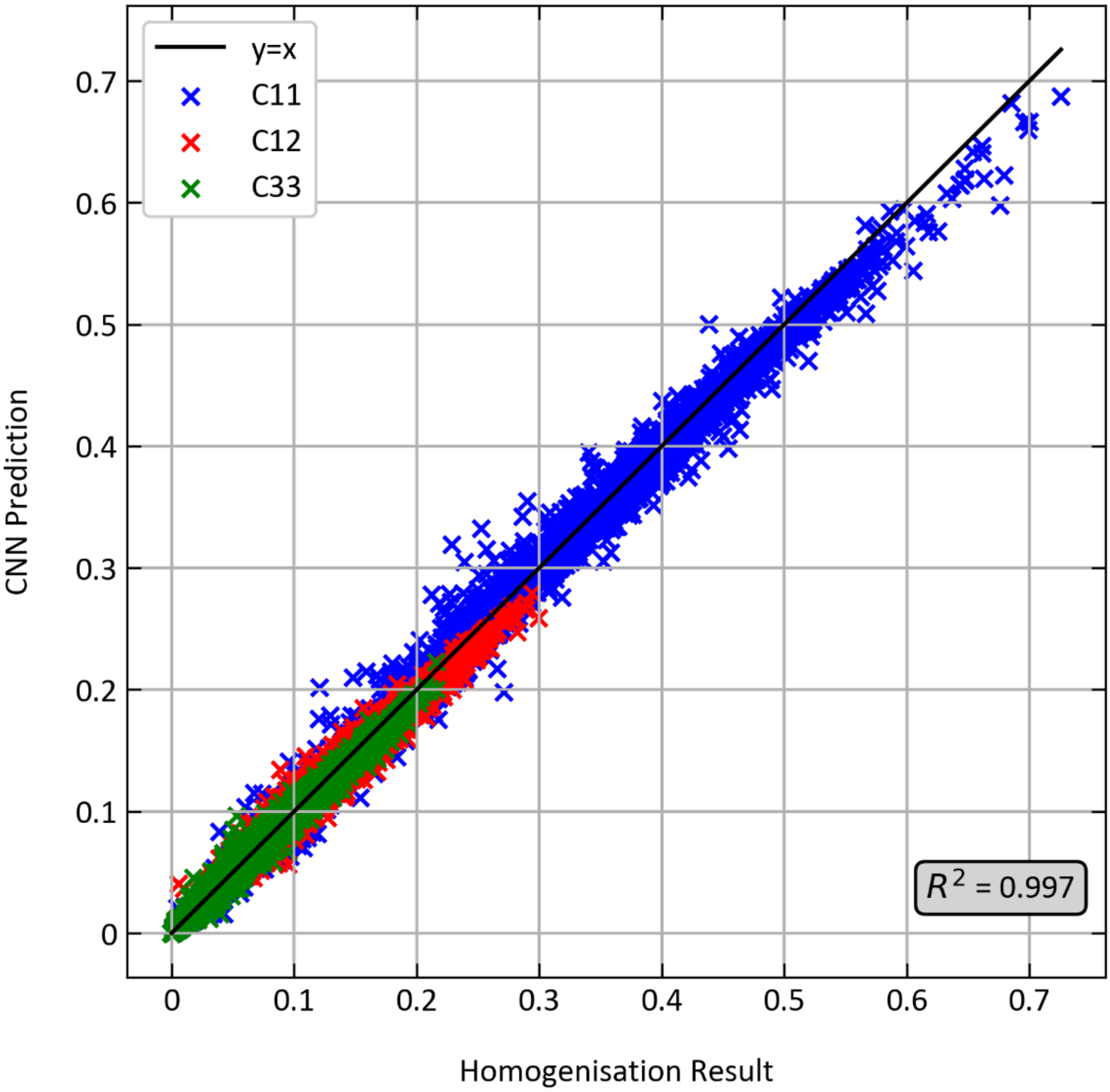

**Figure S11:** A plot of regression between the homogenisation values and the CNN values for the simplified model. The CNN values are found using the validation data set and the simplified model at epoch 207.

It is interesting to explore the worst performing areas of the dataset. This can be done by considering the worst performing outliers from Figure S11. The worst ten topologies from each of the output groups do not give any indication why these would perform badly. A visual inspection does not show any defining features. The ten worst topologies are shown in Figure S12.

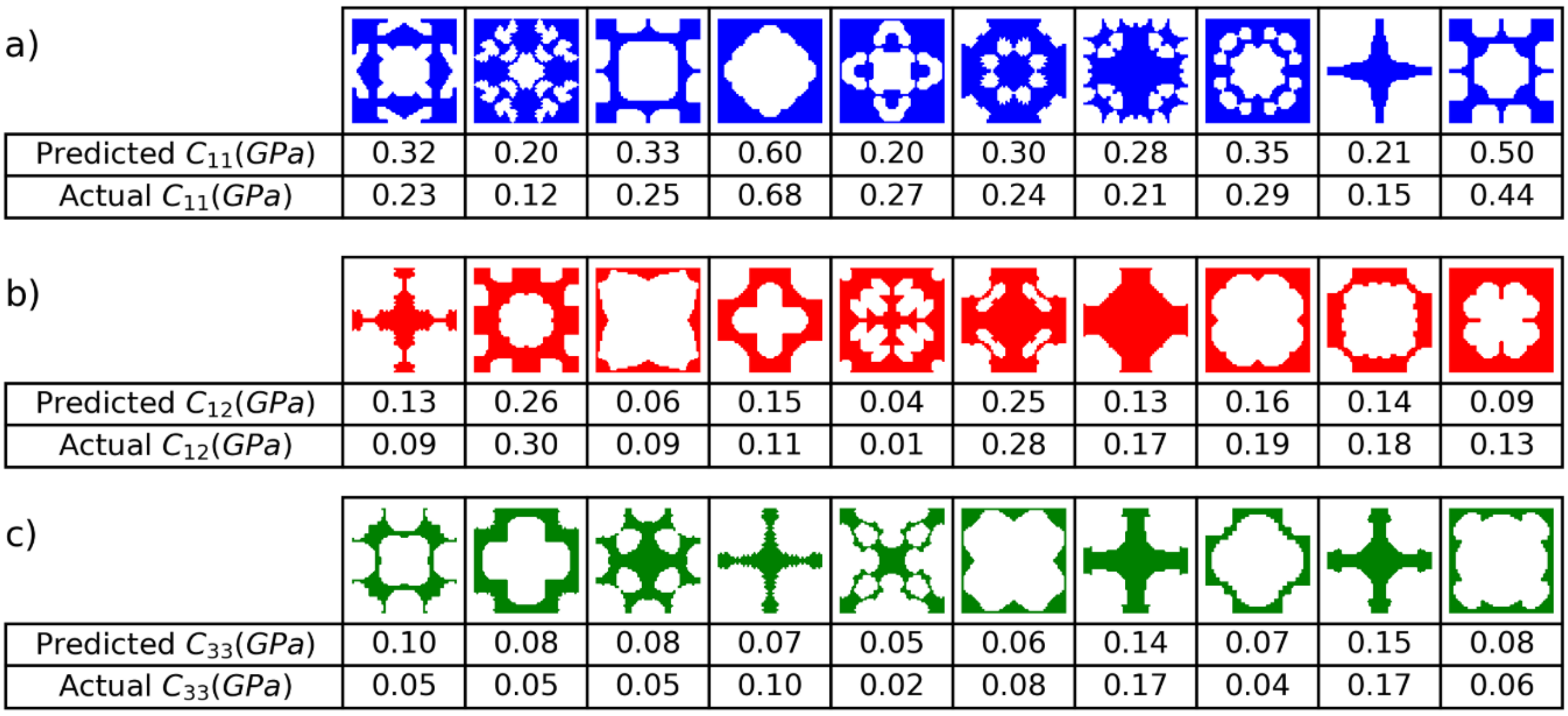

a)

| | | | | | | | | | | |
|---|---|---|---|---|---|---|---|---|---|---|
| Predicted $C_{11}(GPa)$ | 0.32 | 0.20 | 0.33 | 0.60 | 0.20 | 0.30 | 0.28 | 0.35 | 0.21 | 0.50 |
| Actual $C_{11}(GPa)$ | 0.23 | 0.12 | 0.25 | 0.68 | 0.27 | 0.24 | 0.21 | 0.29 | 0.15 | 0.44 |

b)

| | | | | | | | | | | |
|---|---|---|---|---|---|---|---|---|---|---|
| Predicted $C_{12}(GPa)$ | 0.13 | 0.26 | 0.06 | 0.15 | 0.04 | 0.25 | 0.13 | 0.16 | 0.14 | 0.09 |
| Actual $C_{12}(GPa)$ | 0.09 | 0.30 | 0.09 | 0.11 | 0.01 | 0.28 | 0.17 | 0.19 | 0.18 | 0.13 |

c)

| | | | | | | | | | | |
|---|---|---|---|---|---|---|---|---|---|---|
| Predicted $C_{33}(GPa)$ | 0.10 | 0.08 | 0.08 | 0.07 | 0.05 | 0.06 | 0.14 | 0.07 | 0.15 | 0.08 |
| Actual $C_{33}(GPa)$ | 0.05 | 0.05 | 0.05 | 0.10 | 0.02 | 0.08 | 0.17 | 0.04 | 0.17 | 0.06 |

**Figure S12:** The ten worst performing topologies from left to right. The numerical values of their predicted and actual values are shown for their respective $C$ values. a) $C_{11}$ b) $C_{12}$ c) $C_{33}$

It would be expected that the area with the least amount of input data would perform the worst, as there is less data to train with. This area is known to be the highest density micro-architectures. Figure S13(a) shows the 100 worst performing micro-architectures displayed in a density histogram. For $C_{11}$ this trend holds; Generally, the worst performing micro-architectures are from the higher end of the density range.

$C_{12}$ is the value most affected by the shift to remove auxetic values. As such, it might be expected that the lower range $C_{12}$ values are the least accurate as they are most shifted. Figure S13(b) shows the 100 worst performing micro-architectures displayed in a $C$ value histogram. This shows that in general, the lowest $C$ value topologies are the worst performing. This is possibly to be expected because the loss function is a summation of all three $C$ values.

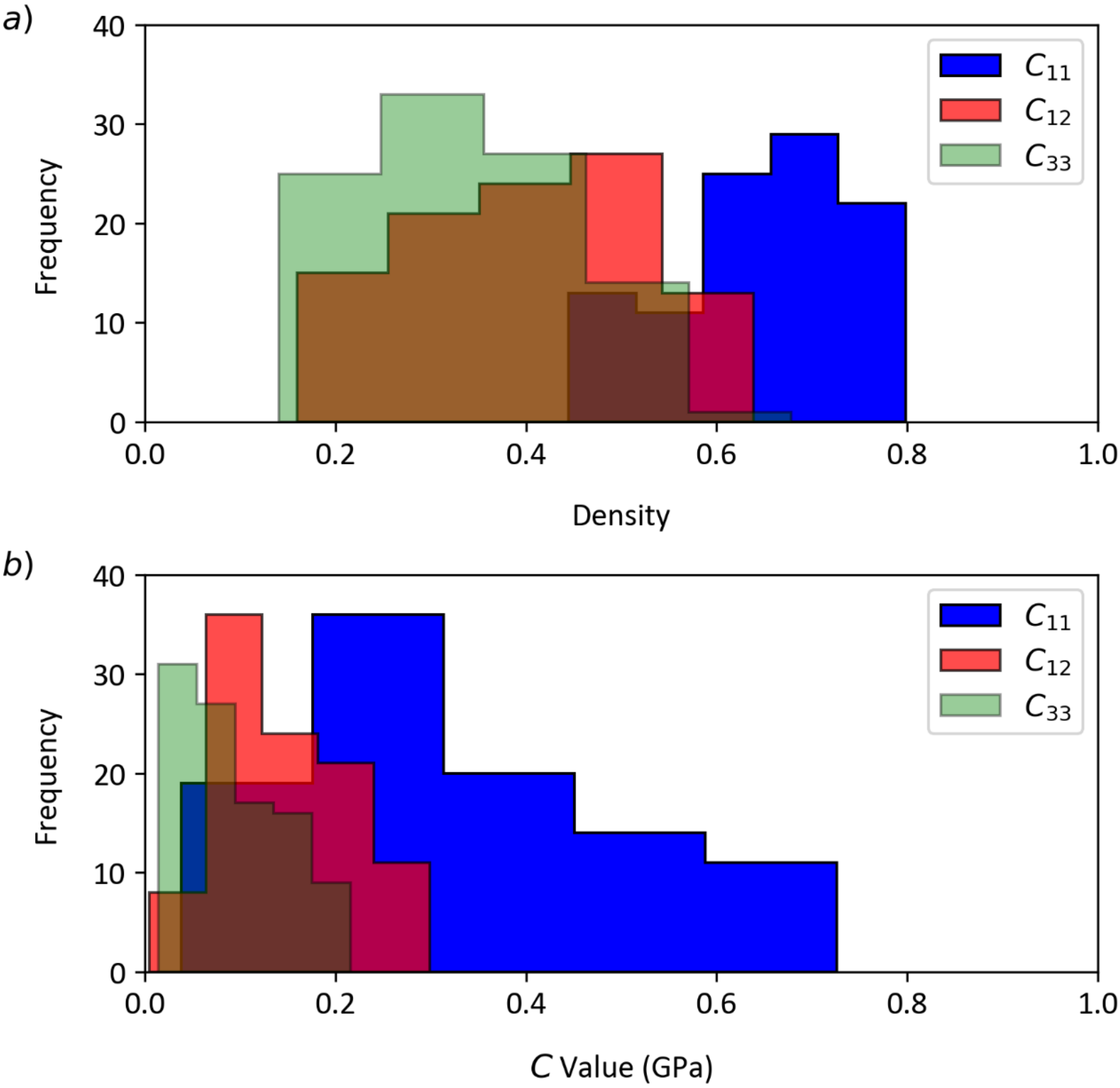

**Figure S13:** a) A histogram of the densities of the worst 100 performing topologies from each output property. b) A histogram of the $C$ values of the worst 100 performing topologies from each output property.

The aim of this research is to train a model to replicate the homogenisation process accurately and with faster computational times. To calculate the properties of a single topology at one base material takes the MATLAB homogenisation process 0.13 seconds. The current mapping can run a single topology in approximately 0.000005 seconds. This represents a 99.99% reduction in computation time with an accuracy of 0.997. It is evident that, when used over multiple iterations of topology optimisation, the CNN represents a significant computational resource saving. This simplified mapping is only valid for a single material, which limits its application.

## S7 Expanding the Simplified Problem to Other Material Classes

The simple use case proves that it is possible to map topologies and material to elastic properties for one preselected material. Consideration needs to be given as to how this can be applied to other materials. This was investigated with two materials that have very distinctive properties. The first was the polymer Vero White, used in PolyJet additive manufacturing. The second was aluminium. Vero White (which is a photo-curable acrylic-based resin) has an $E$ of 2.5 GPa and $\nu$ of 0.38 whereas aluminium has properties of 72 GPa and 0.33. Firstly, a model was trained solely on Vero White. This training is shown in Figure S14(a). The trained Vero White model at epoch 199 was used to predict the elastic properties of both Vero White and aluminium inputs. These results are shown in Figure S14(b) and Figure S14(c) respectively. It shows that the model underpredicts. This is expected as the properties of aluminium are higher than that of Vero White. Therefore, a model trained on a single material cannot be used on an alternative material without adjustment or further training.

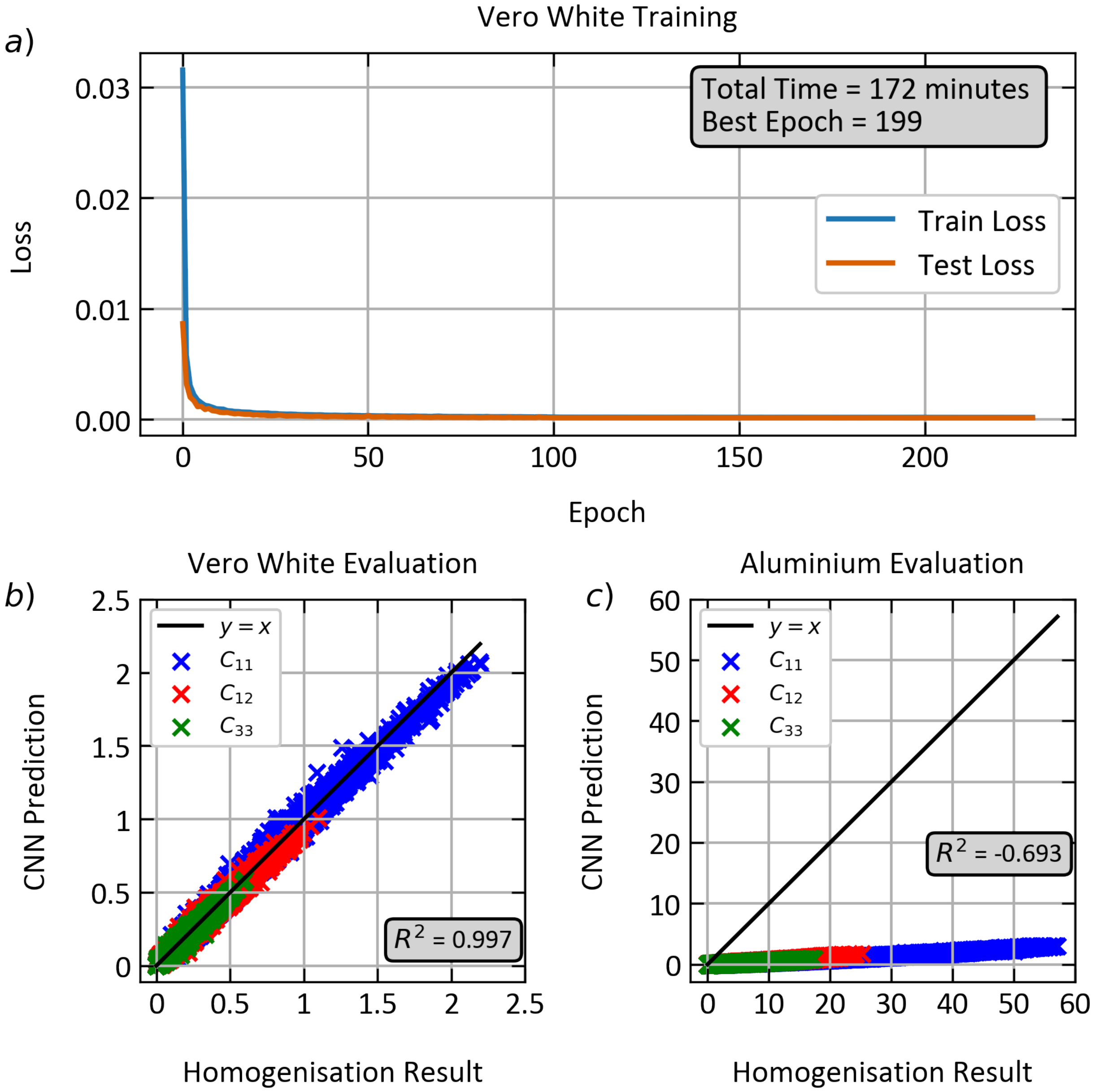

**Figure S14:** a) The testing and training loss history from training using Vero White material. b) A plot of regression between the homogenisation values and the CNN values for the Vero White dataset using the trained model. c) A plot of regression between the homogenisation values and the CNN values for the aluminium dataset using the trained model.

A common way to move between datasets in the context of convolutional neural networks is transfer learning. Transfer learning refers to the process of using a pre-trained network and adapting it to a new but related dataset. Instead of training from scratch, the model can begin training from a point of knowledge. Without transfer learning, the model must be randomly seeded. However, when utilising transfer learning, the end point of the first model is used as the starting point of the second model. The end point of the first model is closer to the converged state of the second model than a random seed would be. This means that the network does not have to undergo as much training.

The trained Vero White model was transferred to aluminium by loading the Vero White model at epoch 199 and then training on an aluminium dataset. Figure S15(a) shows the progression of this transfer training. It highlights the two key principles of transfer learning. The initial loss at epoch zero is much less as the model is already pretrained. Additionally, the model required fewer epochs to converge with the best being 135.

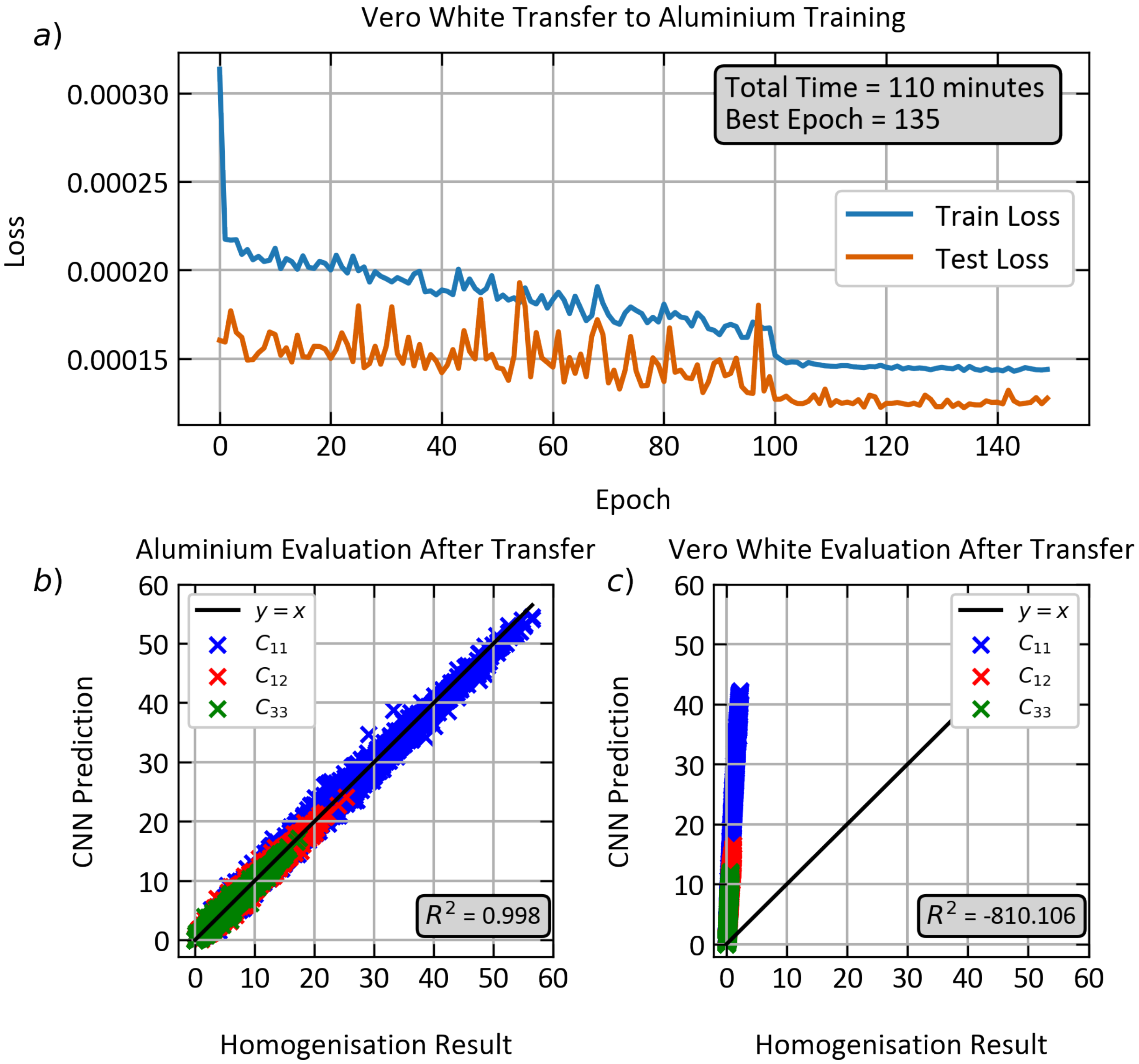

**Figure S15:** a) The testing and training loss history from transfer training using aluminium material. b) A plot of regression between the homogenisation values and the CNN values for the aluminium dataset using the transfer trained model. c) A plot of regression between the homogenisation values and the CNN values for the Vero White dataset using the transfer trained model.

Figure S15(b) shows the results for aluminium once the transfer learning is completed. It shows excellent results with an $R^2$ score of 0.998. This shows that not only does transfer learning produce a quicker result, but it can still produce an accurate one too.

In terms of covering more materials, it would be advantageous if this model could be continually transferred to other materials. If the model is to be used on one material at a time, then continuous transfer learning is a suitable method. However, this model suffers from a problem termed catastrophic forgetting. Figure S15(c) shows the results of passing Vero White structures through the model after it has been transferred to aluminium. Now the model is trained on aluminium it over predicts the Vero White properties. This is despite having been previously trained with these Vero White structures. All the training knowledge has been lost. This means that continuous transfer learning cannot be used to assemble a model capable of handling multiple materials at the same time.

Wider research has suggested that prune and select style algorithms that assign network connections to different tasks based on importance, might be a method to overcome catastrophic forgetting (Dekhovich et al., 2024, 2023a). However, these types of algorithms are still in their infancy. They have been tested on mechanics problems (Dekhovich et al., 2023b) but have their own challenges to consider. Exactly how to prune the network, the cost of retraining pruned networks, and the added complexity of the pruned networks are all examples of challenges that make the catastrophic forgetting problem difficult to overcome.

An alternative, and arguably more robust method, for this application is to transfer both the old and new datasets together at the same time. In this case, this would be taking the trained Vero White model as a starting place, then retraining on both the Vero White and aluminium datasets at the same time. Figure S16(a) shows this methodology still maintains the benefits of transfer learning. Figure S16(b) and Figure S16(c) show that the transfer trained model can accurately predict the two material datasets that it was transfer trained on. This shows the transfer to aluminium is successful and there is no catastrophic forgetting.

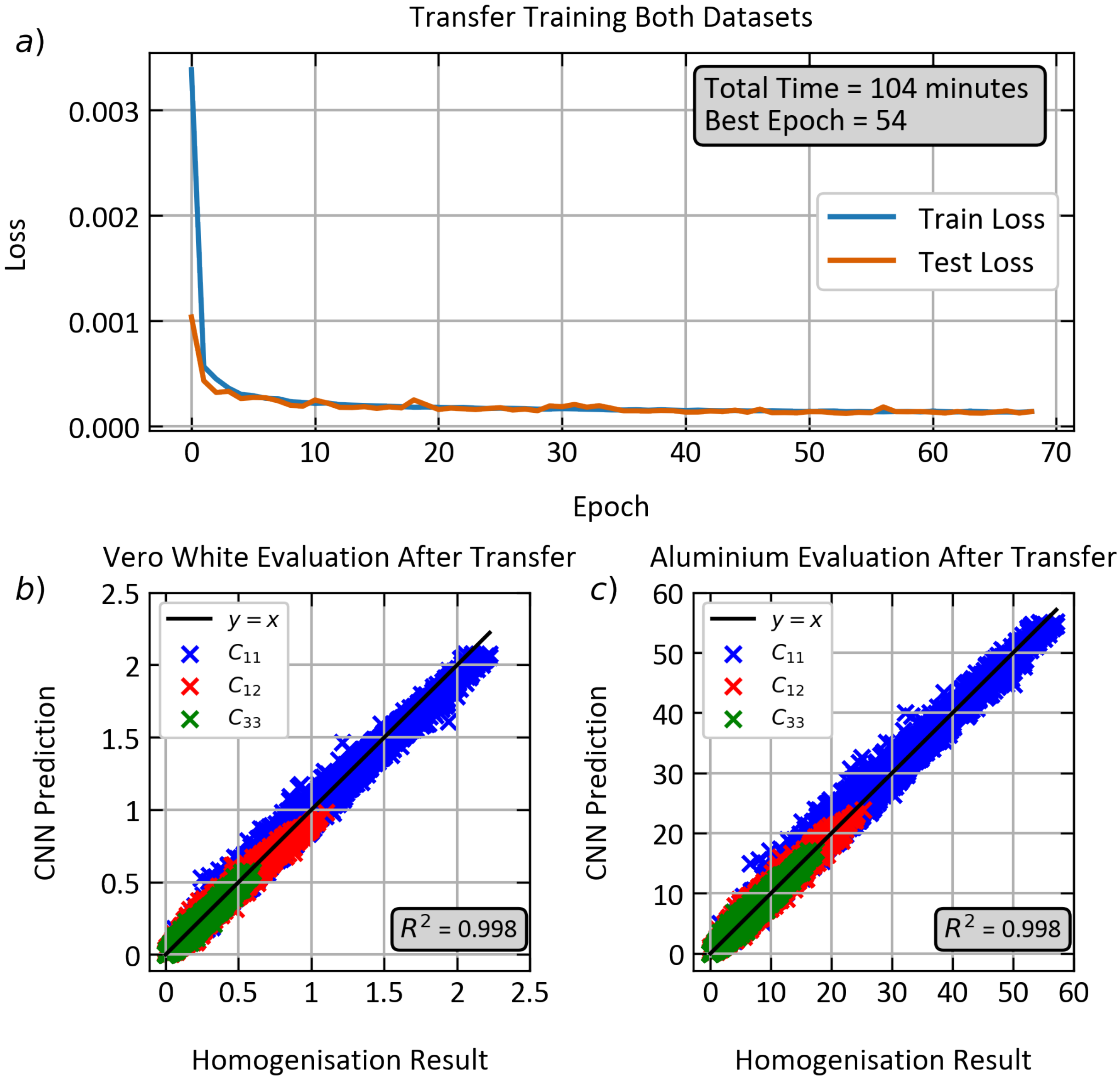

**Figure S16:** a) The testing and training loss history from transfer training using both materials. b) A plot of regression between the homogenisation values and the CNN values for the Vero White dataset using the transfer trained model. c) A plot of regression between the homogenisation values and the CNN values for the aluminium dataset using the transfer trained model.

## S8 Extreme Points Data Sampling Method

The choice of training data is key for the local generalised models. As the model is expected to interpolate a given material class bubble, it is important that the data represents this bubble. It is also important that as limited data as possible is used to represent the bubble to increase the training efficiency of each localised model. Extremal points of the bubbles can be chosen to represent the boundary of the bubble. The points chosen are the top (highest $E$ value), left (lowest $\nu$ value), base (lowest $E$ value) and the right (highest $\nu$ value). In some cases, there might be overlapping points, e.g. in the Elastomer and Metal bubbles the right and base data point are the same. Using the extremal data points, the centroid of the bubble can be located too. The extremal points and the centroid can be considered the minimalist representation of the materials bubble. Figure S17 shows how the training data points are selected using the polymer bubble as an example.

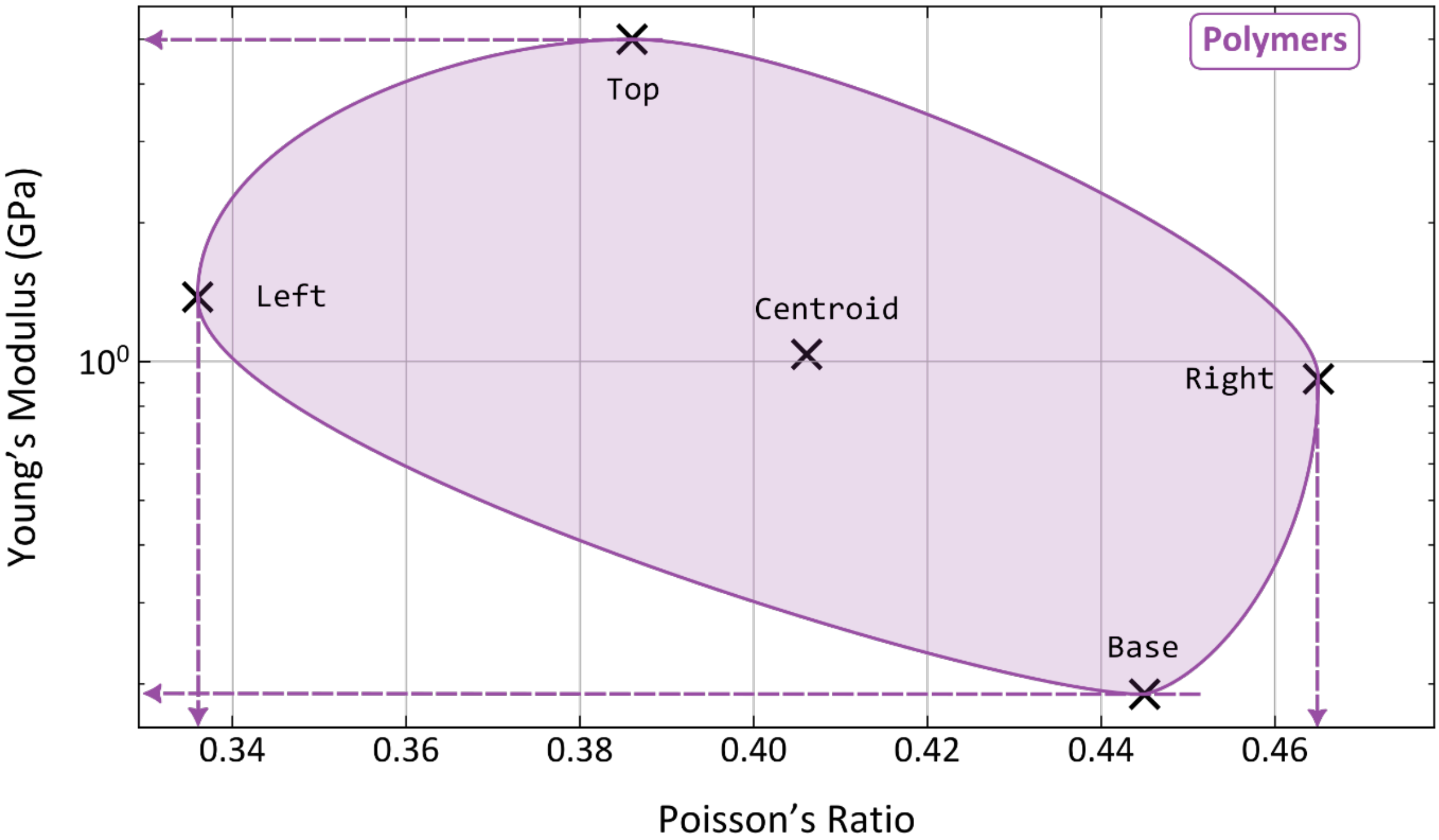

**Figure S17:** A diagram showing the Polymer group bubble and the selection of the training data points. The extremal points are selected then the centroid of the points is calculated. Training points are symbolised by $\times$.

The four or five material points detailed above form the training dataset of each localised model. Each data point contains all 87,473 topologies. These are shuffled, then divided using an 80:20 train–test split. To evaluate the accuracy of the local model three or four interpolation points were chosen. These were designed to be as far from the training points in the materials space as possible. They also contain all 87,473 topologies, and all these topologies are used for evaluation. None have been used in training. Figure S18 shows how the interpolation data points are selected, again using the polymer bubble as an example. A successful model would be one with a high accuracy score on all the interpolation points. The model can be considered to have a good accuracy if the $R^2$ score of each of the interpolation points is high.

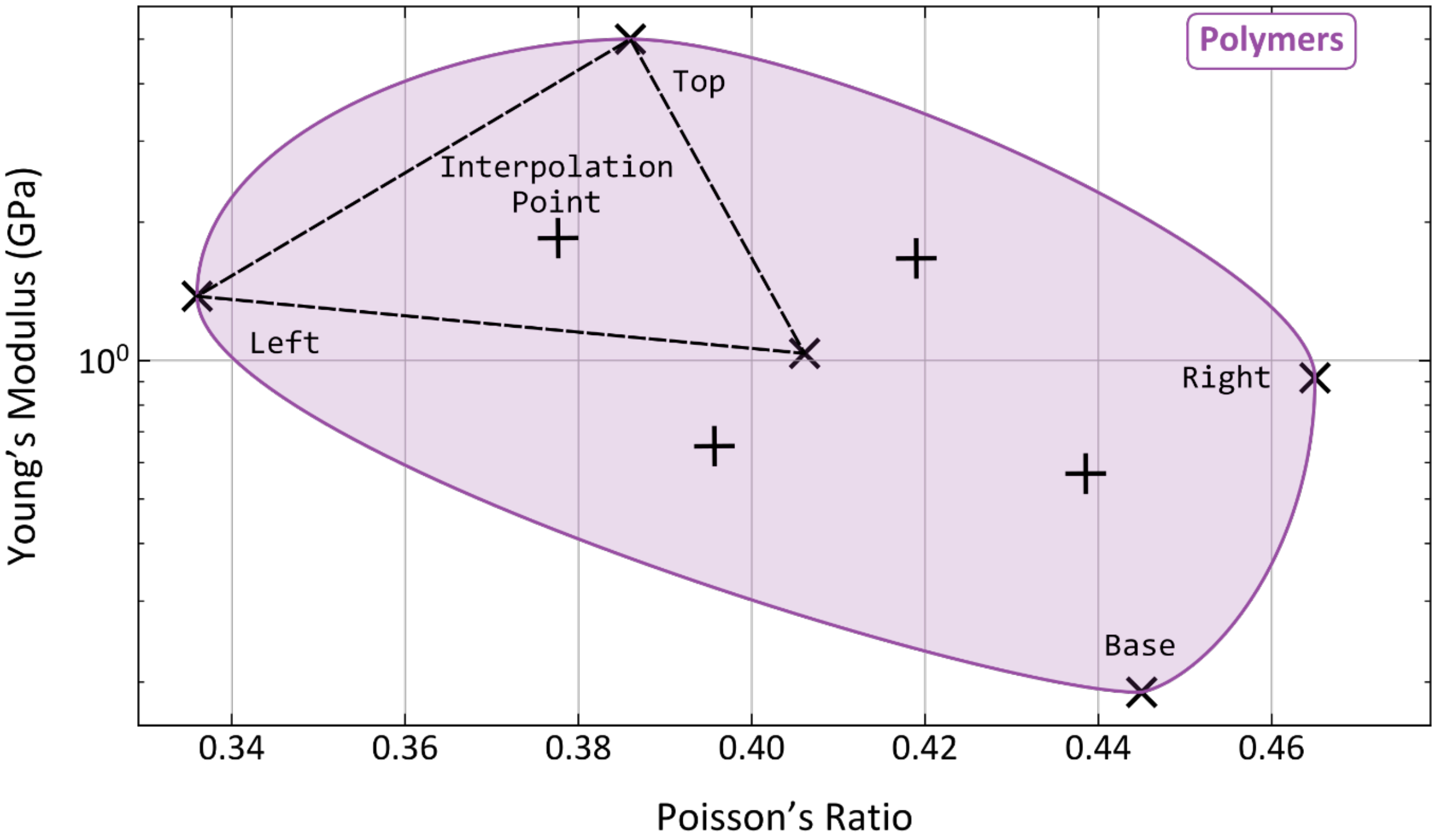

**Figure S18:** A diagram showing how the interpolation points are chosen. This is done through firstly selecting consecutive points on the boundary. Then the centroid of the triangle, formed between those points and the bubble centroid, is calculated. These triangle centroids become the interpolation points. They are designated with the + symbol.

All models were trained with their four or five initial training points. If, following evaluation, additional points were needed, they were chosen using the following method. Firstly, the $E$ midpoint between consecutive training data points in the logarithmic domain was found. This was done because $E$ is the dominant axis. An example, for the midpoint between the top and left data points would be expressed using Equation S19.

$$E_{TL} = \exp\left(\frac{\ln(E_T) + \ln(E_L)}{2}\right) \tag{S19}$$

Where the subscripts $T$, $L$ and $TL$ describe top, left and top left points respectively. The $\nu$ value corresponding to these new $E$ points could then be read from the Ashby bubble. Figure S19 gives an example of how additional points were added to the polymer bubble. Should more rounds of additional training points still be required, the process can be repeated between consecutive points.

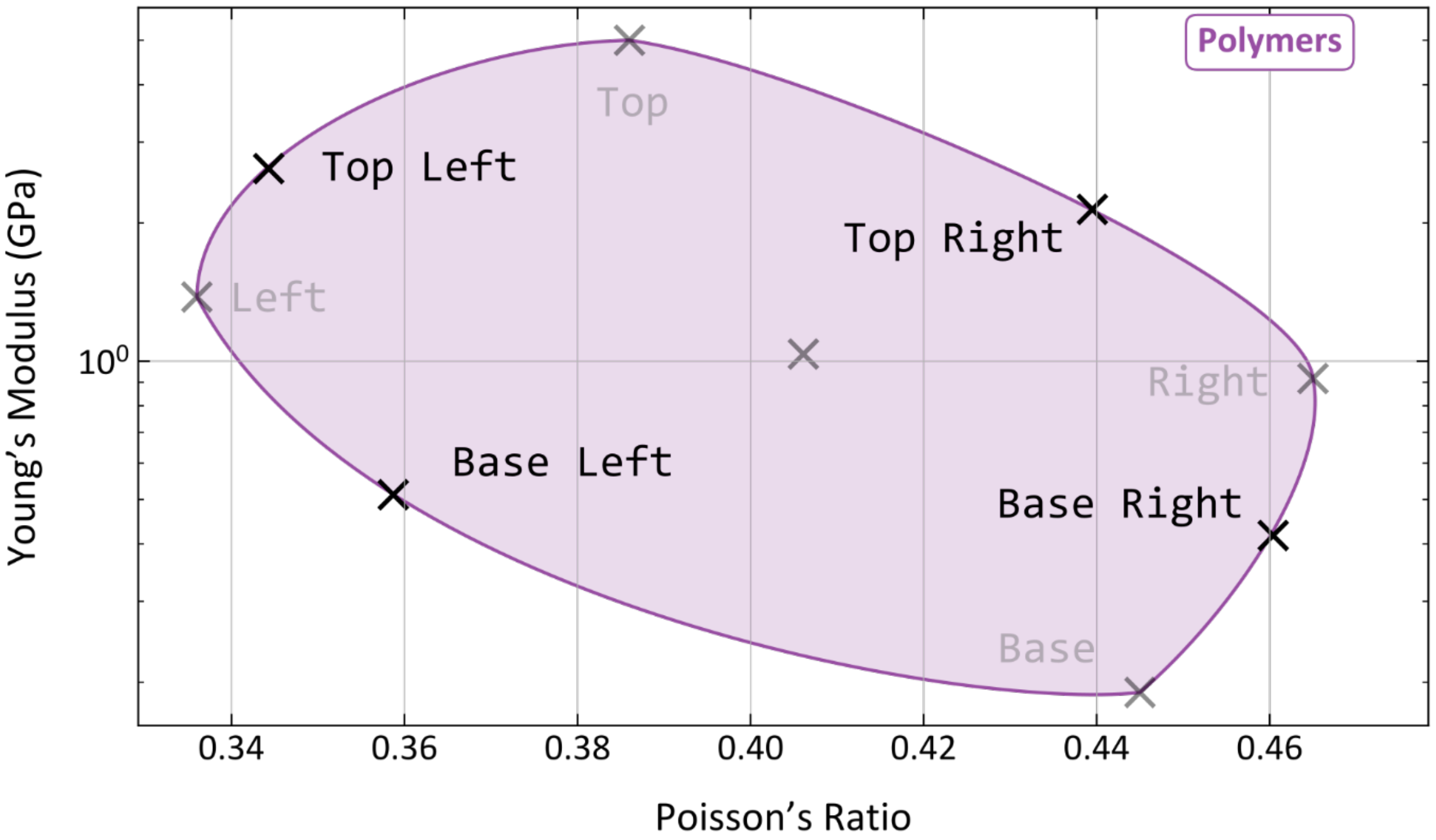

**Figure S19:** A diagram showing an example of adding additional training points to a local model. The points are found by calculating the midpoint of $E$ on the logarithmic scale.

Figure S20 shows the progression of two iterations of the Polymer bubble. The first contained only the starting points and showed poor regression results. As more training points are added for the second iteration, the interpolation score increases. This process can be continued if necessary.

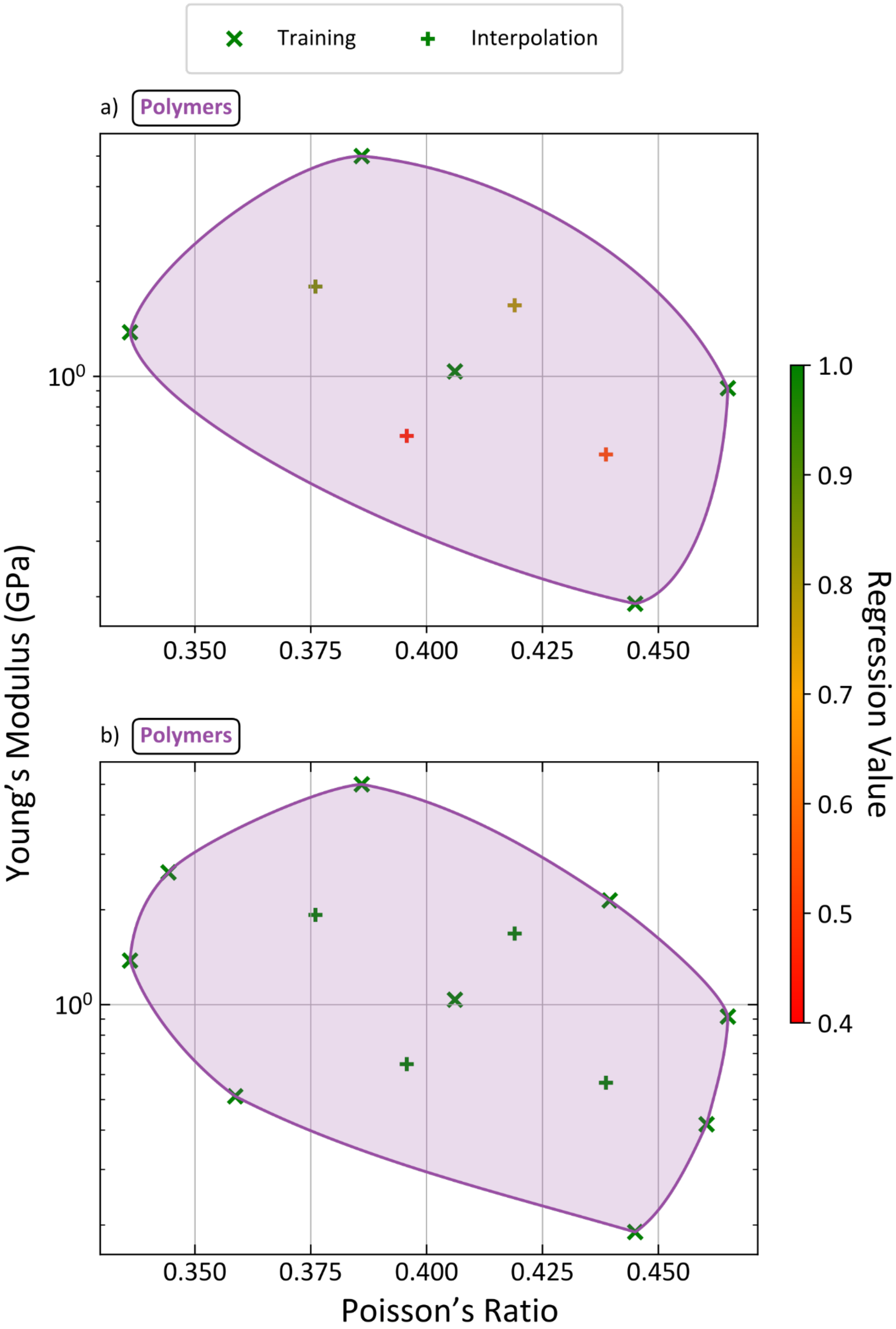

**Figure S20:** The results progression of the polymers bubble as more training points are added. a) five training points, b) nine training points.

## S9 Grid Training Point Evaluation

To assess the suitability of thirteen $E$ values from $10^{-3}$ to $10^{3}$ and five $\nu$ values of 0.09, 0.19, 0.29, 0.39, 0.49 to act as a grid model initial smaller studies were performed on the $C_{11}$ value. One fixed the $\nu$ value and investigated $E$ interpolation, the second did the reverse.

The first studied fixed $\nu$ at 0.09. $E$ values of 1, 10, 100 and 1000 GPa were used to train a model with the intermediate points used to test the model. The results are shown in Table S3.

**Table S3:** The initial limited $E$ interpolation test results.

| $E$ (GPa) | $\nu$ | Training or Interpolation | $R^2$ Accuracy Score |
| --- | --- | --- | --- |
| 1000 | 0.09 | Training | 0.998 |
| 900 | 0.09 | Interpolation | 0.978 |
| 800 | 0.09 | Interpolation | 0.894 |
| 700 | 0.09 | Interpolation | 0.696 |
| 600 | 0.09 | Interpolation | 0.291 |
| 500 | 0.09 | Interpolation | -0.491 |
| 400 | 0.09 | Interpolation | -0.864 |
| 300 | 0.09 | Interpolation | 0.311 |
| 200 | 0.09 | Interpolation | 0.931 |
| 100 | 0.09 | Training | 0.998 |
| 90 | 0.09 | Interpolation | 0.980 |
| 80 | 0.09 | Interpolation | 0.906 |
| 70 | 0.09 | Interpolation | 0.731 |
| 60 | 0.09 | Interpolation | 0.409 |
| 50 | 0.09 | Interpolation | 0.390 |
| 40 | 0.09 | Interpolation | 0.732 |
| 30 | 0.09 | Interpolation | 0.935 |
| 20 | 0.09 | Interpolation | 0.981 |
| 10 | 0.09 | Training | 0.998 |
| 9 | 0.09 | Interpolation | 0.982 |
| 8 | 0.09 | Interpolation | 0.914 |
| 7 | 0.09 | Interpolation | 0.757 |
| 6 | 0.09 | Interpolation | 0.574 |
| 5 | 0.09 | Interpolation | 0.713 |
| 4 | 0.09 | Interpolation | 0.876 |
| 3 | 0.09 | Interpolation | 0.970 |
| 2 | 0.09 | Interpolation | 0.988 |
| 1 | 0.09 | Training | 0.998 |
| | | Average: | 0.699 |

With a poor average it is clear that at least one intermediate value needed to be included in the training data. Figure S21 shows a plot of the $R^2$ accuracy score against $E$. The half decade intervals (5, 50 & 500 GPa) are highlighted as being approximately the worst performing values across the data. These values were therefore suggested as the inclusion within the training points.

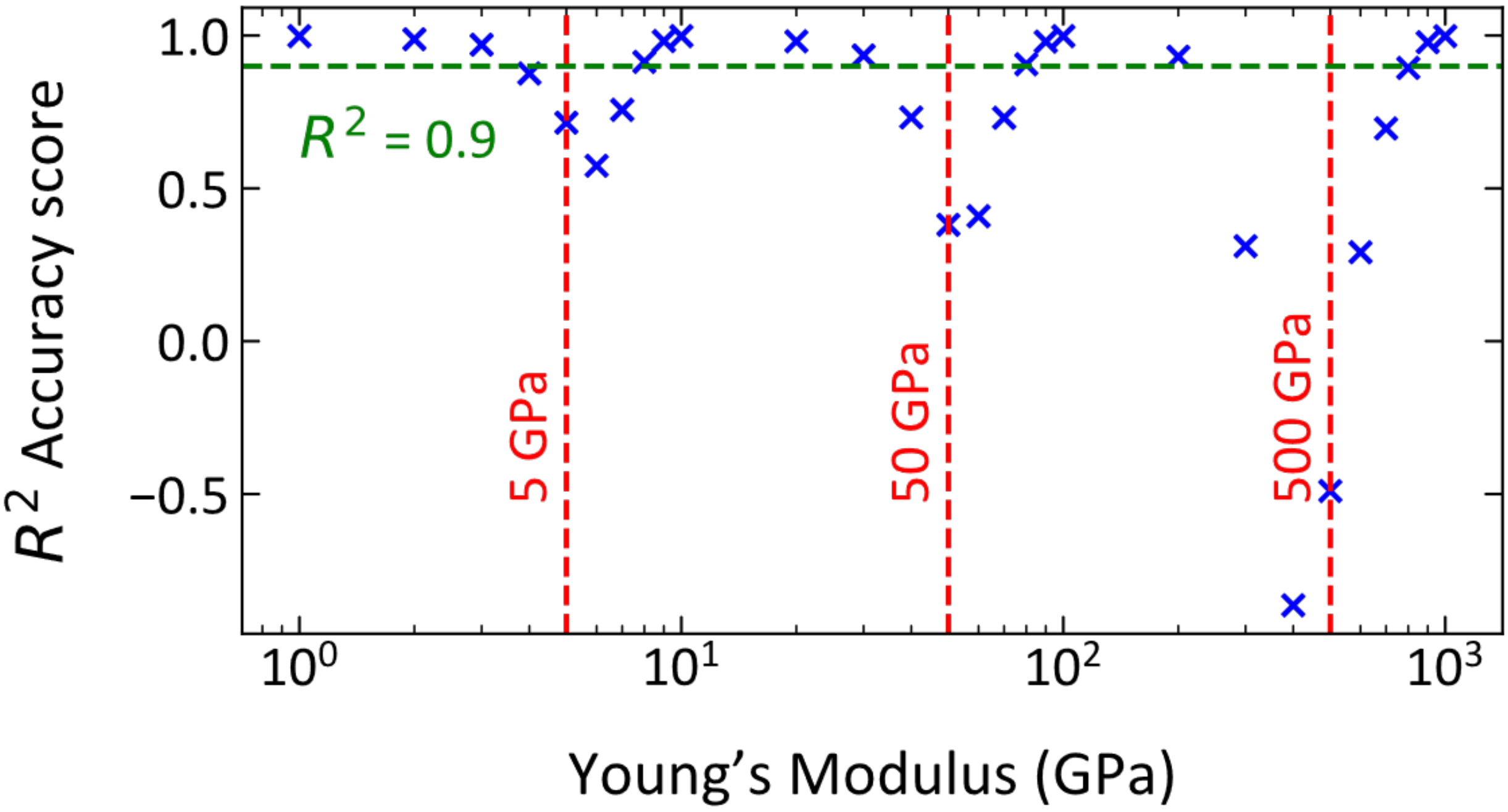

**Figure S21:** A diagram showing how the error metric compares against $E$ value for this test. The red lines show the peaks in error at the half decade intervals throughout the initial training while the green line shows the minimum error standard of 0.9.

This study was repeated with a fixed $\nu$ at 0.09. This time a wider range of training points were included, and the half decade values were included as well. The results are shown in Table S4. This time the average was much higher at 0.994 and Figure S22 indicates all values are now performing above the minimum of 0.9. As such the half decade intermediate points were considered suitable.

**Table S4:** The expanded $E$ interpolation test results.

| $E$ (GPa) | $\nu$ | Training or Interpolation | $R^2$ Accuracy Score |
|---|---|---|---|
| 1000 | 0.09 | Training | 0.984 |
| 900 | 0.09 | Interpolation | 0.986 |
| 800 | 0.09 | Interpolation | 0.988 |
| 700 | 0.09 | Interpolation | 0.99 |
| 600 | 0.09 | Interpolation | 0.991 |
| 500 | 0.09 | Training | 0.991 |
| 400 | 0.09 | Interpolation | 0.990 |
| 300 | 0.09 | Interpolation | 0.988 |
| 200 | 0.09 | Interpolation | 0.989 |
| 100 | 0.09 | Training | 0.995 |
| 90 | 0.09 | Interpolation | 0.995 |
| 80 | 0.09 | Interpolation | 0.995 |
| 70 | 0.09 | Interpolation | 0.995 |
| 60 | 0.09 | Interpolation | 0.995 |
| 50 | 0.09 | Training | 0.995 |

**Table S4:** The expanded $E$ interpolation test results.

| $E$ (GPa) | $\nu$ | Training or Interpolation | $R^2$ Accuracy Score |
| --- | --- | --- | --- |
| 40 | 0.09 | Interpolation | 0.995 |
| 30 | 0.09 | Interpolation | 0.994 |
| 20 | 0.09 | Interpolation | 0.993 |
| 10 | 0.09 | Training | 0.996 |
| 9 | 0.09 | Interpolation | 0.996 |
| 8 | 0.09 | Interpolation | 0.996 |
| 7 | 0.09 | Interpolation | 0.995 |
| 6 | 0.09 | Interpolation | 0.996 |
| 5 | 0.09 | Training | 0.996 |
| 4 | 0.09 | Interpolation | 0.996 |
| 3 | 0.09 | Interpolation | 0.995 |
| 2 | 0.09 | Interpolation | 0.993 |
| 1 | 0.09 | Training | 0.996 |
| 0.9 | 0.09 | Interpolation | 0.996 |
| 0.8 | 0.09 | Interpolation | 0.996 |
| 0.7 | 0.09 | Interpolation | 0.996 |
| 0.6 | 0.09 | Interpolation | 0.996 |
| 0.5 | 0.09 | Training | 0.996 |
| 0.4 | 0.09 | Interpolation | 0.996 |
| 0.3 | 0.09 | Interpolation | 0.995 |
| 0.2 | 0.09 | Interpolation | 0.995 |
| 0.1 | 0.09 | Training | 0.996 |
| | | Average: | 0.994 |

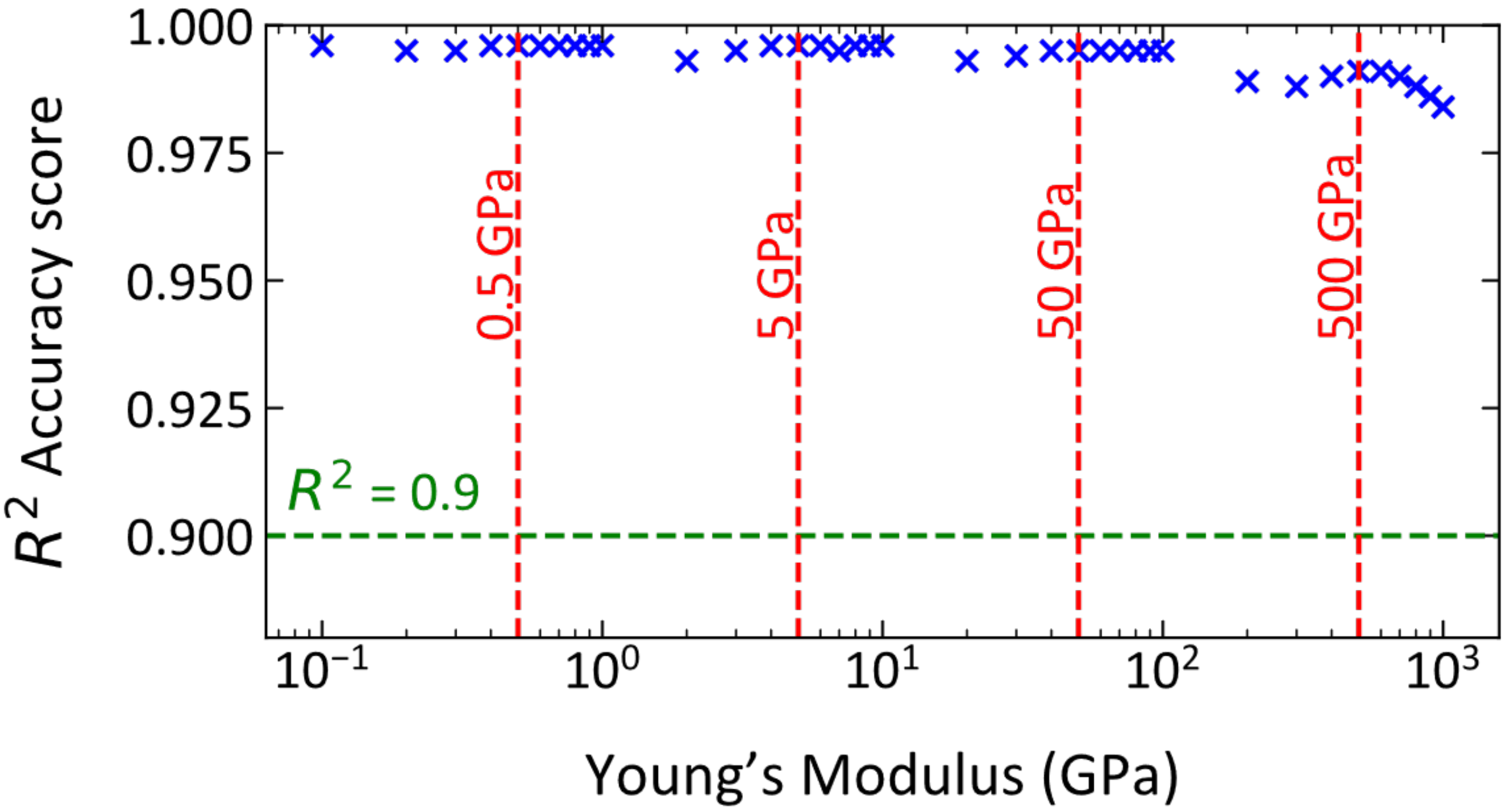

**Figure S22:** A diagram showing how the error metric compares against $E$ value for this test which included more training data. The red lines now show a lack of error at the half decade intervals throughout the initial training while the green line shows the minimum error standard of 0.9.

For the final test $E$ was fixed at 1000 GPa and $\nu$ was allowed to vary. The results are shown in Table S5. This had high scores throughout the range with an average of 0.998 and a minimum of 0.995 so five training points was considered suitable.

**Table S5:** The $\nu$ interpolation test results.

| $E$ (GPa) | $\nu$ | Training, Interpolation or Extrapolation | $R^2$ Accuracy Score |
| --- | --- | --- | --- |
| 1000 | 0.49 | Training | 0.996 |
| 1000 | 0.44 | Interpolation | 0.995 |
| 1000 | 0.39 | Training | 0.999 |
| 1000 | 0.34 | Interpolation | 0.999 |
| 1000 | 0.29 | Training | 0.999 |
| 1000 | 0.24 | Interpolation | 0.999 |
| 1000 | 0.19 | Training | 0.999 |
| 1000 | 0.14 | Interpolation | 0.999 |
| 1000 | 0.09 | Training | 0.998 |
| 1000 | 0.04 | Extrapolation | 0.998 |
| | | Average: | 0.998 |

# S10 Further Details on the Accelerated Model

## S10.1 Selecting Initial Points

Thirty Sobol sequence points were generated using a Sobol sequencing method. Unlike grid models or purely random sequences, Sobol sequences are designed to fill a multi-dimensional space more efficiently and uniformly, reducing clustering and gaps. The specific algorithm employed here was set to find 30 distributed points in a unit cube. The unit cube and the points are then scaled to match the $E$, $\nu$, $\rho$ design space. Finally, a nearest neighbour algorithm finds the closest possible training point for every Sobol point. It is these nearest points that form the 30 initial training points.

For the accelerated model these 30 initial training points are shown in Figure S23.

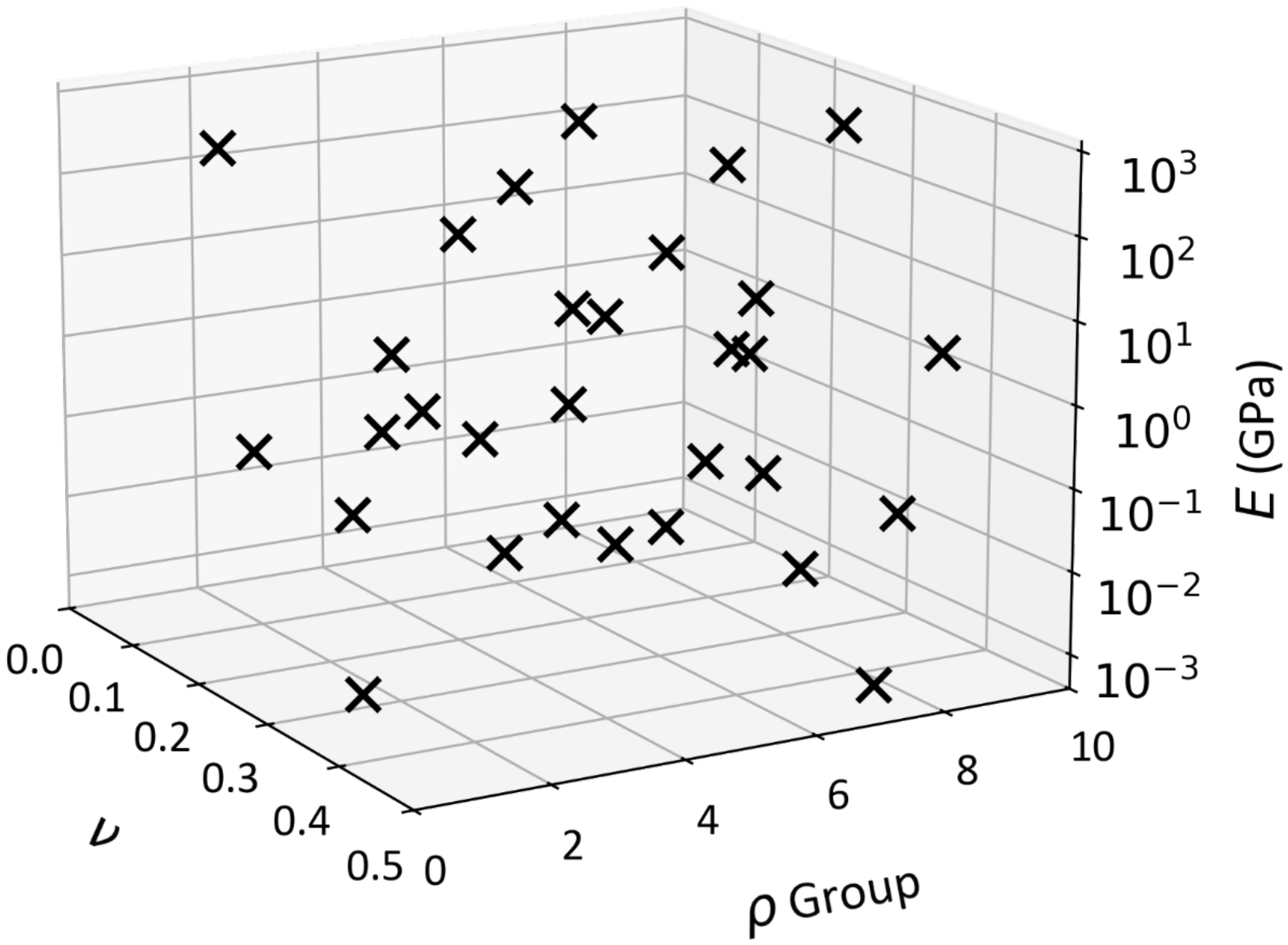

**Figure S23:** The thirty starter points for the adaptive sampling method chosen using Sobol sequencing.

## S10.2 Results of Using Adaptive Sampling Only

At the end of each adaptive sampling iteration, the $E$ and $\nu$ value with the lowest $R^2$ value for each density group would be added to the training dataset, as long as it was not already in the training dataset. This resulted in 94 of the 1,010 data points being used after eight iterations. Figure S24 shows the additional points being added to the training dataset at each iteration. In the very early iterations, extreme areas of the dataset are added. Figure S25 shows the corresponding progress of regression scores for the entire dataset as the training dataset grows. The results from iteration one most clearly show that the worst performing area is the area added to the training dataset for iteration two.

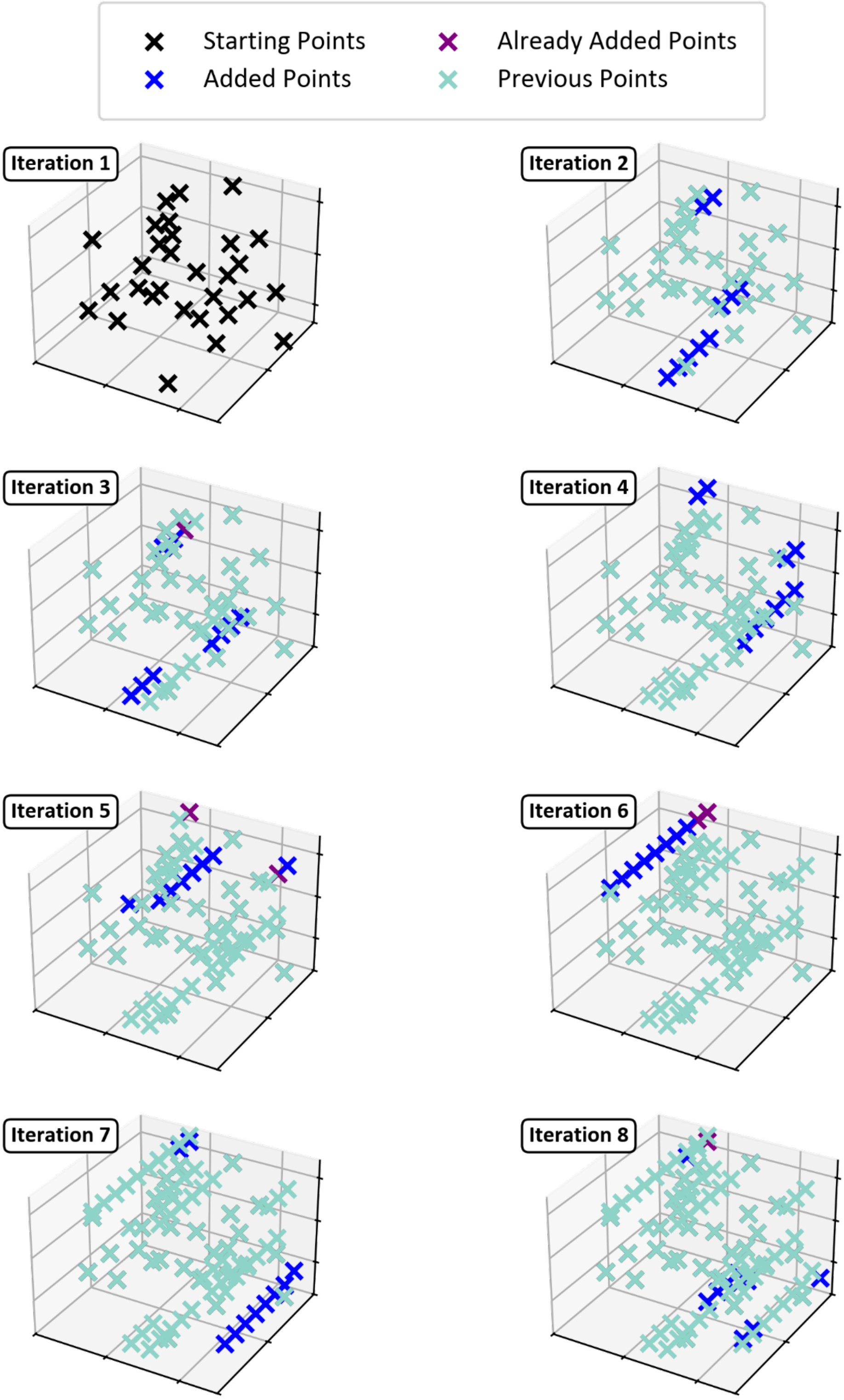

**Figure S24:** The development of the training dataset over subsequent iterations of the adaptive sampling model. The black markers represent the initial training dataset. The light blue markers represent points that are already included. The dark blue markers represent the worst performing points for that iteration. The purple markers represent points that are in the current worst performing set but have previously been added to the dataset.

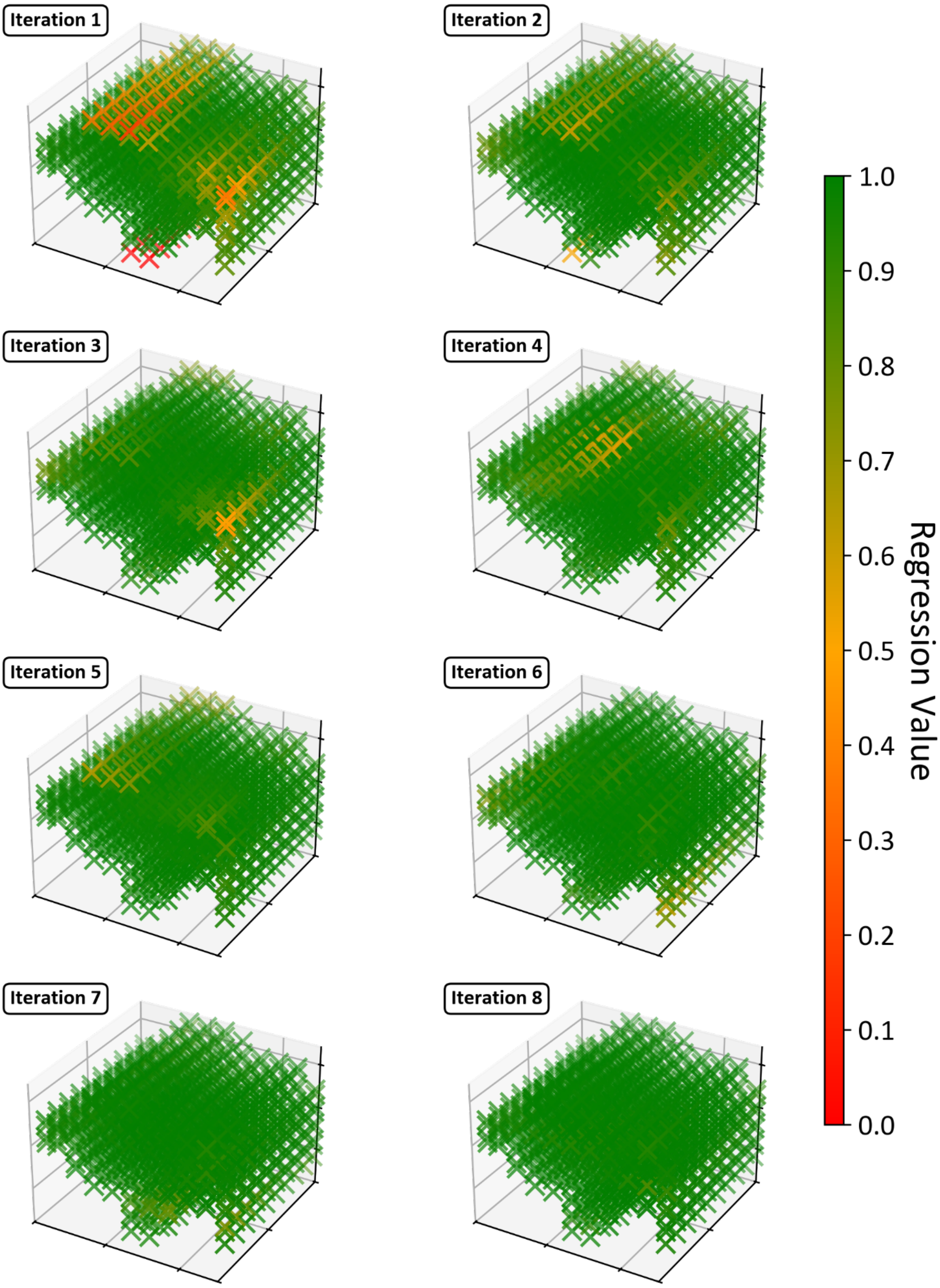

**Figure S25:** The progression of the regression scores for the entire dataset across eight iterations.

Figure S26 below shows the final $R^2$ evaluation scores across the data range for iteration 8, the lowest was 0.844. Table S6 shows the statistical spread of those $R^2$ evaluation values compared to the global grid generalised model. The table also shows a comparison of training data and training hours with the adaptive sampling model showing that a lot less data is required to train for a similar amount of time.

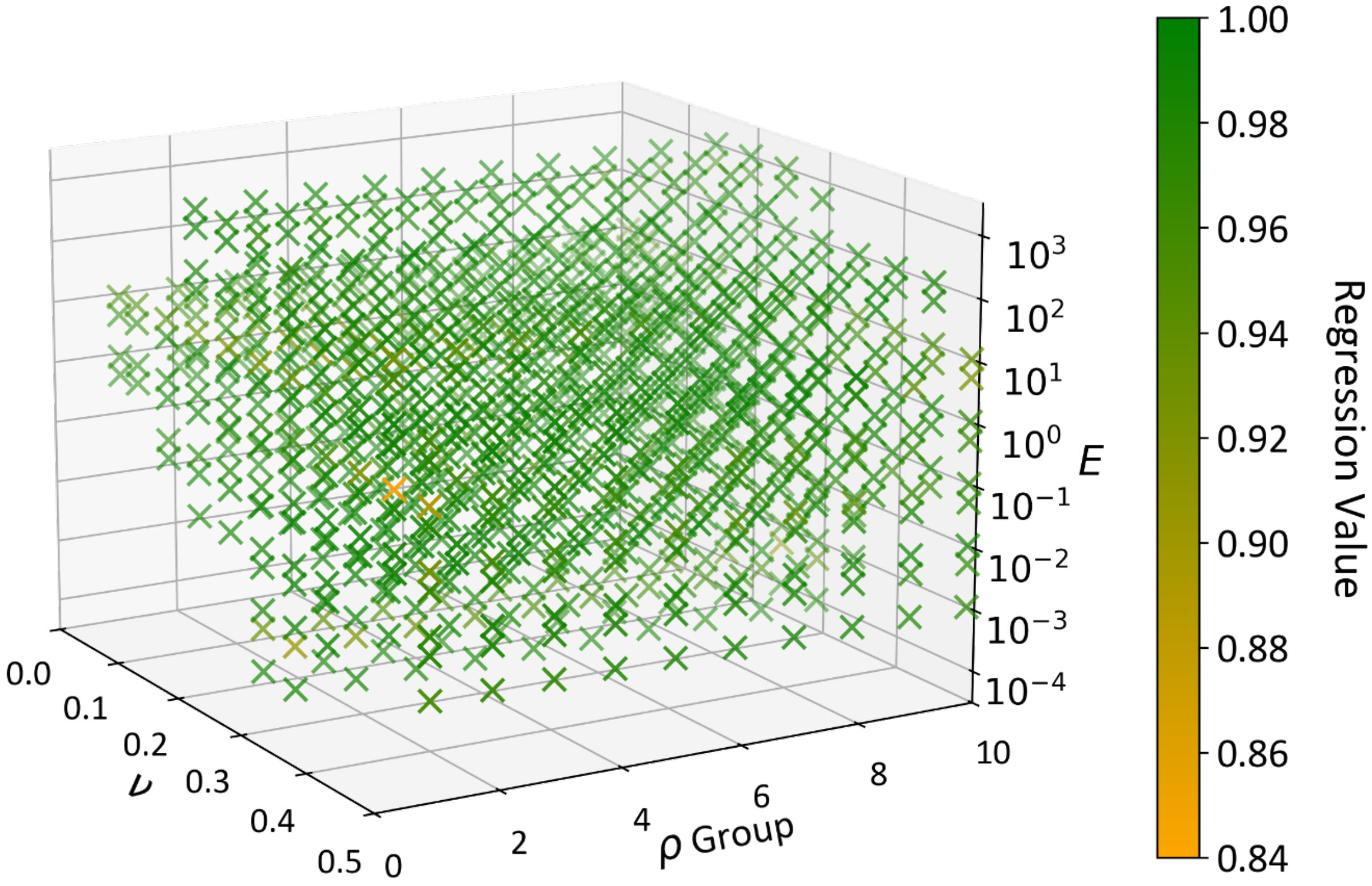

**Figure S26:** The 1,010 data points shown in the 3D variable space for iteration eight. Here the colours represent the $R^2$ evaluation score for each individual data point.

**Table S6:** Distribution of the $R^2$ evaluation values across the whole dataset, together with training data and training time, for the global grid generalised model and the adaptive sampling model.

| **Metric** | | **Global Grid Generalised Model** | **Adaptive Sampling Model** |
| --- | --- | --- | --- |
| Number of iterations | | N/A | 8 |
| Average $R^2$ | | 0.987 | 0.982 |
| Minimum $R^2$ | | 0.921 | 0.844 |
| $R^2$ Quartile Boundaries | 25% | 0.983 | 0.978 |
| | 50% | 0.991 | 0.988 |
| | 75% | 0.996 | 0.992 |
| Maximum $R^2$ | | 0.999 | 0.995 |
| Amount of iteration training data | | 53 GB | 8 GB |
| Cumulative Computational Hours | | 95 | 75 |

Although the adaptive sampling model is a reasonably accurate model, it is slightly less accurate than the non-accelerated global grid generalised model. This is particularly shown in the key metric of minimum $R^2$. Figure S27 shows the progression of minimum $R^2$ score. The adaptive sampling iterations can be continued, but there is a critical point. At this critical point, most of the data points are performing to a reasonable level. The average and maximum scores are high, as also shown in Figure S27. Only 2 of the 1,010 data points score below 0.91. The worst performing data points are therefore already included in the training dataset. Continued iterations after this critical point reduce the overall accuracy score. This reduction is likely due to the model continuing to focus on the worst performing data points, despite their accuracy being relatively good. This continued focus is at the expense of the generalised ability of the model to accurately predict all training points.

The amount of data being used to train the model is not a limiting factor. Only 8 GB of data has been used in the adaptive sampling model to train iteration eight. However, to continue to iterate further, the adaptive sampling would begin to take more time than the global grid generalised model. By iteration ten, the cumulative time spent training the model is 108 hours whereas the global grid generalised model took 95 hours. If methods to improve this training time were considered, that would help accelerate the model. One of the key methods to reduce this time is early stopping.

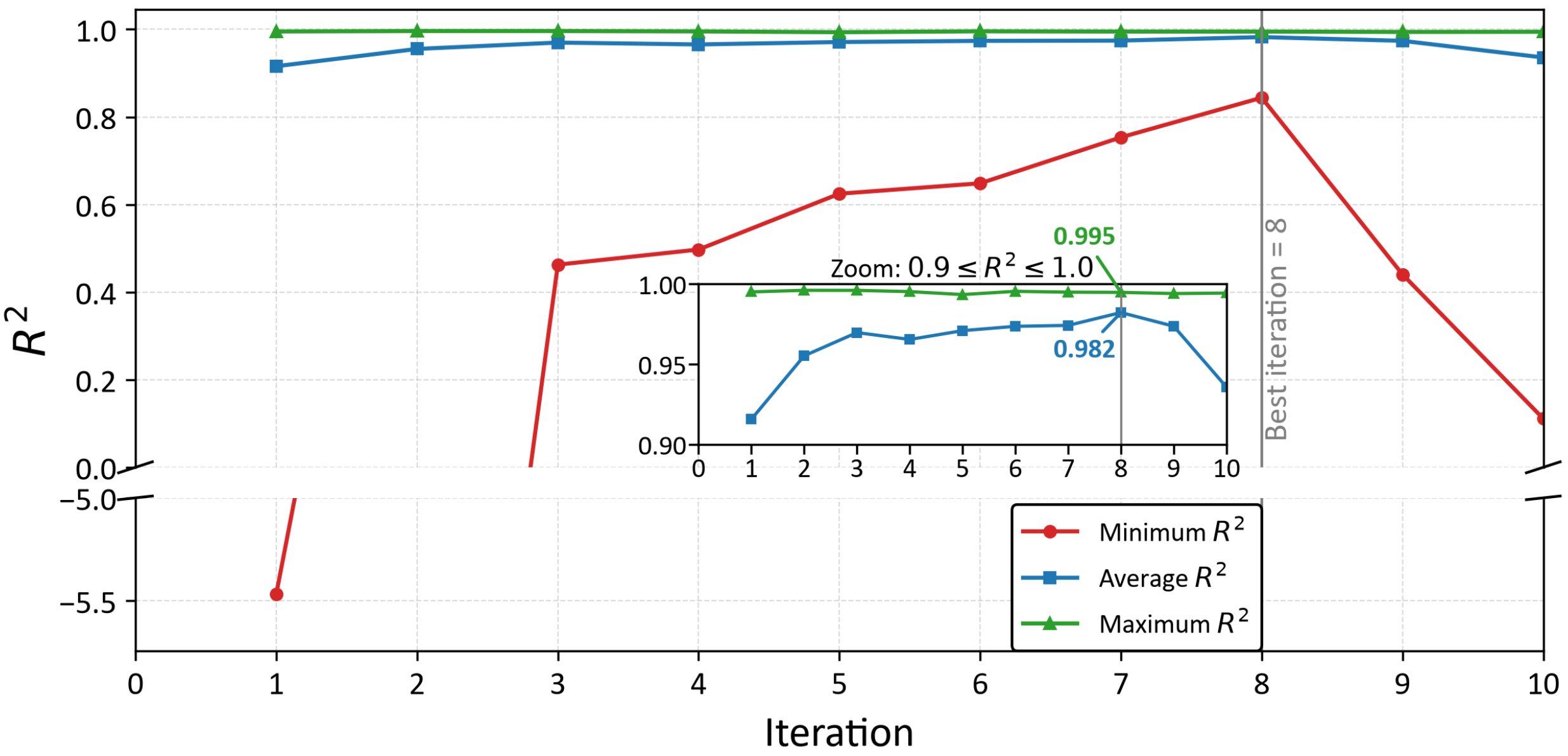

**Figure S27:** Evolution of the adaptive sampling model performance over the iterations. Minimum, mean, and maximum $R^2$ values at each iteration are displayed using a broken vertical axis. The inset magnifies the $R^2$ range. The vertical grey line identifies iteration 8, selected as the best performing iteration.

## S10.3 Adaptive Sampling with Early Stopping

### Early Stopping Methodology

Early stopping is a technique used in neural networks to stop training when performance parameters have achieved a desired level of accuracy. In the local and global grid generalised models, the models were allowed to run for a fixed number of epochs and the best model recorded. An epoch is one complete training cycle through the entire training dataset. This means that the model trains beyond the point it needs to. Early stopping tracks the training loss of the model in real time and compares if there is any meaningful improvement on the best model. If there is no meaningful improvement for a set number of epochs, then the training is stopped.

By studying the best adaptive sampling iteration (Iteration 8 shown in Figure S28), it can be seen that the training continues for a significant number of epochs with little measurable improvement in performance. The best epoch is epoch 188. However, there has been little improvement since before epoch 100. This suggests that the model is a good candidate for early stopping.

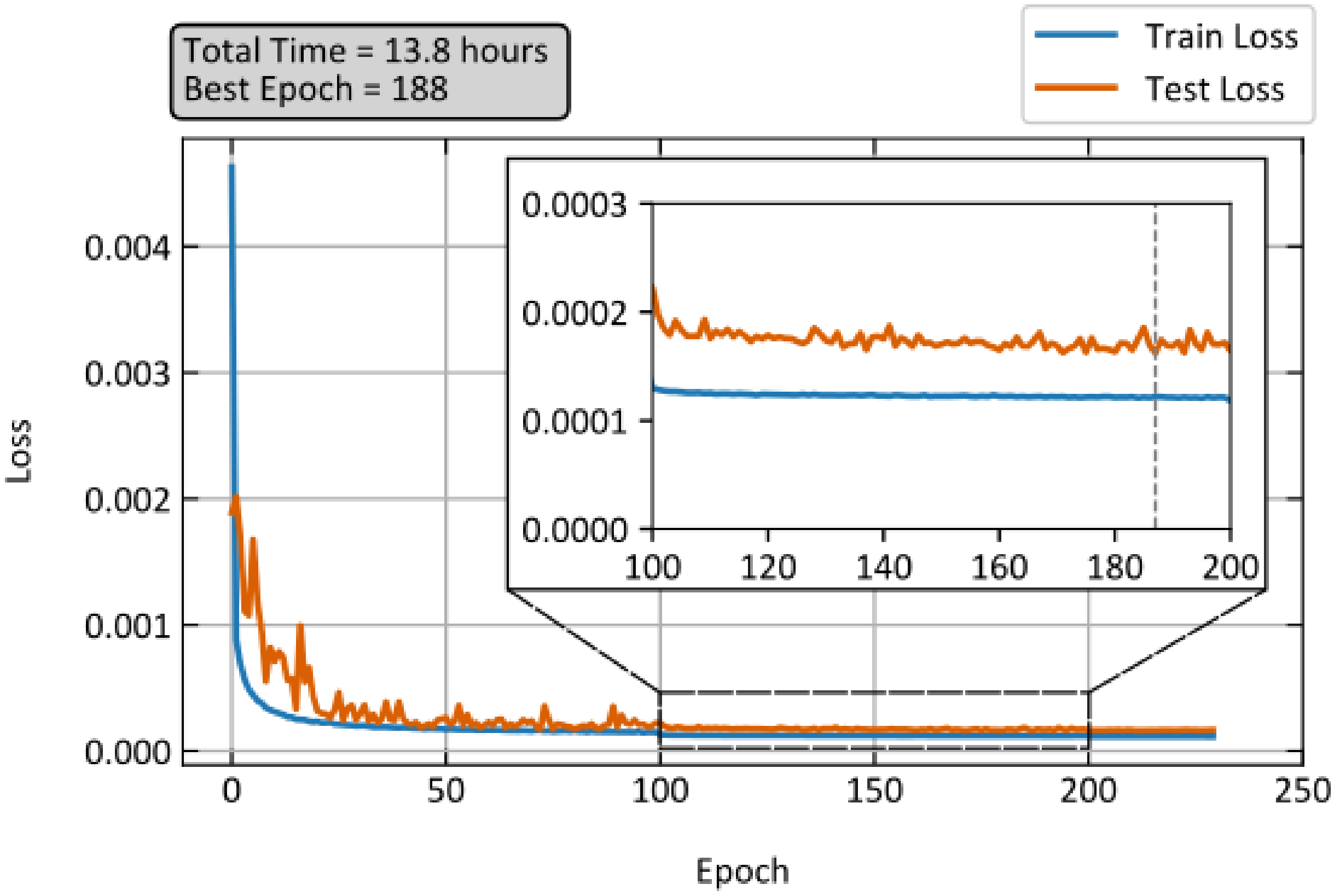

**Figure S28:** The testing and training loss history from adaptive sampling iteration 8 with significant regions highlighted. The best epoch is highlighted by the grey dashed line within the inset graph.

### Finding Early Stopping Parameters

Early stopping is defined by two values. $\delta$ is the minimum required improvement in test loss to be deemed significant and *max patience* sets the number of epochs the early stopper should wait to see this improvement. For each epoch, the decision-making process of the early stopper follows the flowchart in Figure S29.

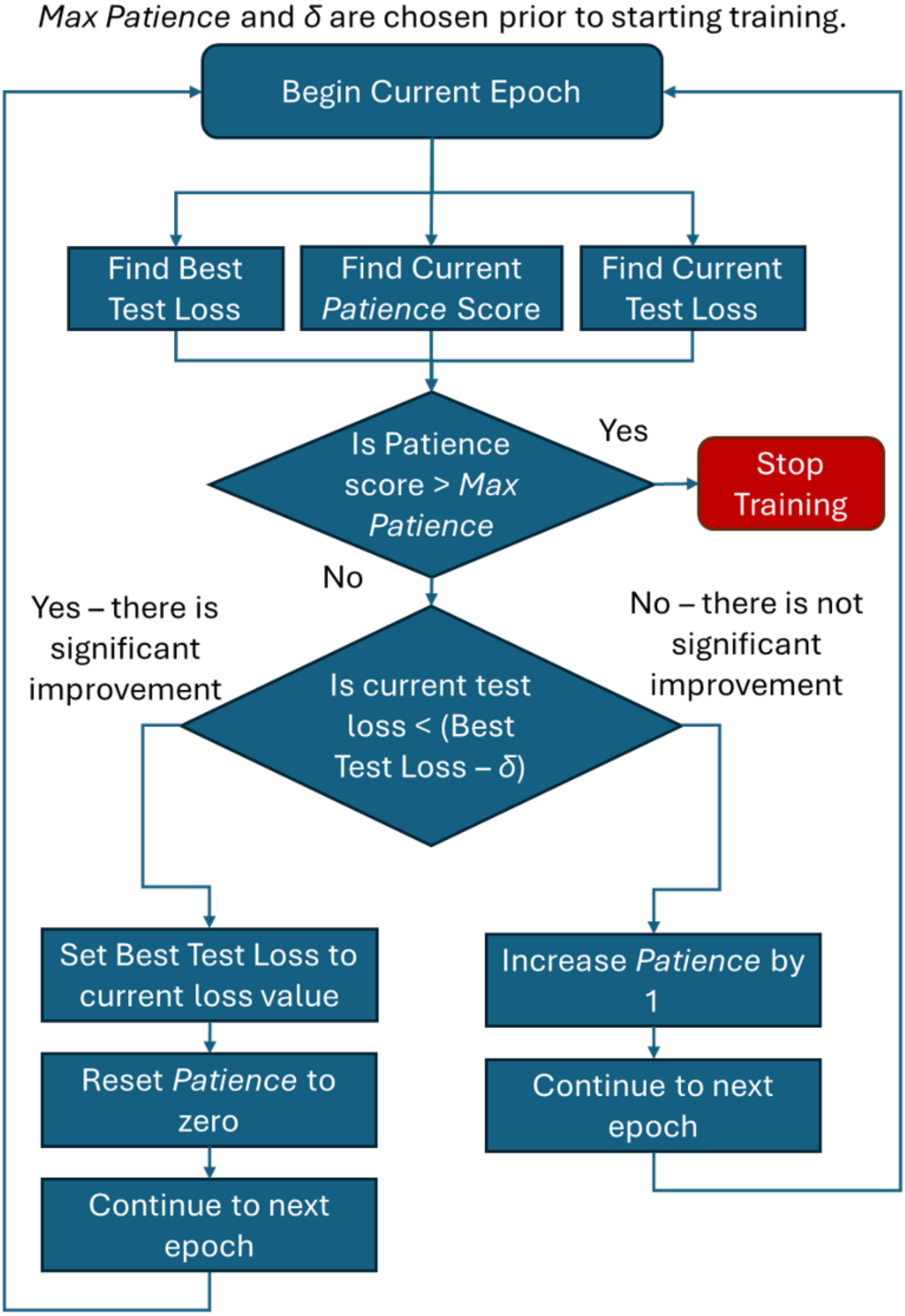

**Figure S29:** A flowchart describing the decision making of the early stopping procedure. This procedure is performed at the end of each training epoch.

The test loss values from the eighth iteration of adaptive sampling model were used to help set the values of $\delta$ and *patience* using trial and error. Setting *patience* to 15 and $\delta$ to $5 \times 10^{-8}$ leads to an early stop after 87 epochs. Here, the test loss would be 0.000169. By letting the training carry on to 188 epochs the test loss improves to 0.000162. This improvement is not worth continuing to train for a further hundred epochs. Stopping at epoch 87 saves 6.09 hours of training time compared to epoch 188. These values of $\delta$ and *patience* achieve a balance between letting the model converge and not wasting time on unnecessary training.

## Results of Adaptive Sampling with Early Stopping

The use of early stopping is likely to lead to lower performance in the earlier iterations of adaptive sampling as less training is being done per iteration. This is shown in Figure S30. The best performing iteration is iteration 13, as it achieved the highest minimum, maximum, and average $R^2$. Following this critical point, the results worsened (as was seen in the previous adaptive sampling model). At this iteration, 129 of the 1,010 data points had been included in the training dataset. This was achieved from the same thirty starting points that were used in the adaptive sampling version. Figure S31 shows the progression of training points being added to the dataset for each iteration. Figure S32 shows the progression of the regression scores for a given iteration. Figure S32 also shows that more of the space performs worse at earlier iterations.

Figure S33 shows the final $R^2$ evaluation scores across the data range for the best iteration, iteration 13. Table S7 shows the statistical spread of those $R^2$ evaluation values compared to the global grid generalised model. The use of early stopping has achieved the objective of allowing the model to run for more iterations with each iteration being computationally more efficient. Only 11 GB of training data is required for this model with a cumulative time of 56 hours for thirteen iterations.

This model remains a reasonably accurate model but still less accurate than the global grid generalised model. With early stopping the model scored a minimum of 0.901, with an average of 0.989. 99% of the data points scored 0.950 or greater. The worst performing data points are therefore relatively high when the critical point has been reached.

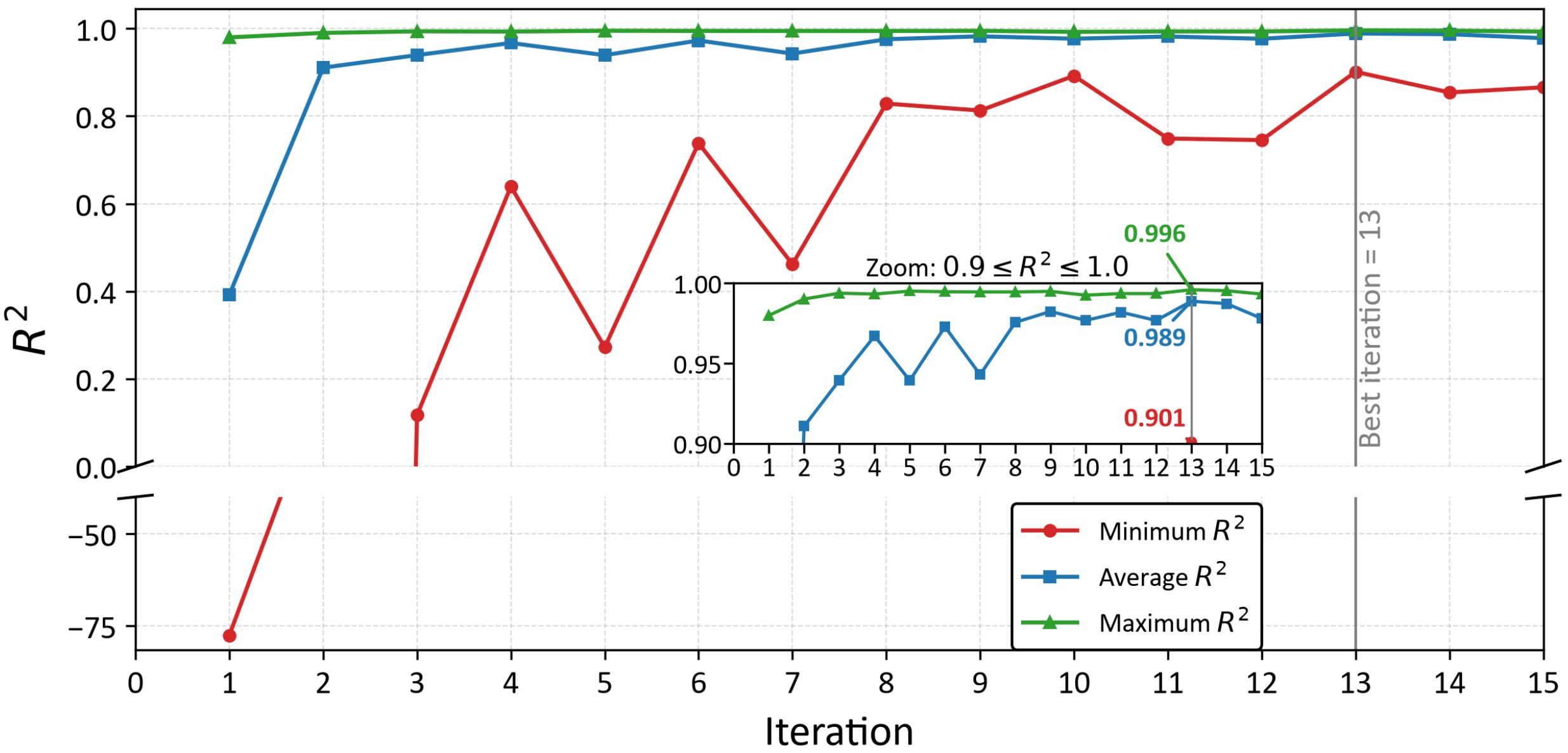

**Figure S30:** Evolution of the adaptive sampling with early stopping model performance over the iterations. Minimum, mean, and maximum $R^2$ values at each iteration are displayed using a broken vertical axis. The inset magnifies the $R^2$ range. The vertical grey line identifies iteration 13, selected as the best performing iteration.

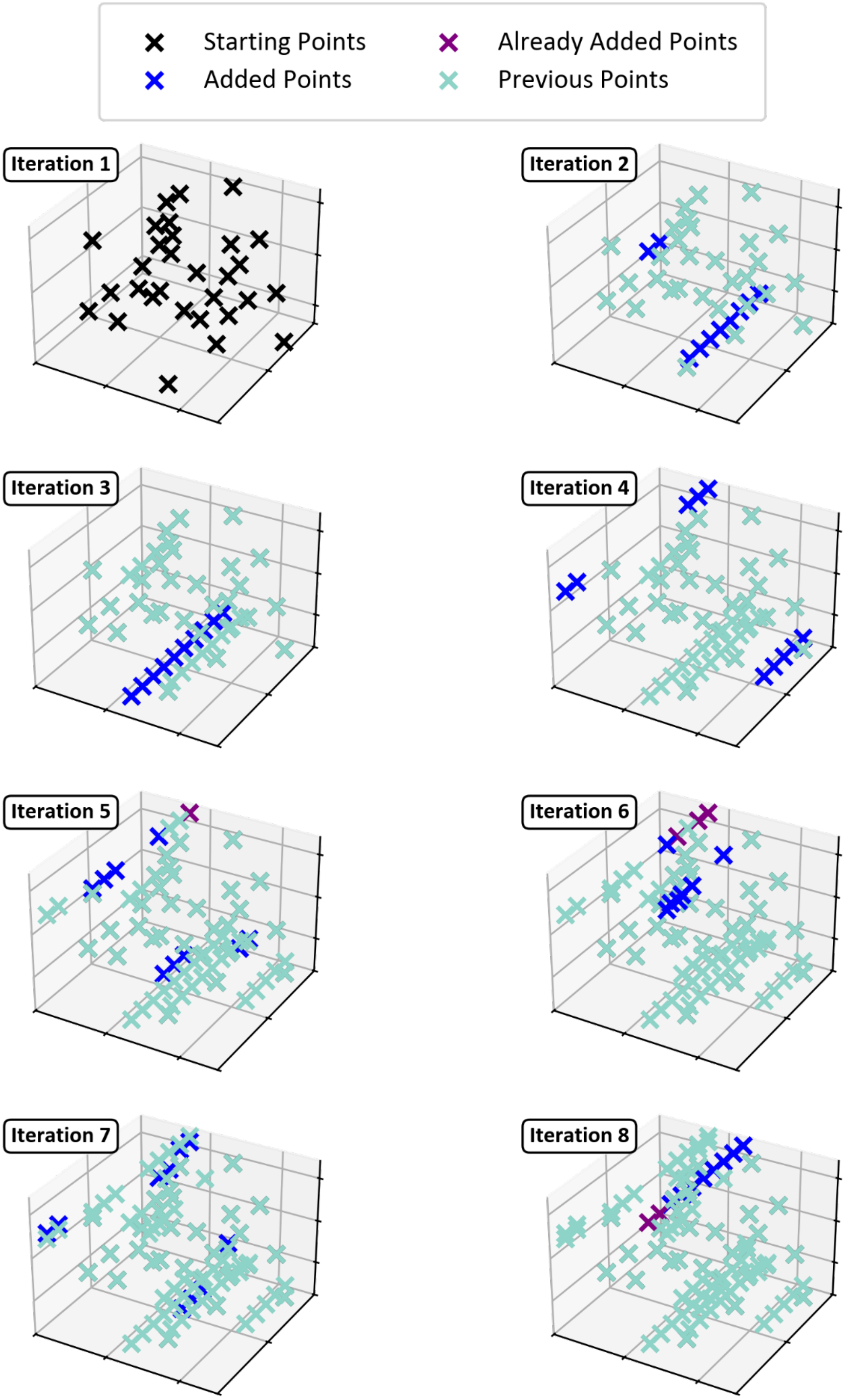

Starting Points
Added Points
Already Added Points
Previous Points
Iteration 1
Iteration 2
Iteration 3
Iteration 4
Iteration 5
Iteration 6
Iteration 7
Iteration 8

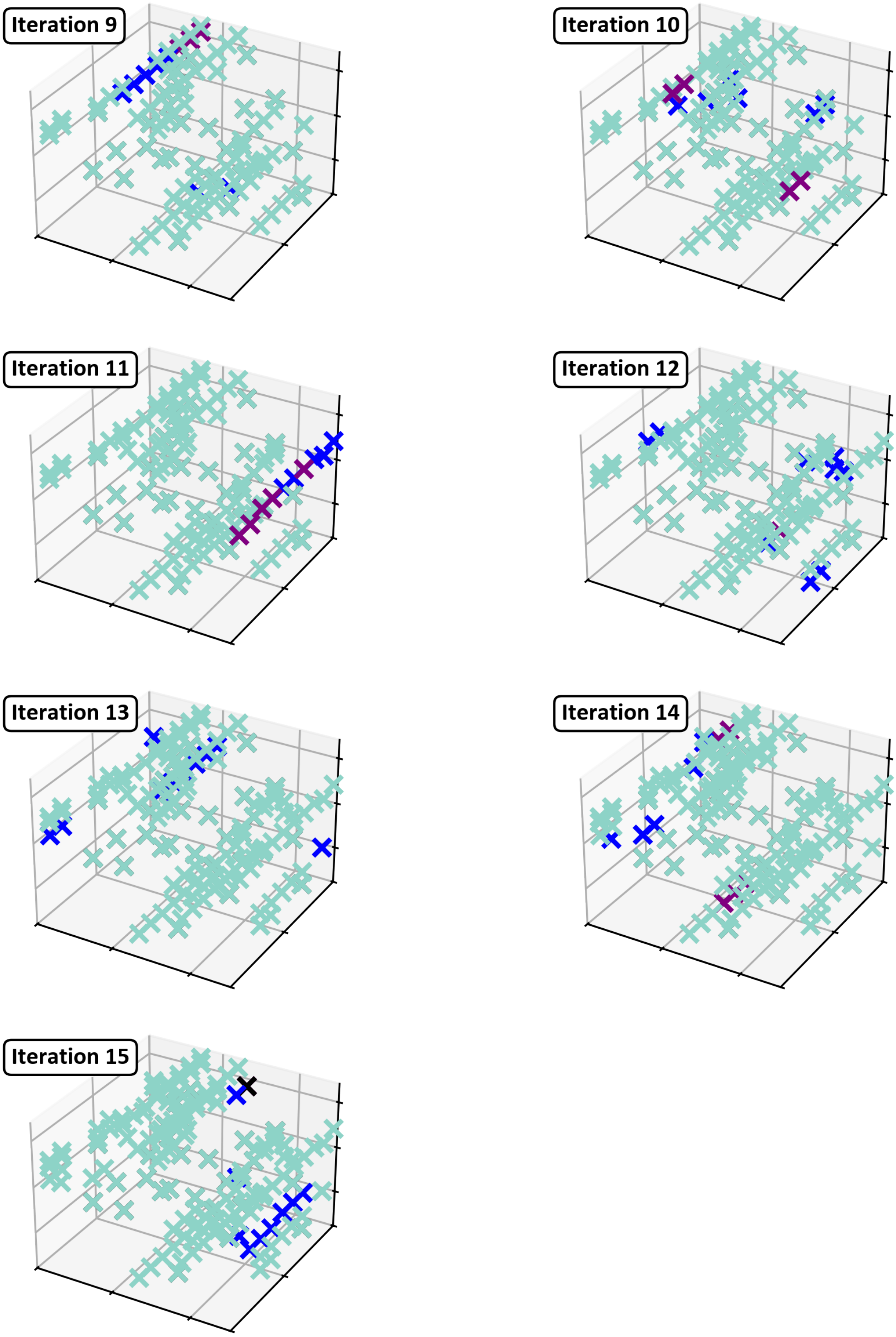

**Figure S31:** The development of the training dataset over subsequent iterations of the adaptive sampling model with early stopping. The black markers represent the initial training dataset. The light blue markers represent points that are already included. The dark blue markers represent the worst performing points for that iteration. The purple markers represent points that are in the current worst performing set but have previously been added to the dataset.

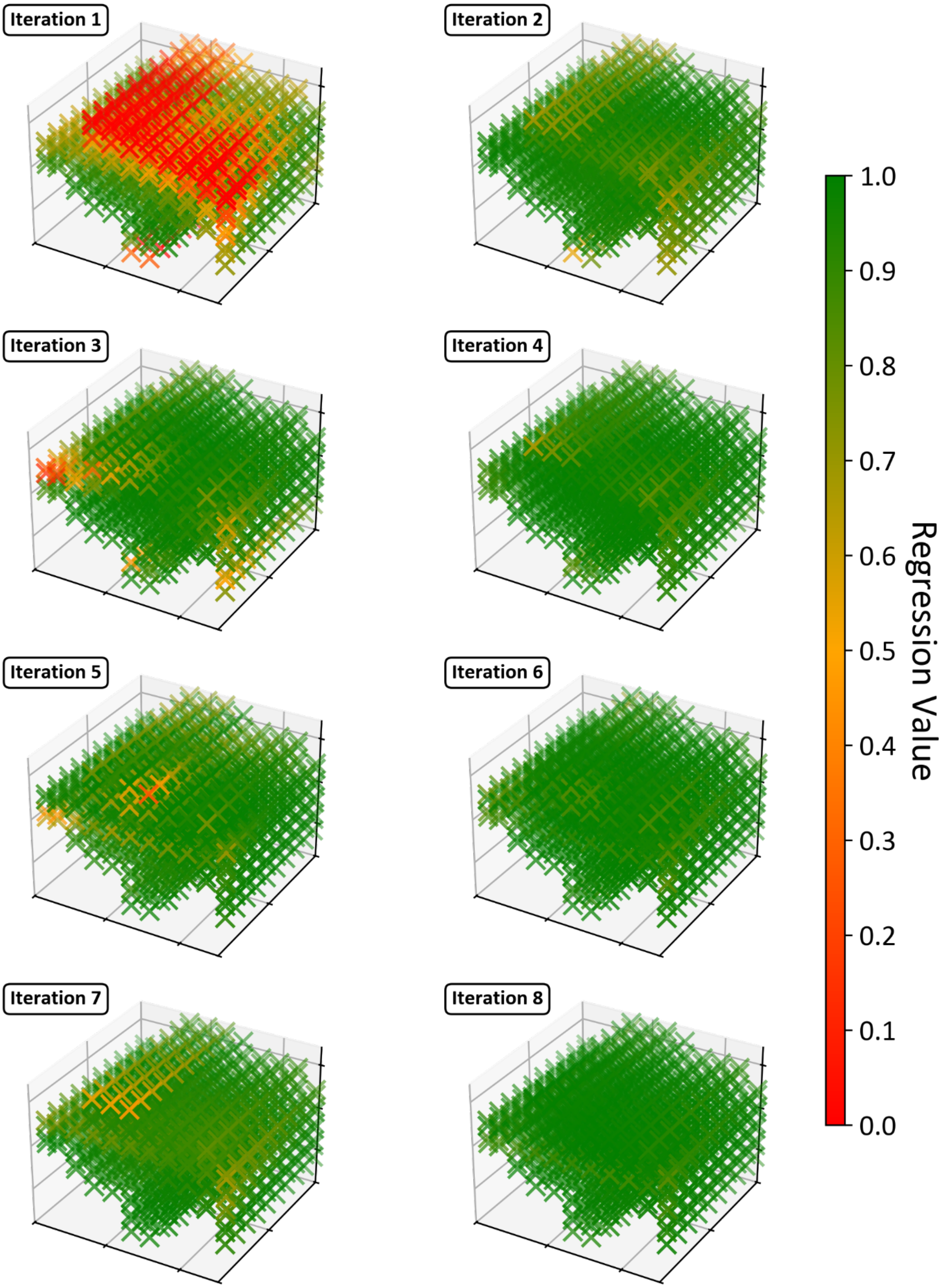

Iteration 1
Iteration 2
Iteration 3
Iteration 4
Iteration 5
Iteration 6
Iteration 7
Iteration 8
1.0
0.9
0.8
0.7
0.6
0.5
0.4
0.3
0.2
0.1
0.0
Regression Value

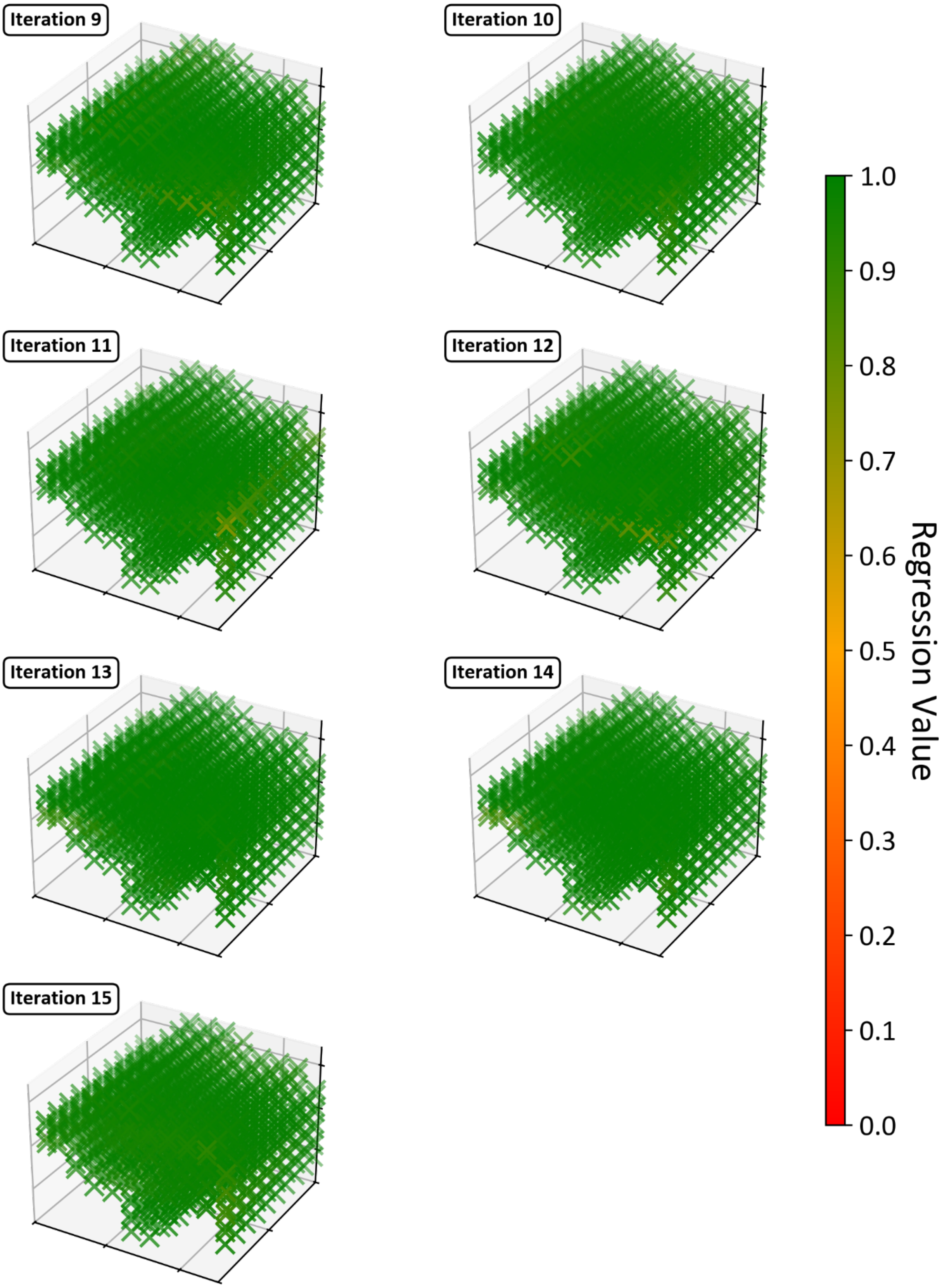

**Figure S32:** The progression of the regression scores for the entire dataset assessed using the adaptive sampling model with early stopping.

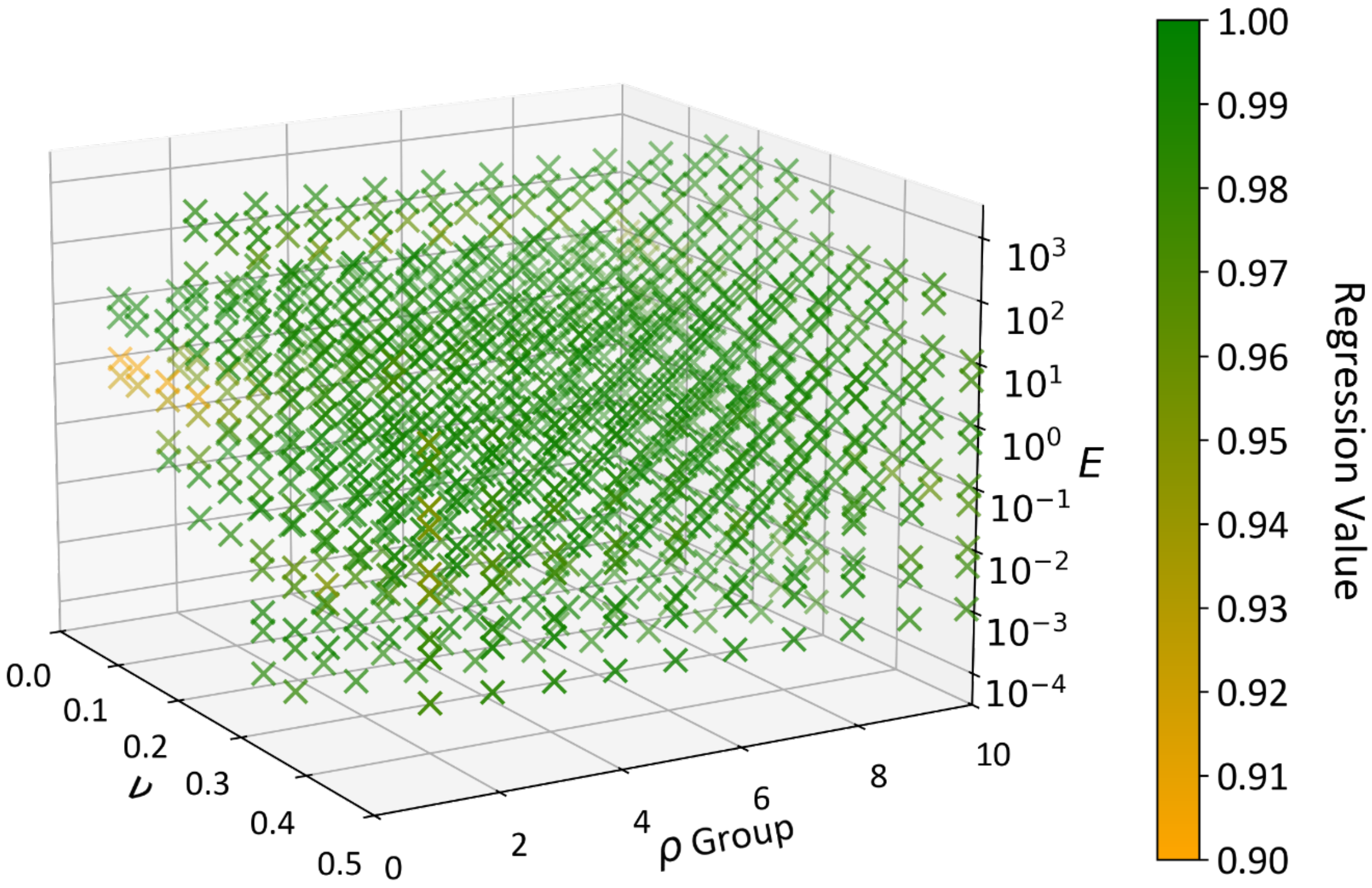

**Figure S33:** The 1,010 data points for adaptive sampling with early stopping shown in the 3D variable space. Here the colours represent the $R^2$ evaluation score for each individual data point.

**Table S7:** Distribution of the $R^2$ evaluation scores across the whole dataset, together with training data and training time, for the global grid generalised model and the adaptive sampling model with early stopping.

| Metric | | Global Grid Generalised Model | Adaptive Sampling Model with Early Stopping |
|---|---|---|---|
| Number of iterations | | N/A | 13 |
| Average $R^2$ | | 0.987 | 0.989 |
| Minimum $R^2$ | | 0.921 | 0.901 |
| $R^2$ Quartiles | 25% | 0.983 | 0.988 |
| | 50% | 0.991 | 0.992 |
| | 75% | 0.996 | 0.994 |
| Maximum $R^2$ | | 0.999 | 0.996 |
| Amount of iteration training data | | 53 GB | 11 GB |
| Cumulative Training Hours | | 95 | 56 |

The addition of early stopping has produced a model that is more accurate than using adaptive sampling alone. However, the early stopping model is still not as accurate as the global grid generalised model. Although further training is possible with this model, it shows diminishing results following the critical iteration 13. A technique that can both reduce the time cost per iteration and allow for further iterations beyond the critical point can allow the model to achieve a higher accuracy.

### S10.4 Detailed Results of Adaptive Sampling with Early Stopping and Progressive Learning

Figure S34 shows the progression of training points being added to the dataset for each iteration. As expected, more of the design space performs worse at earlier iterations. This is shown through the progression of the regression scores for a given iteration. This progression is shown in Figure S35.

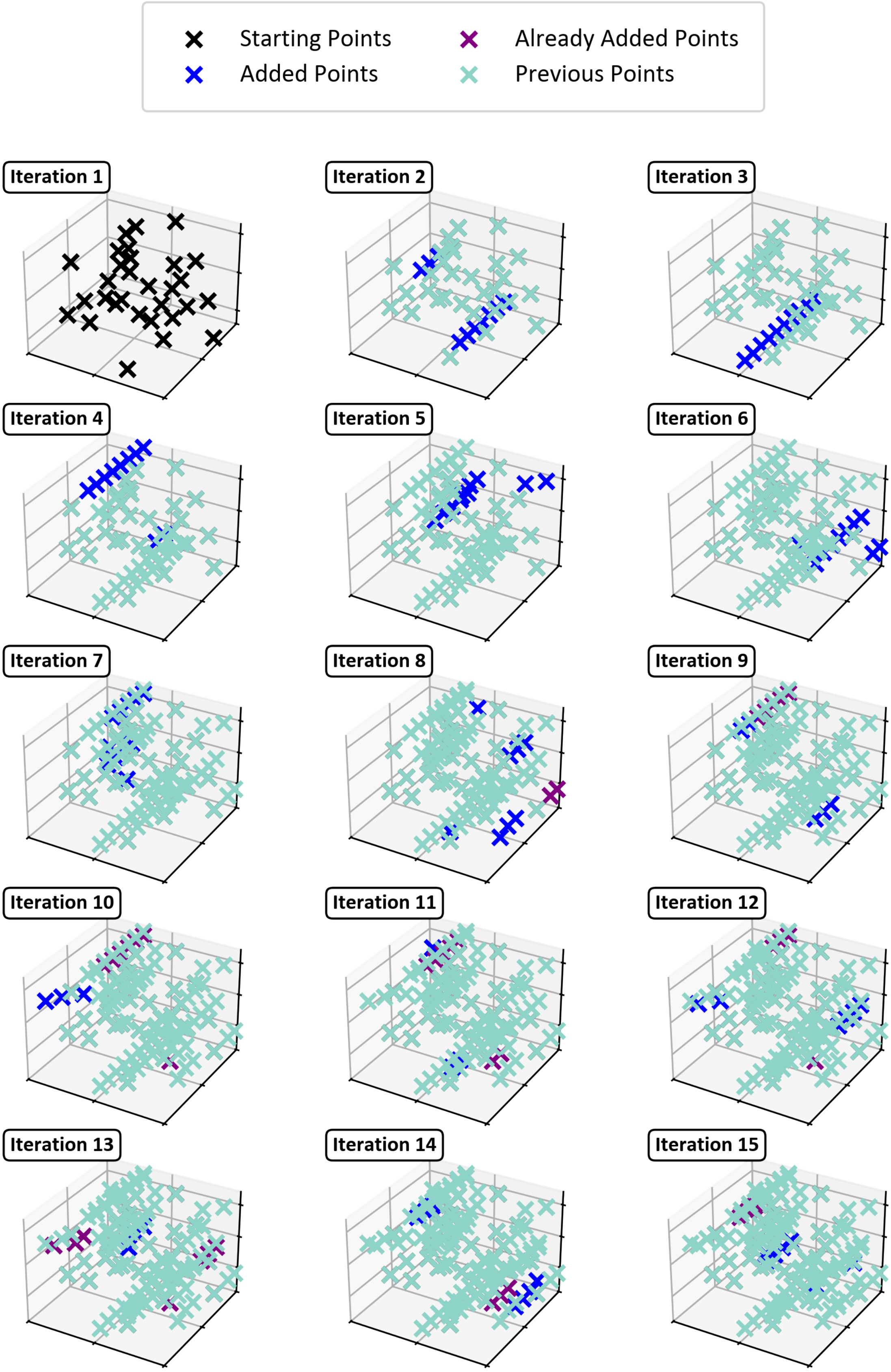

Starting Points
Added Points
Already Added Points
Previous Points
Iteration 1
Iteration 2
Iteration 3
Iteration 4
Iteration 5
Iteration 6
Iteration 7
Iteration 8
Iteration 9
Iteration 10
Iteration 11
Iteration 12
Iteration 13
Iteration 14
Iteration 15

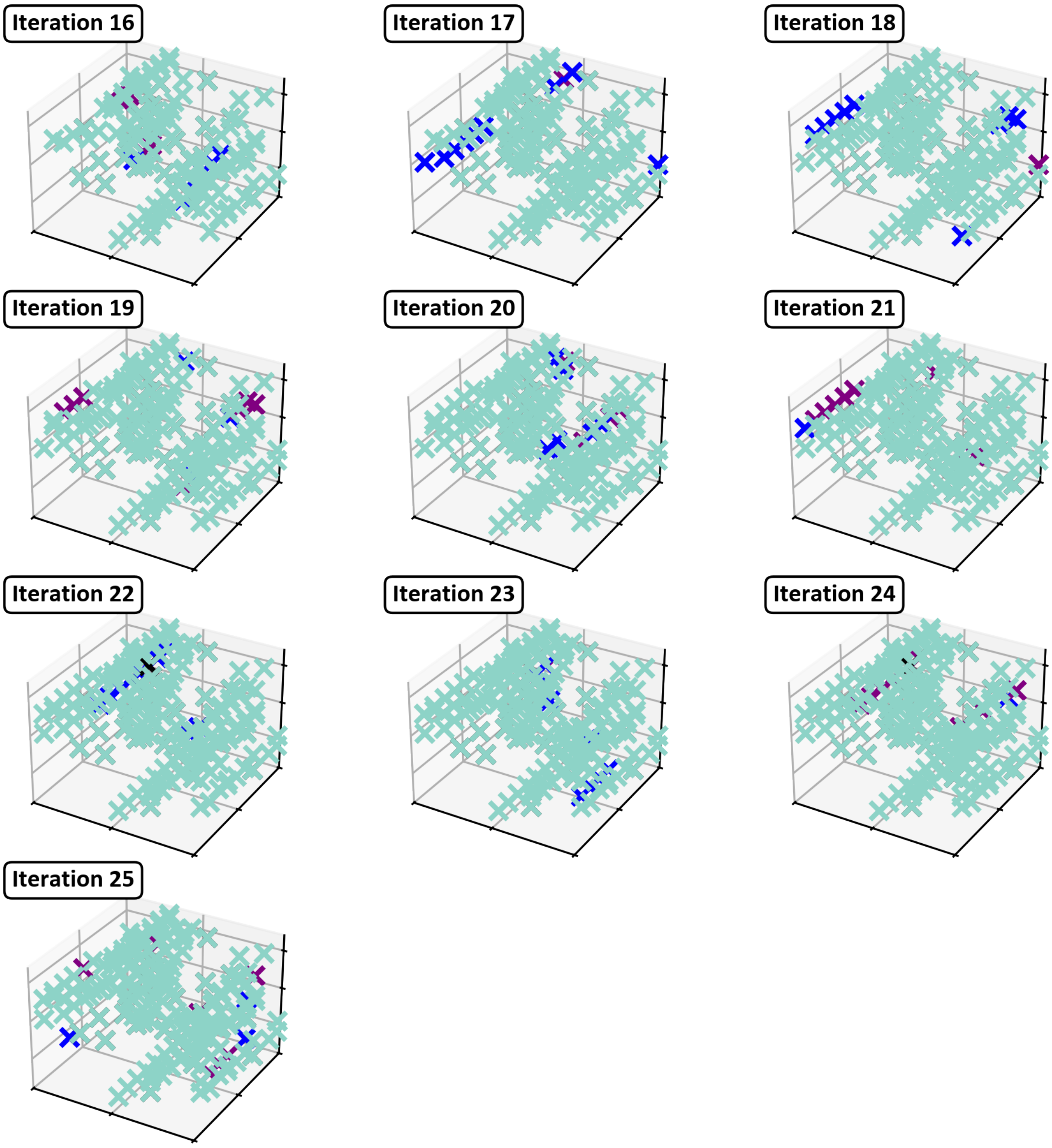

**Figure S34:** The development of the training dataset over subsequent iterations of the adaptive sampling model with early stopping and progressive learning. The black markers represent the initial training dataset. The light blue markers represent points that are already included. The dark blue markers represent the worst performing points for that iteration. The purple markers represent points that are in the current worst performing set but have previously been added to the dataset.

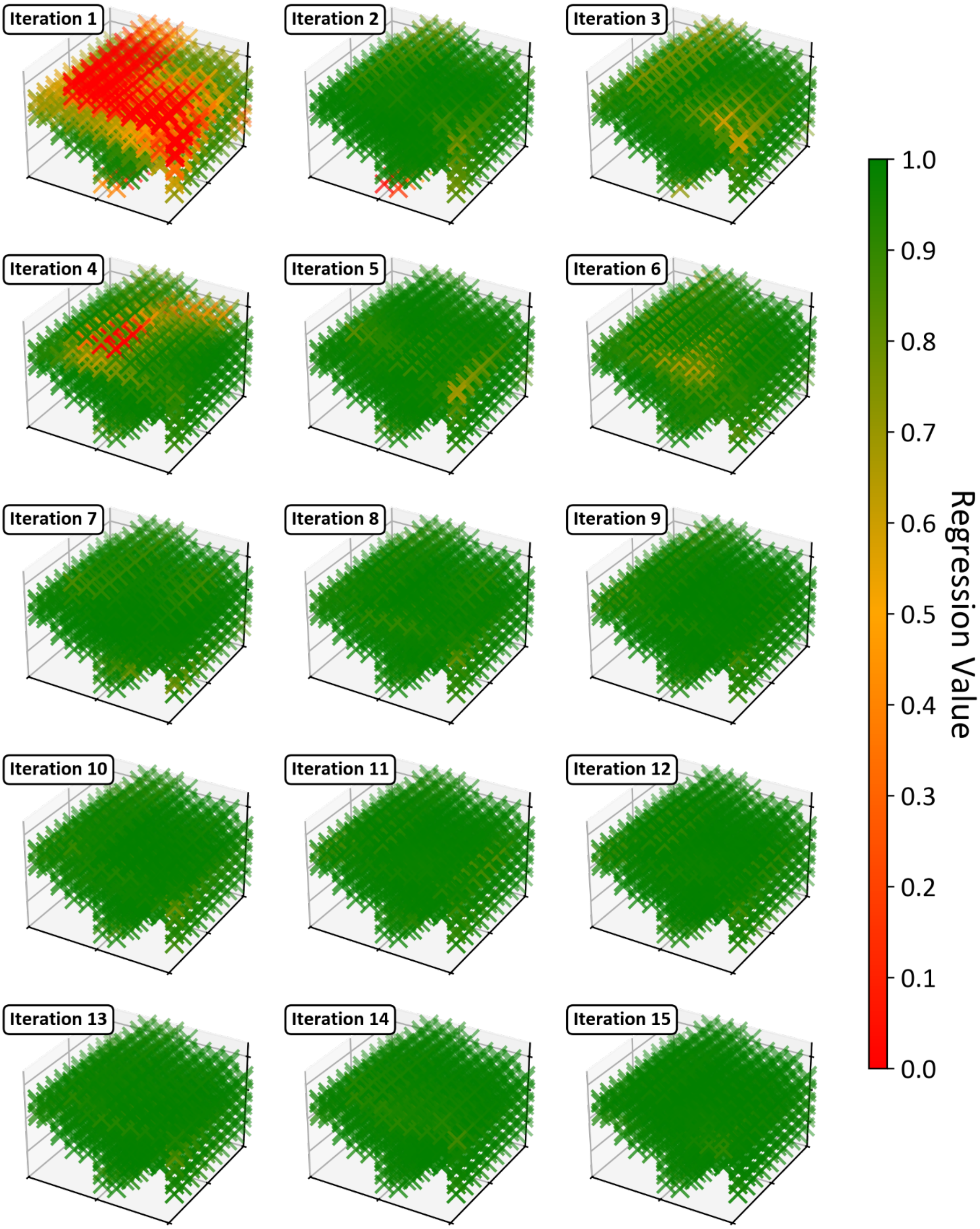

Iteration 1
Iteration 2
Iteration 3
Iteration 4
Iteration 5
Iteration 6
Iteration 7
Iteration 8
Iteration 9
Iteration 10
Iteration 11
Iteration 12
Iteration 13
Iteration 14
Iteration 15
1.0
0.9
0.8
0.7
0.6
0.5
0.4
0.3
0.2
0.1
0.0
Regression Value

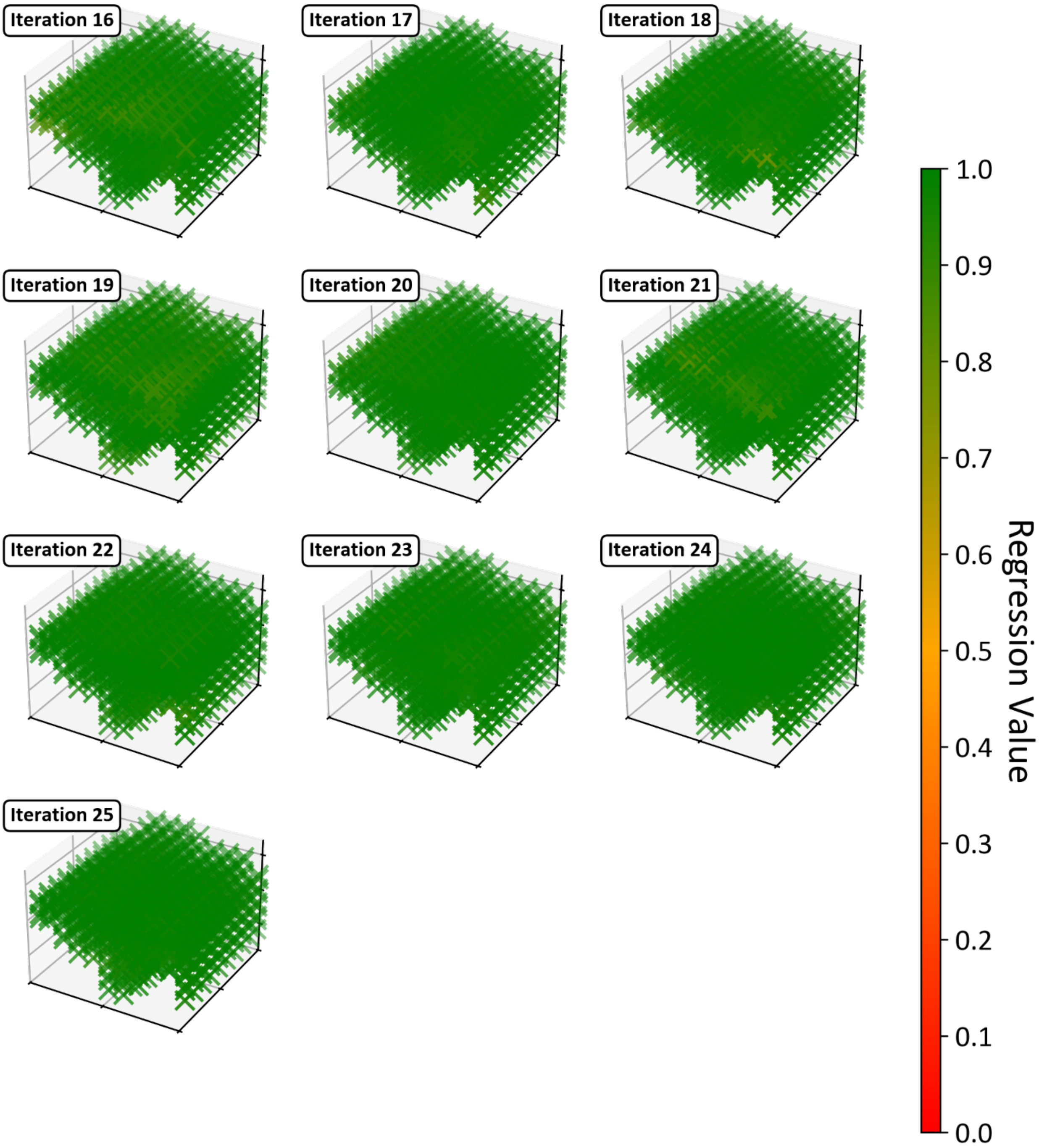

**Figure S35:** The progression of the regression scores for the entire dataset assessed using the adaptive sampling model with early stopping and progressive learning.

## S10.5 Comparing Global Grid and Accelerated Generalised Models Variants

The four main models compared so far are model i. the global grid generalised model, ii. the adaptive sampling model, iii. the adaptive sampling model with early stopping and iv. the adaptive sampling model with early stopping and progressive learning.

The statistics of the four models are compared in Table S8. Model ii required the lowest amount of training data but was the least accurate and took a significant number of training hours. Model iii improved on model ii by achieving reasonable accuracy scores for 11 GB of data. However, for less computational time and only 4 GB more training data, model iv was able to achieve better accuracy. The trade-off between model iii and iv is a choice between accuracy and amount of training data used. If a lower accuracy can be accepted, then training model iv for fewer iterations is still preferable to using model iii because of its greater computational efficiency.

Comparing models i and iv is the most crucial as these both show the highest accuracy. Model iv has a smaller range, a higher minimum, and a higher 25% quartile. The 50% quartiles are the same, but the 75% quartile and the max is higher for the global grid generalised model. This is shown in Figure S36. Given the minimum $R^2$ and lower quartile are more important as they show the worst possible accuracy, model iv can be considered the best performing model overall. Model iv is also able to achieve this performance in almost half the computational time with 38 GB less training data than model i.

**Table S8:** Distribution of the $R^2$ evaluation scores across the whole dataset, together with training data and training time, for the four generalised models.

| **Metric** | | **Global Grid Generalised Model** | **Adaptive Sampling** | **Adaptive Sampling with Early Stopping** | **Adaptive Sampling with Early Stopping and Progressive Learning** |
|---|---|---|---|---|---|
| Number of iterations | | N/A | 8 | 13 | 24 |
| Average $R^2$ | | 0.987 | 0.982 | 0.989 | 0.988 |
| Minimum $R^2$ | | 0.921 | 0.844 | 0.901 | 0.940 |
| $R^2$ Quartiles | 25% | 0.983 | 0.978 | 0.988 | 0.986 |
| | 50% | 0.991 | 0.988 | 0.992 | 0.991 |
| | 75% | 0.996 | 0.992 | 0.994 | 0.993 |
| Maximum $R^2$ | | 0.999 | 0.995 | 0.996 | 0.996 |
| Amount of training data | | 53 GB | 8 GB | 11 GB | 15 GB |
| Training Hours | | 95 | 75 | 56 | 54 |

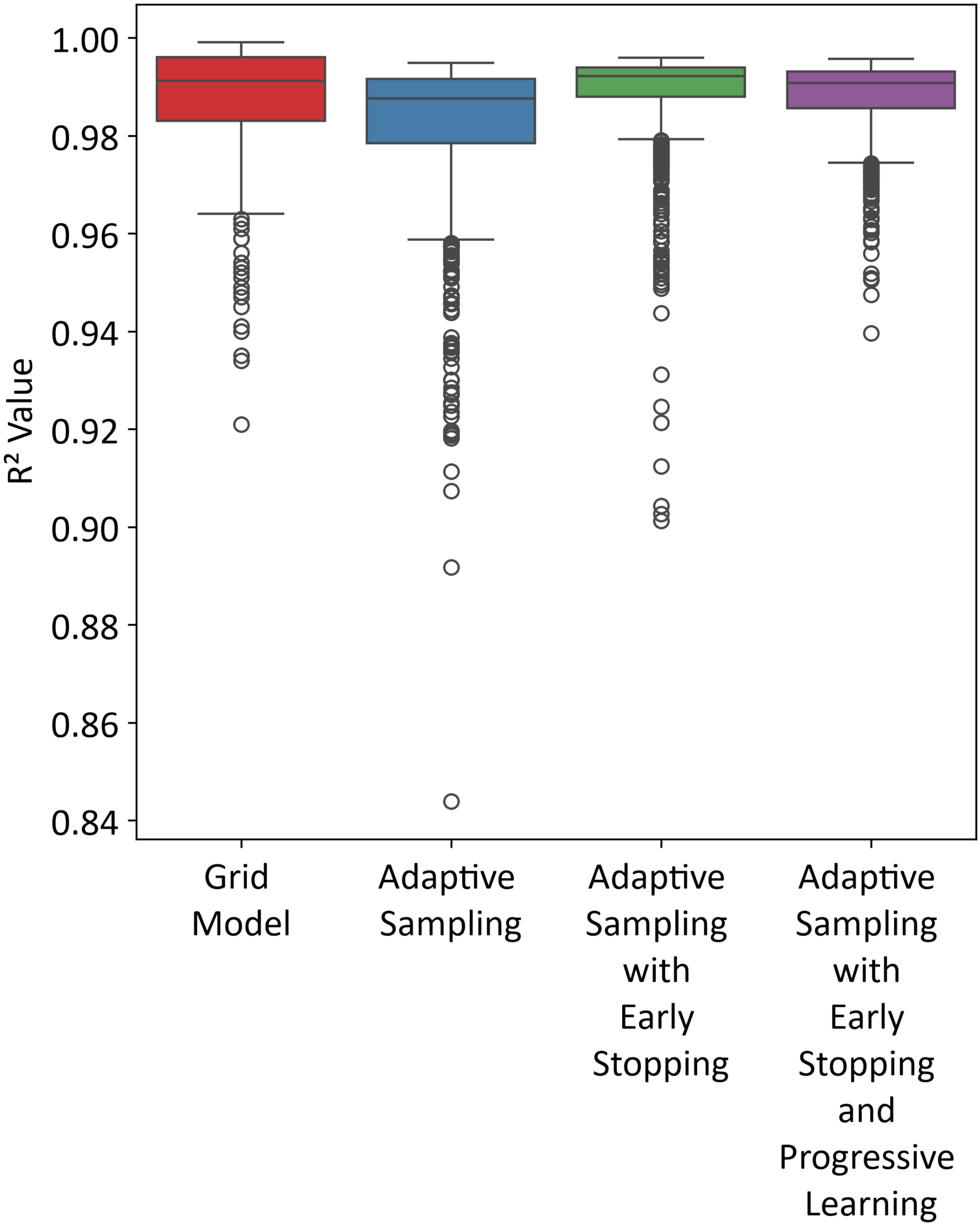

**Figure S36:** Four box plots comparing the regression results of the four main models developed in this research.